\documentclass[11pt,prd,aps,amsfonts,eqsecnum,superscriptaddress,nofootinbib,longbibliography,notitlepage]{revtex4-1}

\usepackage{lmodern}    
\usepackage{microtype}  
\usepackage[english]{babel}
\usepackage{setspace}
\usepackage{atbegshi}

\usepackage{fancyhdr}

\usepackage{caption}
\usepackage{graphicx}
\usepackage{xcolor}
\usepackage{subcaption}
\usepackage{rotating}
\usepackage{amsmath, amssymb, graphics, amsthm, isomath}
\usepackage{physics}
\usepackage{verbatim}
\usepackage{tikz}
\usepackage{tikz-cd}
\usepackage{circuitikz}
\usetikzlibrary{patterns}
\usetikzlibrary{through,hobby}
\usetikzlibrary{decorations.markings}
\usetikzlibrary{fadings,shadings}
\usetikzlibrary{plotmarks}
\usetikzlibrary{positioning}
\usetikzlibrary{decorations,arrows}
\usetikzlibrary{decorations.pathreplacing}
\usetikzlibrary{chains, scopes, positioning, backgrounds, shapes, fit, shadows, calc, arrows.meta, decorations.pathreplacing}
\usepackage{blkarray}
\usepackage{svg}
\usepackage{mathrsfs}
\usepackage{algorithm}
\usepackage{algpseudocode}

\usepackage{xcolor}
\definecolor{mycitecolor}{rgb}{0.0, 0.45, 0.85}   

\usepackage[
  colorlinks=true,
  linkcolor=mycitecolor,
  citecolor=mycitecolor,
  urlcolor=mycitecolor,
  hyperindex=true,
  linktocpage=true
]{hyperref}

\usepackage[capitalise,compress]{cleveref}
\usepackage{tcolorbox}

\newtcolorbox{shadedtheorem}{
  colback=gray!15,    
  colframe=white,     
  boxrule=0pt,        
  arc=0pt,            
  left=5pt,           
  right=5pt,
  top=5pt,
  bottom=5pt
}

\usepackage{zref-savepos,zref-abspage,etoolbox}
\makeatletter
\zref@addprops{savepos}{abspage}
\newcounter{theoremshade}
\providecommand{\TheoremShadeTotal}{0}
\newcommand{\TheoremShadeStart}{%
  \stepcounter{theoremshade}%
  \zsavepos{thmshade-start-\arabic{theoremshade}}%
}
\newcommand{\TheoremShadeEnd}{%
  \ifhmode\unskip\par\fi
  \ifdim\lastskip=0pt\relax
    \zsavepos{thmshade-end-\arabic{theoremshade}}%
  \else
    \begingroup
    \skip@=\lastskip\vskip-\skip@
    \zsavepos{thmshade-end-\arabic{theoremshade}}%
    \nobreak\vskip\skip@
    \endgroup
  \fi
}
\newcommand{\TheoremShadeHook}[1]{%
  \AtEndEnvironment{#1}{\TheoremShadeEnd}%
}
\patchcmd{\@combineinserts}{\vskip\skip#2}{%
  \zsavepos{thmshade-foot-\thepage}\vskip\skip#2%
}{}{\PackageError{theoremshade}{Unable to locate RevTeX footnote boundary}{}}
\newdimen\thmshade@left
\newdimen\thmshade@right
\newdimen\thmshade@top
\newdimen\thmshade@bottom
\newdimen\thmshade@pagetop
\newdimen\thmshade@pagebottom
\newcount\thmshade@index
\AtBeginShipout{%
  \AtBeginShipoutAddToBox{%
    \begingroup
    \thmshade@pagetop=\dimexpr\paperheight-1in-\voffset-\topmargin-\headheight-\headsep\relax
    \thmshade@pagebottom=\dimexpr\thmshade@pagetop-\textheight-8pt\relax
    \ifnum\zref@extractdefault{thmshade-foot-\thepage}{abspage}{0}=\value{abspage}\relax
      \thmshade@pagebottom=\dimexpr\zposy{thmshade-foot-\thepage}sp-5pt\relax
    \fi
    \begin{tikzpicture}[remember picture,overlay]
    \thmshade@index=1
    \loop\ifnum\thmshade@index<\numexpr\TheoremShadeTotal+1\relax
      \edef\thmshade@start{thmshade-start-\the\thmshade@index}%
      \edef\thmshade@end{thmshade-end-\the\thmshade@index}%
      \edef\thmshade@firstpage{\zref@extractdefault{\thmshade@start}{abspage}{0}}%
      \edef\thmshade@lastpage{\zref@extractdefault{\thmshade@end}{abspage}{0}}%
      \ifnum\thmshade@firstpage>0\relax
      \ifnum\value{abspage}<\thmshade@firstpage\else
      \ifnum\value{abspage}>\thmshade@lastpage\else
        \thmshade@left=\dimexpr1in+\hoffset+\oddsidemargin-5pt\relax
        \if@twoside\ifodd\value{page}\else
          \thmshade@left=\dimexpr1in+\hoffset+\evensidemargin-5pt\relax
        \fi\fi
        \thmshade@right=\dimexpr\thmshade@left+\textwidth+10pt\relax
        \thmshade@top=\thmshade@pagetop
        \thmshade@bottom=\thmshade@pagebottom
        \ifnum\value{abspage}=\thmshade@firstpage
          \thmshade@top=\dimexpr\zposy{\thmshade@start}sp+\ht\strutbox+3pt\relax
        \fi
        \ifnum\value{abspage}=\thmshade@lastpage
         \thmshade@bottom=\dimexpr\zposy{\thmshade@end}sp-8pt\relax
        \fi
        \fill[black!6] ([xshift=\thmshade@left,yshift=\thmshade@bottom]current page.south west)
          rectangle ([xshift=\thmshade@right,yshift=\thmshade@top]current page.south west);
      \fi\fi\fi
      \advance\thmshade@index by1
    \repeat
    \end{tikzpicture}%
    \endgroup
  }%
}
\AtEndDocument{%
  \immediate\write\@auxout{\string\gdef\string\TheoremShadeTotal{\arabic{theoremshade}}}%
}
\makeatother

\newtheoremstyle{upright-hang}
  {6pt}   
  {6pt}   
  {\normalfont\parindent=1.5em\relax} 
  {0pt}   
  {\bfseries\TheoremShadeStart} 
  {:}     
  {0.5em} 
  {}      

\theoremstyle{upright-hang}
\newtheorem{thm}{Theorem}
\numberwithin{thm}{section}
\newtheorem{cor}[thm]{Corollary}

\newtheorem{lem}[thm]{Lemma}

\newtheorem{prop}[thm]{Proposition}
\newtheorem{assum}[thm]{Assumption}

\newtheorem{defn}[thm]{Definition}

\TheoremShadeHook{thm}
\TheoremShadeHook{cor}
\TheoremShadeHook{alg}
\TheoremShadeHook{lem}
\TheoremShadeHook{hyp}
\TheoremShadeHook{prop}
\TheoremShadeHook{eg}
\TheoremShadeHook{assum}
\TheoremShadeHook{claim}
\TheoremShadeHook{obs}
\TheoremShadeHook{defn}
\TheoremShadeHook{conj}
\TheoremShadeHook{rmk}

\renewcommand{\thesection}{\arabic{section}}
\renewcommand{\thesubsection}{\thesection.\arabic{subsection}}
\renewcommand{\thesubsubsection}{\thesubsection.\arabic{subsubsection}}

\makeatletter
\renewcommand{\p@subsection}{}
\renewcommand{\p@subsubsection}{}
\makeatother

\makeatletter
\fancypagestyle{plain}{%
  \fancyhf{}%
  \fancyfoot[C]{\thepage}%
}
\fancypagestyle{revtexfooter}{%
  \fancyhf{}%
  \fancyfoot[C]{\thepage}%
}
\makeatother
\AtBeginDocument{\setstretch{1.25}\pagestyle{revtexfooter}}
\makeatletter
\renewcommand\frontmatter@title@format{\LARGE\bfseries\centering\parskip\z@skip}

\def\frontmatter@affiliationfont{\normalfont\selectfont}
\newcommand{\AndySectionStar}[1]{%
  \par\addpenalty\@secpenalty
  \addvspace{3.5ex \@plus 1ex \@minus .2ex}%
  \noindent{\normalfont\Large\bfseries #1\par}%
  \nobreak\vspace{2.3ex \@plus .2ex}%
  \@afterheading}
\newcommand{\AndySubsectionStar}[1]{%
  \par\addpenalty\@secpenalty
  \addvspace{3.25ex \@plus 1ex \@minus .2ex}%
  \noindent{\normalfont\large\bfseries #1\par}%
  \nobreak\vspace{1.5ex \@plus .2ex}%
  \@afterheading}
\newcommand{\AndySubsubsectionStar}[1]{%
  \par\addpenalty\@secpenalty
  \addvspace{3.25ex \@plus 1ex \@minus .2ex}%
  \noindent{\normalfont\normalsize\bfseries #1\par}%
  \nobreak\vspace{1.5ex \@plus .2ex}%
  \@afterheading}
\renewcommand\@seccntformat[1]{\csname the#1\endcsname\quad}
\def\@hangfrom@section#1#2#3{\@hangfrom{#1#2}#3}
\def\@hangfroms@section#1#2{#1#2}
\renewcommand\section{\@ifstar{\AndySectionStar}{\@startsection {section}{1}{\z@}%
  {-3.5ex \@plus -1ex \@minus -.2ex}%
  {2.3ex \@plus .2ex}%
  {\normalfont\Large\bfseries}}}
\renewcommand\subsection{\@ifstar{\AndySubsectionStar}{\@startsection{subsection}{2}{-\parindent}%
  {-3.25ex\@plus -1ex \@minus -.2ex}%
  {1.5ex \@plus .2ex}%
  {\normalfont\large\bfseries}}}
\renewcommand\subsubsection{\@ifstar{\AndySubsubsectionStar}{\@startsection{subsubsection}{3}{-\parindent}%
  {-3.25ex\@plus -1ex \@minus -.2ex}%
  {1.5ex \@plus .2ex}%
  {\normalfont\normalsize\bfseries}}}
\renewcommand*\l@section[2]{%
  \ifnum \c@tocdepth >\z@
    \addpenalty\@secpenalty
    \addvspace{0.75em \@plus\p@}%
    \begingroup
      \parindent\z@
      \rightskip\@pnumwidth
      \parfillskip-\@pnumwidth
      \leavevmode\bfseries
      \setlength\@tempdima{2.3em}%
      \advance\leftskip\@tempdima
      \hskip-\leftskip
      #1\nobreak\hfil\nobreak\hb@xt@\@pnumwidth{\hss #2}\par
    \endgroup
  \fi}
\renewcommand*\l@subsection{\@dottedtocline{2}{1.5em}{3.2em}}
\renewcommand*\l@subsubsection{\@dottedtocline{3}{3.8em}{4.1em}}
\makeatother

\usepackage{mathtools}
\tikzstyle{densely dashed}= [dash pattern=on 4pt off 3pt]

\usepackage{dsfont}

\allowdisplaybreaks

\begin{document}

\title{Slow umklapp and emergent continuous translation symmetry in low-density states of interacting fermions}

\author{Andrew Lucas}
\email{andrew.j.lucas@colorado.edu}
\affiliation{Department of Physics and Center for Theory of Quantum Matter, University of Colorado, Boulder, CO 80309, USA}

\begin{abstract}
A classic result of semiclassical transport theory states that umklapp scattering between interacting lattice fermions is highly suppressed at low density, when the thermally smeared Fermi surface is small compared to the size of the Brillouin zone.    On time scales where umklapp is suppressed, one further expects an emergent continuous translation symmetry whose approximately-conserved charge is interpretable as momentum.  This effect is expected to persist beyond a semiclassical limit, even if fermionic quasiparticles do not exist.

We rigorously establish this longstanding intuition for interacting fermions in typical low-number/energy density states, whenever the bandwidth is large compared to both the interaction scale and the energy density.  We do not assume the existence of well-defined quasiparticles.  Instead, the proof relies on using Schrieffer-Wolff transformations to dress the bare fermions to a new basis where umklapp-compatible interactions are non-perturbatively weak for low-momentum fermions, followed by showing that (in this basis) high-momentum fermions are non-perturbatively rare in finite-size regions, using a manifestly quantum Peierls argument. Lieb-Robinson bounds then facilitate returning to an infinite lattice.   We give an explicit construction for an emergent momentum density and stress tensor as quasilocal many-body operators.   The local relaxation rate of momentum, namely the source term in the approximate Ward identity, has a non-perturbatively small squared value in typical low-energy states.    These methods may find broader use in establishing robustness theorems for gapless phases of quantum matter.
\end{abstract}

\maketitle

\tableofcontents

\section{Introduction and overview}
\subsection{Emergent symmetry}
In the physics literature, the notion of ``emergent symmetry" is ubiquitous.  As a simple example, consider a $d$-dimensional quantum transverse-field Ising model, which we expect undergoes a quantum phase transition between a ferromagnet and a paramagnet, in the universality class of the Ising ($\phi^4$) \emph{continuum} quantum field theory \cite{Pfeuty1970Ising}.   This continuum field theory has conformal symmetry, which is clearly \emph{not} present in $H$: for example, $H$ has discrete, not continuous, translational symmetry. The argument why this discrete model can be well-captured by a continuum model is physically intuitive yet, beyond 1+1 dimensions \cite{ChelkakHonglerIzyurov2015Spins, Li2019QuantumIsingFK}, hard to prove rigorously:  so long as we look at correlation functions in low-energy (ground) states, exactly at the critical point, they should be increasingly well approximated by the continuum on longer and longer length scales.  The conformal symmetry should be emergent in the IR, at critical parameters in the Hamiltonian.

This raises a simple question:  \emph{what are emergent symmetries, precisely?}  Mathematically, we can be entirely unambiguous about what a symmetry of a many-body quantum system is.  If, for example, $P$ generates a continuous exact symmetry, then $[H,P]=0$ if $H$ is the many-body Hamiltonian.  This is an operator identity, true in arbitrary quantum states.  

We propose a simple, mathematically precise definition for an emergent continuous symmetry \emph{associated to a (mixed) state $\rho$}:  identify an operator \begin{equation}
    P = \sum_{x\in \mathbb{Z}^d} g_x
\end{equation}
which is the sum of quasilocal density operator $g_x$ predominantly supported near $x$, such that there exist quasilocal current operators $J_x$ such that  \begin{equation}
    \mathrm{tr}\left( \rho \left[ \mathrm{i}[H,g_x]+ \nabla \cdot J_x \right]^\dagger \left[ \mathrm{i}[H,g_x]+ \nabla \cdot J _x\right]\right) < \epsilon, \label{eq:intro_emergent_symmetry}
\end{equation}
for some small number $\epsilon$; we will not define the lattice-discretized $\nabla \cdot$ precisely here.    This definition exhibits the features expected from physics:   the symmetry can be approximate only in a certain state $\rho$, which may correspond to a set of low-energy ``IR" states.  We use the local form of a Ward identity above so that the thermodynamic (infinite-volume) limit may be safely taken.\footnote{Mathematicians do not write $\mathrm{tr}(\rho A)$; instead, the state $\rho$ is better defined as the linear operation on operators denoted as $\mathrm{tr}(\rho \cdots )$. For the ease of readability, we adopt an informal notation in this paper.  In any case, all of the technical calculations in this paper involve mixed states on bounded regions.}  If we can actually calculate $\epsilon$, we can exactly characterize what microscopic ``irrelevant" perturbations break the emergent symmetry:  to what extent does the microscopic/UV physics pollute the emergent IR description?  Lastly, if we can establish \eqref{eq:intro_emergent_symmetry} in a microscopic model, we answer a very non-trivial and explicit question:  how does an emergent symmetry act on states and operators?   In most manipulations in quantum field theory, one only works with correlation functions, so even when an emergent symmetry is identified, it does not necessarily address the question of how one should embed the emergent symmetry into the original ``microscopic" Hilbert space.   For some recent ideas on this question, see \cite{Jones:2026gmd,Shao:2026rht}.

The purpose of this paper is to provide a mathematically precise ``story" about an emergent continuous symmetry, which also happens to be an old and widely-accepted belief in condensed matter physics:  that umklapp is non-perturbatively slow in low-density states of lattice models, and therefore that there is a long-lived momentum density, which should be the Noether charge of an \emph{emergent}, approximate, continuous translation symmetry.   Subject to some technical asterisks regarding the states, we will prove this conjecture;  moreover, the generator of continuous translations will be the sum over quasilocal operators.  Happily, the action of this emergent symmetry on ``IR observables" is exactly what we expect: namely, it is a suitable notion of a continuous translation on the lattice which interpolates between exact, discrete translations.

\subsection{Umklapp scattering in fermionic lattice models}\label{sec:intro-umklapp}

\begin{figure}[t]
    \centering
    \includegraphics[width=0.4\linewidth]{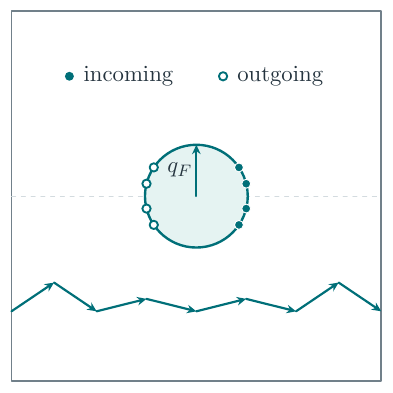}
    \caption{An umklapp process on a small Fermi surface may require a higher-body scattering process than is allowed in the bare microscopic Hamiltonian, when involving only the fermions believed to be accessible in typical low-energy states.}
    \label{fig:umklapp}
\end{figure}

Let us first review the umklapp problem and explain why this is a natural setting to look for an emergent continuous symmetry.  Consider a theory of interacting fermions $c_{\alpha, x}$ localized around site $x\in \mathbb{Z}^d$ with ``flavor" index $\alpha \in \lbrace 1,\ldots m\rbrace$ (which can include spin, the location in the unit cell, etc.),  with schematic Hamiltonian\footnote{We actually consider something more general, but more tedious to write down!} \begin{equation} \label{eq:intro-H}
    H = \sum_{\alpha,\beta=1}^m \sum_{x,y \text{ adjacent}} \mathsf{K}_{\alpha\beta, x-y}c^\dagger_{\alpha,x}c_{\beta,y} + \sum_{\alpha,\beta,\gamma,\delta=1}^m \sum_x\mathsf{V}_{\alpha\beta\gamma\delta} c^\dagger_{\alpha,x}c^\dagger_{\beta,x}c_{\gamma,x}c_{\delta,x} + \mathrm{H.c.}
\end{equation}
Notice that $H$ has a discrete translational symmetry on the lattice $\mathbb{Z}^d$.   We can consider scattering processes in Fourier space, i.e. the reciprocal lattice.  In a process which scatters $\ell$ bare fermions into $\ell$ bare fermions (note that $H$ only allows for $\ell=2$, before accounting for virtual processes), the discrete translational symmetry requires \begin{equation} \label{eq:intro-scattering}
    q^i_{1,\mathrm{in}} + \cdots + q^i_{\ell,\mathrm{in}} =  q^i_{1,\mathrm{out}} + \cdots + q^i_{\ell,\mathrm{out}} + 2\pi n^i
\end{equation} 
for $n^i\in \mathbb{Z}$.
Here and in what follows in this paper, raised indices $q^i$ denote vector indices with $i=1,\ldots d$ denoting spatial dimension.   Umklapp scattering refers to solutions to \eqref{eq:intro-scattering} with $n^i\ne 0$.  Figure~\ref{fig:umklapp} depicts an umklapp scattering process with $\ell=4$.

Suppose that we study a typical state with energy density $\epsilon>0$ (relative to the ground state), and the resulting theory is well-captured by a Fermi liquid (or non-Fermi liquid!) with a small Fermi surface whose ``width" is $2\pi \eta$, for small parameter $\eta < 1/4$.  Then, if all available excitations have momenta $|q|\le 2\pi \eta$, the only valid solutions (with $\ell = 2$) to \eqref{eq:intro-scattering} have $n^i=0$.   If $n^i=0$ (for all $i$), then we have a much stronger statement: there is a new conserved quantity, momentum: \begin{equation}
    P^i = \sum_{\alpha=1}^m\sum_{q\in (-\pi,\pi]^d} q^i c^\dagger_{\alpha,q}c_{\alpha,q}. \label{eq:intro-momentum}
\end{equation}
Although $P^i$ is not local due to the discontinuous nature of $q^i$ in the Brillouin zone $(-\pi,\pi]^d$, it can be modified using spectral filters  \cite{mourrat2015globalwellposednessdynamicphi4} to make it quasilocal without corrupting the conservation law \eqref{eq:intro-scattering} on low-order ($\ell \ll \eta^{-1}$) scattering processes between fermions with $|q|\sim \eta$.  

When a sharp Fermi surface forms, what happens at low-density $\eta<\frac{1}{4}$ is -- on physical grounds -- very well understood \cite{Giamarchi1991Umklapp,RoschAndrei2000CleanWire,rosch,Rosch2006CleanMetals,KondratenkoYudson2026MultiparticleUmklapp}.  The first umklapp process between low-energy fermions that is allowed requires $\sim \eta^{-1}$ fermions, which occurs at order $\sim (2\eta)^{-1}-1$ in perturbation theory.   Although such interactions are not naively present in the bare Hamiltonian \eqref{eq:intro-H}, they can be generated virtually.   Also, at finite temperature, there is some probability to encounter an anomalously high energy fermion which is capable of umklapp scattering even at the leading order. Therefore if the interaction scale is $U$ and the bandwidth (kinetic energy scale of large-$q$ fermions) is $W$, we estimate that $P^i$ should represent an approximate conservation law -- an emergent symmetry -- on the time scale \begin{equation} \label{eq:tau_P}
    \tau_P \sim \frac{1}{U} \min \left[ \left(\frac{W}{U}\right)^{-1+(2\eta)^{-1}}, \; \exp\left(\frac{W}{T}\right) \right].
\end{equation}
Here $T$ represents the effective temperature of the low-energy state $\rho$.   While \eqref{eq:tau_P} is a heuristic estimate, the two contributions to $\tau_P$ both have physically meaningful origins:  the first term comes from virtual processes that can cause umklapp through very high-order ($\sim \eta^{-1}$) interactions amongst low-energy fermions, while the second term comes from assuming the system reaches a semiclassical Fermi-Dirac distribution in equilibrium, whereby the probability of detecting a large-$q$ fermion capable of bare umklapp is exponentially suppressed with temperature $T$.
If the band structure is approximately quadratic near its minimum (which is the generic case), then for sufficiently small $\eta$ we expect the first contribution to actually dominate, as $W/T \gg 2\pi \eta^{-1}$.\footnote{Note that these two quantities would be proportional if the Fermi velocity had a similar magnitude everywhere  in the Brillouin zone.}

\subsection{Informal sketch of the proof of the main result}
The purpose of this paper is to prove that momentum is approximately conserved in low-density states of fermion models \eqref{eq:intro-H}.  More precisely, we will show that a quasilocally improved version of $P^i$, naively similar to \eqref{eq:intro-momentum}, obeys \eqref{eq:intro_emergent_symmetry} for each component $i$, with $\epsilon \sim 1/\tau_P$ non-perturbatively small and having the characteristic scaling predicted by the first term of \eqref{eq:tau_P}, which is the dominant contribution given the sensible assumptions on the band structure we work with.

Let us now go through a high-level overview of the steps required to prove this result.

First, we must define a quasilocal operator $g^i_x$ which corresponds to a momentum density.   This is achieved for non-interacting fermions using ``Gevrey functions" \cite{mourrat2015globalwellposednessdynamicphi4}, or functions with compact support in Fourier space (periodized over the Brillouin zone).  Such functions have stretched exponential decay in space and exactly reproduce \eqref{eq:intro-momentum} on small-$q$ fermions.  Moreover, $P^i$ exactly realizes a continuous translation symmetry, which naturally interpolates between discrete translations \emph{when it acts on low-energy operators}.

\begin{figure}[t]
    \centering
    \includegraphics[width=0.9\linewidth]{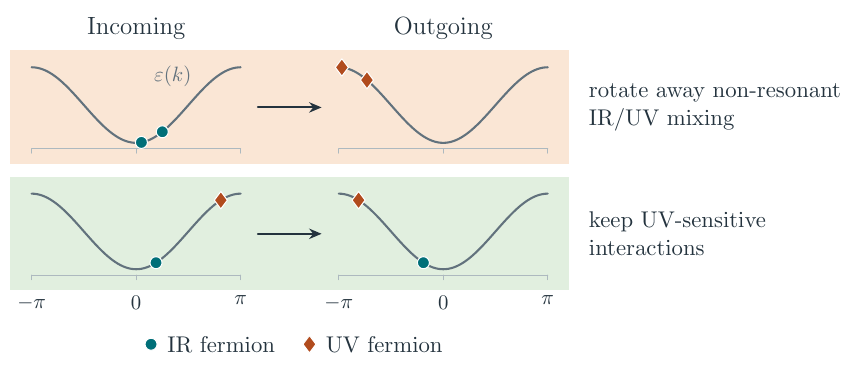}
    \caption{Our strategy for proving that umklapp is non-perturbatively suppressed at low density is to ``rotate away" non-resonant processes, including umklapp, at low orders in perturbation theory. }
    \label{fig:SWT}
\end{figure}

Secondly, we must modify the definition of $g^i_x$ to account for interactions.  Intuitively, we must \emph{dress} the momentum density $g^i_x$ to account for virtual excursions of small-$q$ fermions into large-$q$ fermions.   This is achieved using the modern technology of high-order Schrieffer-Wolff transformations \cite{BravyiDiVincenzoLoss2011,AbaninDeRoeckHoHuveneers2017CMP}; see \cite{SchriefferWolff1966,Wegner1994} for more historical developments: namely, we will look for a quasilocal unitary $U_*$ such that \begin{equation}
    (g^i_x)^{\mathrm{int}} = U_*^\dagger  (g^i_x)^{\mathrm{free}} U_*
\end{equation} 
and where $(g^i_x)^{\mathrm{int}} $ is approximately conserved in the sense of \eqref{eq:intro_emergent_symmetry}.      The schematic choice of $U_*$ is illustrated in Figure~\ref{fig:SWT} -- we wish to rotate away off-resonant scattering processes, allowed by the bare microscopic $H$, which convert low-energy (IR) fermions into high-energy (UV) fermions.   The picture is that ``real" UV fermions are capable of participating in low-order umklapp processes which would break the emergent symmetry, while ``virtual" UV fermions can be conjugated away by $U_*$.  Technically, what happens is that by rotating the Hamiltonian to $U_* H U_*^\dagger$, we suppress umklapp processes involving all-IR incoming (or outgoing) fermions to order $1/\eta$ in perturbation theory.    The off-resonant processes are safely removable because -- as in textbook quantum mechanics -- denominators in perturbation theory are proportional to energy differences (which are large on terms we try to rotate away).  As also emphasized in Figure~\ref{fig:SWT}, we do \emph{not} attempt to remove IR/UV-mixing terms in the Hamiltonian, which can be resonant;  perturbation theory would break down quickly here.

This rotation can be physically interpreted as \emph{dressing} IR fermions with UV excitations, as in Landau's quasiparticle picture.  The construction does \emph{not}, however, require quasiparticles to exist!  See \cite{TaillatKurkjian2025} for a recent attempt at such a procedure for defining quasiparticles.

Instead, the final key step in the proof is to show that in typical low-energy states of the fermionic model, the probability of ``spotting a UV fermion" in any fixed location is non-perturbatively rare.   Then, because we have suppressed all-IR umklapp processes to be non-perturbatively weak, and UV fermions that trigger umklapp at low orders in perturbation theory are unlikely, we can finish the proof.  Once again, this statement requires care: it cannot be true if we simply ask about the probability of seeing a \emph{bare} UV fermion, precisely for the reason discussed above.  We must rotate away the virtual UV fermions before such a statement is meaningful.  Thankfully, the previous $U_*$ already does this, so  what remains is to make a Peierls-like argument precise:  spotting a dressed UV fermion should be extremely rare in a low-energy state; the vast majority of excitations should be IR fermions at low enough energy density.  We introduce a new set of tools that we call the  ``microcanonical quantum Peierls repair channel" to prove this; see also \cite{me26}.  In a nutshell, the strategy is to consider the system in a box of size $L \sim \exp(\mathrm{O}(\eta^{-1}))$ and argue that the probability of detecting a UV fermion in this box is non-perturbatively small:  $\exp(-\mathrm{\Omega}(\eta^{-1}))$.  The reason this is plausible is a microcanonical version of a standard Peierls argument:  by removing a single UV fermion, we can reinsert a large number of IR fermions without adding more energy, but while vastly increasing the ``entropy" (the number of accessible microstates).  Therefore, the vast majority of states in this box should have only IR fermions.  

Establishing this Peierls condition is the most technically subtle part of the proof. With it in hand, we can use relatively standard locality methods, Lieb-Robinson bounds \cite{LiebRobinson1972FiniteVelocity,ChenLucasYin2023SpeedLimits}, to go from a finite box to the infinite lattice and complete the proof.

Finally, we verify that (across a broad range of energy scales) the emergence of continuous translation symmetry, in the sense of \eqref{eq:intro_emergent_symmetry}, is not due to a pathology such as the symmetry operators approximately annihilating all low-energy states.  Indeed, if we bound the correlation time of the momentum with itself (in finite-size systems, where we can do the technical calculation), we find that it is non-perturbatively long and scales schematically like $\tau_P$ in \eqref{eq:tau_P}.  In a nutshell, the fluctuations in momentum (a.k.a. susceptibility) is vastly larger than the decay rate of momentum itself.  Although certainly expected on physical grounds, the fact that momentum susceptibility is not negligible is subtle to prove, so our bounds on the momentum decay time are likely very poor.

\section{Setup of the problem}
The rest of the paper (up to the final concluding section) is more technical.  This section states the problem of interest more formally.  We then develop the technology needed to prove the main result.

\subsection{Defining the model}

We study models of interacting fermions with $m$ flavors on a $d$-dimensional lattice with a discrete translation symmetry.    
\begin{defn}[Lattice]
    A $d$-dimensional lattice $\Lambda$ is a graph with \begin{equation}
        \mathbb{Z}^d \subseteq \mathrm{Aut}(\Lambda),
    \end{equation}
    where this $\mathbb{Z}^d$ action is free.  
    
    As a consequence, for any vertex $a\in \Lambda$ and $c\in \mathbb{Z}^d\subseteq \mathrm{Aut}(\Lambda)$, we may define an equivalence relation by the group action of this automorphism: $a\sim c\cdot a$.  The set of resulting equivalent classes $[a]$ label the elements of the \emph{unit cell}.  We restrict to lattices whose unit cell is a finite set.
\end{defn}  

\begin{defn}[Fermionic algebra]
    Given lattice $\Lambda$ and flavor indices $\alpha \in \lbrace 1,\ldots, m\rbrace$, we define the fermion creation and annihilation operators $c^\dagger_{\alpha, x}$ and $c_{\alpha ,x}$ by the standard anticommutation relations: \begin{subequations}\begin{align}
        \left\lbrace c^\dagger_{\alpha, x} , c_{\alpha^\prime, x^\prime} \right\rbrace &= \delta_{\alpha\alpha^\prime}\delta_{xx^\prime}, \\
        \left\lbrace c^\dagger_{\alpha, x} , c^\dagger_{\alpha^\prime, x^\prime} \right\rbrace &=\left\lbrace c_{\alpha, x} , c_{\alpha^\prime, x^\prime} \right\rbrace  = 0.
    \end{align}\end{subequations}
\end{defn}

Without loss of generality, for the remainder of the paper, we restrict to the hypercubic lattice $\Lambda = \mathbb{Z}^d$.  This is achieved by simply mapping the distinct elements of the unit cell to additional flavor degrees of freedom, as is clear from the above construction.  Any genuine flavor degrees of freedom (most physically, a spin-$\frac{1}{2}$ representation of SU(2) for real electrons), should also be included as internal flavor indices.  For what follows, we define the total fermion number operator \begin{equation}
    N := \sum_{x\in \mathbb{Z}^d}\sum_{\alpha=1}^m c^\dagger_{\alpha,x}c_{\alpha,x}.
\end{equation}

\begin{defn}[Graph distance and diameter]
    Given two vertices $x,y\in \mathbb{Z}^d$, we define the distance between $x$ and $y$ by the 1-norm \begin{equation}
        \mathsf{d}(x,y) := |x-y|  = \sum_{i=1}^d |x_i-y_i|.
    \end{equation}
    Given subsets $A,B\subset \mathbb{Z}^d$, we define $\mathsf{d}(A,B) := \min_{x\in A, y\in B}\mathsf{d}(x,y)$. 
    Given a finite subset $S\subset \mathbb{Z}^d$, we say that \begin{equation}
        \mathrm{diam}(S) := \max_{x,y\in S} |x-y|.
    \end{equation}
\end{defn}

\begin{defn}[Interacting fermion model]\label{def:model}
    Define the Hamiltonian \begin{equation}
        H := K+V := \sum_{x\in \mathbb{Z}^d} (\mathsf{K}_x + \mathsf{V}_x)
    \end{equation}
    where \begin{subequations}\label{eq:def_Kx_Vx}
        \begin{align}
            \mathsf{K}_x &:= \sum_{\alpha,\beta} \sum_{z : |z| \le \ell_0}\mathsf{K}_{\alpha\beta, z} c^\dagger_{\alpha, x+z}c_{\beta, x}, \\
            \mathsf{V}_x &:= \sum_{\alpha,\beta,\gamma,\delta}\sum_{\lbrace z_1,z_2,z_3,0\rbrace  \in \mathsf{S}_4 }\mathsf{V}_{\alpha\beta\gamma\delta,z_1z_2z_3}c^\dagger_{\alpha,x+z_1}c^\dagger_{\beta,x+z_2}c_{\gamma,x+z_3}c_{\delta, x}
        \end{align}
    \end{subequations}The sets $S\in \mathsf{S}_4$ in the potential are defined such that 
    \begin{equation}
        \mathsf{S}_4 := \lbrace S \subset \mathbb{Z}^d : |S|\le 4 \text{ and } \mathrm{diam}(S) \le \ell_V \rbrace.
    \end{equation} 
    Here $\ell_0$ is a constant denoting the finite range of $K$, while $\ell_V$ is an interaction range which can be larger.  Without loss of generality, $\ell_V \ge \ell_0$.
    The hopping coefficients $\mathsf{K}_{\alpha\beta,z} = \overline{\mathsf{K}}_{\beta\alpha,-z}$ and in $\mathsf{V}$ must ensure that the relevant operators are Hermitian. 
It is straightforward to see that $[H,N]=0$.
\end{defn}
\begin{defn}[Discrete translation invariance]\label{def:discrete_translation}
    By construction the model above has an exact discrete translation symmetry: \begin{equation}
        T^i H (T^i)^{-1} = H.
    \end{equation}
    The action of $T^i$ on operators is defined as \begin{equation}
        T^i c_{\alpha,x} (T^i)^{-1} = c_{\alpha,x-e_i} \label{eq:TcalphaxT}
    \end{equation}
    where $e_i$ is the unit vector in $\mathbb{Z}^d$ in direction $i$.
\end{defn}

The reason that we introduce two separate length scales $\ell_0$ and $\ell_V$ is  two-fold.  Firstly, we will see in our proof that $\ell_V$ can scale much faster than $\ell_0$ more or less ``for free", so we might as well allow for more generality.   Secondly and more physically, this allows us to choose the effective interaction strength to be significantly amplified on low-energy fermions.  Although we do not attempt to prove the existence (or absence) of fermionic quasiparticles in this model in the parameter regimes we elaborate on below, the choice we make above should help engineer models where the effective interactions between low-energy fermions are extremely strong, while staying within the overall model purview described above; we return to this point at the end of the section.

\begin{defn}[Support-based decomposition] \label{def:support-based}
    Sometimes an alternative way of organizing operators is useful.  A support-based decomposition of an operator (e.g. $V$) is \begin{equation}
        V =: \sum_{S\subset \mathbb{Z}^d} V_S
    \end{equation}
    where each operator in $V_S$ acts non-trivially only on degrees of freedom in subset $S$.  If $V$ is Hermitian, we take each $V_S$ to be Hermitian, without loss of generality.  It is not required that $V_S$ acts on every site inside $S$.

    In this paper, following \cite{YL23}, we will usually implicitly assume that $S$ are oriented simplices, except where we are explicit that this is not the case (usually in Section~\ref{sec:peierls}).   The details of the simplicial decomposition, found in \cite{YL23},  are not important for us.
    \end{defn}
 \begin{defn}[Quasilocal operator]\label{def:quasilocal}
    Operator $A$ is \textbf{quasilocal} if there exists a support-based decomposition (Definition \ref{def:support-based}) and a number $\frac{1}{2}<\beta<1$ such that for some $\kappa>0$, the $\kappa$-norm \begin{equation}
        \lVert A\rVert_\kappa := \inf_{\text{decompositions}}\sup_{x\in\mathbb{Z}^d} \sum_{S\ni x} \lVert A_S\rVert \mathrm{e}^{\kappa \cdot \mathrm{diam}(S)^\beta } < \infty .
    \end{equation}
    The infimum over decompositions is implicitly taken over simplicial decompositions unless stated otherwise.
    We also define the $\kappa$-norm \emph{anchored at} $x\in \mathbb{Z}_L^d$ as: \begin{equation}
        \lVert A\rVert_{\kappa;x} := \inf_{\text{decompositions}} \sum_{X} \lVert A_X\rVert  \mathrm{e}^{\kappa \cdot \mathrm{diam}(X\cup \lbrace x\rbrace)^\beta}.
    \end{equation}
\end{defn}

Note the useful identity \begin{equation}
   \lVert A \rVert_{\kappa^\prime} \le  \lVert A \rVert_{\kappa} \qquad \text{if} \qquad  \kappa^\prime < \kappa   \label{eq:inequality_kappa_norm}
\end{equation}
which we will frequently use later. For the rest of this paper, we will always use $\beta$ to refer to this stretched exponential decay exponent, and the reader should keep this in mind, as it shows up quite frequently.  By construction, the magnitude of coefficients \emph{must} have support on $S$ is suppressed as $\lVert A_S\rVert \le \lVert A\rVert_\kappa \mathrm{e}^{-\kappa \; \mathrm{diam}(S)^\beta}$; therefore, choosing a good decomposition that assigns most weight to small sets $S$ is important.  Lastly, if an upper bound on $\lVert A\rVert_\kappa$ is obtained by choosing a decomposition where $x\in S$ for every $S$, then we may also use the same upper bound for the anchored $\lVert A\rVert_{\kappa;x}$.

Note that we will never act with the infinite-domain operator $H$ on a many-body wave function;  in the infinite-volume limit, states are mathematically defined as linear functionals on the space of local operators.  We will not review this formalism as it is not very relevant for our actual calculations.  In fact, it will often be useful to study the model restricted to a finite-size domain $\mathbb{Z}_L^d$ with periodic boundary conditions.   Although we will ultimately wish to lift the problem to the infinite lattice $\mathbb{Z}^d$, we will be able to do this with controllably small error using Lieb-Robinson bounds (Section \ref{sec:locality}).   The standard finite-size truncation we will consider is the following:
\begin{defn}[Finite-size model]\label{def:finite-size}
    Consider the finite-size lattice $\mathbb{Z}_L^d = \lbrace 0,\ldots, L-1\rbrace^d$, along with the corresponding Brillouin zone $\mathrm{BZ} := (2\pi L^{-1} \mathbb{Z}/(2\pi \mathbb{Z}))^d$.  We introduce Fourier modes \begin{subequations}\begin{align}
        c_{\alpha,q} := \frac{1}{L^{d/2}}\sum_{x\in \mathbb{Z}_L^d}\mathrm{e}^{-\mathrm{i}q\cdot x}c_{\alpha,x}, \\
        c_{\alpha,q}^\dagger := \frac{1}{L^{d/2}}\sum_{x\in \mathbb{Z}_L^d}\mathrm{e}^{\mathrm{i}q\cdot x}c_{\alpha,x}^\dagger.
    \end{align}\end{subequations}
    With these conventions, discrete translation symmetry implies that 
\begin{subequations}\begin{align}
    K &=: \sum_{q\in \mathrm{BZ} } \mathsf{K}_{\alpha\beta}(q) c^\dagger_{\alpha, q}c_{\beta, q}, \\
    V &=: \sum_{q_1,\ldots, q_4 \in \mathrm{BZ}}\widetilde{\mathsf{V}}_{\alpha\beta\gamma\delta,q_1q_2q_3q_4}\delta^{\mathrm{BZ}}_{q_1+q_2,q_3+q_4}c^\dagger_{\alpha,q_1}c^\dagger_{\beta,q_2}c_{\gamma,q_3}c_{\delta,q_4}
\end{align}\end{subequations}
    where we defined the Brillouin zone's indicator function \begin{equation}
        \delta^{\mathrm{BZ}}_{q_1,q_2} := \sum_{n\in \mathbb{Z}^d} \delta_{q_1+2\pi n,q_2}.
    \end{equation}

    We will sometimes find it useful to also define the eigenvalues of $\mathsf{K}(q)$ as \begin{equation}
        \mathrm{spec}(\mathsf{K}(q)) := \lbrace \epsilon_\mu(q)\rbrace_{\mu=1}^m,
    \end{equation}
    where each $\epsilon_\mu(q)$ is chosen to be a continuous function. The unitary transformation to the eigenbasis of $\mathsf{K}(q)$ is denoted by $\mathsf{U}$: \begin{equation}
        c_{\mu,q} := \sum_{\alpha=1}^m \mathsf{U}_{\mu\alpha}(q)c_{\alpha,q}.
    \end{equation} 
    We define the corresponding fermion number operator for each eigenmode:
    \begin{equation}
        n_{\mu,q} := c^\dagger_{\mu,q}c_{\mu,q}.
    \end{equation}
\end{defn}

Where there is potential for confusion, we will write $H_L$ for the Hamiltonian on the finite-size lattice $\mathbb{Z}_L^d$, and $H_\infty$ for the Hamiltonian on $\mathbb{Z}^d$.  For the most part, the technical manipulations in this paper are done on finite-size regions, and we will simply write $H$ in place of $H_L$. 

\begin{defn}[Generalized annihilation/creation operators]\label{def:generalized_c}
    Given a single particle wave function $\phi_{\alpha,x}$ which is normalized (in the $\mathrm{L}^2$ sense $\langle \phi|\phi\rangle = 1$), define the annihilation and creation operators \begin{subequations}\begin{align}
    c(\phi) &:= \sum_{\alpha=1}^m\sum_{x\in \mathbb{Z}_L^d} \phi_{\alpha,x}c_{\alpha,x}, \\
    c^\dagger(\phi) &:= \sum_{\alpha=1}^m\sum_{x\in \mathbb{Z}_L^d} \overline{\phi}_{\alpha,x}c^\dagger_{\alpha,x},
\end{align}\end{subequations}
which obey the simple identities \begin{equation}
    \lVert c(\phi)\rVert = 1 \label{eq:cphi_norm}
\end{equation} along with  \begin{equation}
    \left\lbrace c^\dagger(\phi), c(\psi)\right\rbrace = \langle \phi|\psi\rangle.
\end{equation}
\end{defn}
\subsection{The low-density limit}
There is no reason to expect emergent continuous translation symmetry for a generic state of any interacting lattice model.  Instead, as we described in Section \ref{sec:intro-umklapp}, it is expected that the emergent continuous symmetry is only present in low-density states.  We might further expect that these low-density states must prefer fermions to concentrate in a ``Fermi sea" that does not come close enough to wrapping the Brillouin zone, as in Figure~\ref{fig:umklapp}.   So our first assumption will be:

\begin{assum}[Shape of the dispersion relation]\label{assum:dispersion}
    For the rest of the paper, we assume there exist constants $q_0>0$ and $a>0$ such that \begin{equation}
        \min(\mathrm{spec}(\mathsf{K}(q))) \ge a \left( q^2 - q_0^2\right) , \label{eq:min-spec-K}
    \end{equation}
    where $q^2$ represents the 2-norm of $q\in (-\pi,\pi]^d\subset \mathbb{R}^d$. 

    Similarly, we assume that for any $0<\epsilon_{\mathrm{i}}<\epsilon_{\mathrm{i,max}}$, we have the following inequality for some constant $\widetilde{a}$, and an energy scale $\epsilon_{\mathrm{i,max}}$ we pick later: \begin{equation} \label{eq:epsiloni-size}
        \sum_{\mu,q} \mathbb{I}\left[\frac{\epsilon_{\mathrm{i}}}{2} <\epsilon_\mu(q) <\epsilon_{\mathrm{i}} \right] \ge \mathcal{N}_{\mathcal{A}}:= \left\lfloor  \frac{q_0^{d-2}}{\widetilde{a}}\epsilon_{\mathrm{i}} L^d\right\rfloor.
    \end{equation}
\end{assum}

To understand the second assumption, notice that if the bound in \eqref{eq:min-spec-K} was fairly accurate, the density of single-particle states at the Fermi surface $|q|=q_0$ would be given by (for a single band) \begin{equation}
    \rho_{\mathrm{dos}} = \frac{1}{(4\pi)^{d/2}\mathrm{\Gamma}(d/2)}\frac{q_0^{d-2}}{a} L^d.
\end{equation}
So up to O(1) coefficients, $\widetilde{a}$ measures how accurately our bound in \eqref{eq:min-spec-K} captures the density of single-particle states available at low (but positive) energy.   The precise bound on how large $\epsilon_{\mathrm{i}}$ needs to be is given later in Theorem~\ref{thm:peierls}.  

We also need to assume something about the interactions.  The reason is very simple:  Suppose that an ``adversarial" interaction was chosen to prioritize taking a low-$q$ pair of fermions and pushing it to very high $q$, as in the kinetically off-resonant interaction drawn in  Figure~\ref{fig:SWT}.  If this interaction strength was very negative, then the lowest energy states may likely contain a large density of umklapp-capable fermions even though the naive Fermi sea predicted $K$ would not have allowed it.   To ensure that a similarly sinister obstruction is not possible with seemingly benign interactions, we will also demand that interactions are weak compared to the \emph{overall} bandwidth of the model.  We emphasize that this does \emph{not} assume that the bare interaction scale is perturbatively weak compared to the typical kinetic energy of fermions in a typical low-density state.  On physical grounds, one may ask whether the fermionic density of states is low enough to make the effective interaction small in our model;  this is a challenging question and there are many efforts to understand it using, e.g., non-rigorous RG techniques \cite{Shankar1994RG,MetznerSalmhoferHonerkampMedenSchonhammer2012FRG}.  Given that we have made no assumptions about the shape of the Fermi surface in this model, we will not attempt to settle the issue in the present paper.  Our proof technique will \emph{not} rely on the irrelevance of interactions, so our results would apply to any non-Fermi liquid obeying the assumptions we detail in this section.

\begin{defn}[Energy scales $U$ and $W$]
    Define the single-particle bandwidth
    \begin{equation}
        W :=  \max\left[\max_q(\mathrm{spec}(\mathsf{K}(q))), \;  \lVert \mathsf{K}_x \rVert  \right].
    \end{equation}
    Secondly, there is the maximum interaction energy, which we crudely define through a simplicial, normal-ordered, support-based decomposition of $V$ made out of only quartic monomials ($c^\dagger c^\dagger c c$): \begin{equation}
        U := \inf_{\text{decompositions }V_X}\sup_{x\in \mathbb{Z}^d}\sum_{X \ni x} \lVert V_X\rVert. \label{eq:def_U}
    \end{equation}
    These two scales are \emph{physical inputs} into the problem, and we define \begin{equation}
        u:=\frac{U}{W} > 0
    \end{equation}as their dimensionless ratio. 
\end{defn}
We also define the following dimensionless parameters, for later use: \begin{subequations}\label{eq:define_mathfrak_a_v}
    \begin{align}
        \mathfrak{a} &:= \frac{a}{W}, \\
        \widetilde{\mathfrak{a}} &:= \frac{\widetilde{a}}{W}.
    \end{align}
\end{subequations}

In the finite-size model, suppose that the ground state energy in the domain of size $L$ is given by $E_0$.  Consider any (mixed) state $\rho$ whose energy \begin{equation}
    E = \mathrm{tr}(\rho H) \le E_0 + \mathcal{E} L^d \label{eq:mathcalE-define}
\end{equation} 
where $\mathcal{E}$ denotes the energy density in the excited state. Plugging in the empty state as a variational ansatz shows that \begin{equation}
    E_0 \le 0. \label{eq:E0negative}
\end{equation}  Similarly, define the number density $n$ in this state as \begin{equation}
    n  L^d := \mathrm{tr}(\rho N) .
\end{equation}
We want to focus on the regime where $n/m \ll 1$, where ideally, due to Assumption~\ref{assum:dispersion}, most of the fermions in a typical state are far from the edges of the Brillouin zone, and umklapp scattering is unlikely.  Proving that statement will be  difficult, although it is physically intuitive to the point of seeming ``obvious".  In any case, we can warm-up to this result by establishing some basic thermodynamic properties about this model, in the following two propositions.

    \begin{prop}[Bound on interaction energy]\label{prop:bound_U}
        The following operator inequality holds: \begin{equation}
          -UN\le   V \le UN. \label{eq:prop_bound_U}
        \end{equation}
    \end{prop}
    \begin{proof}
        Pick an allowed simplicial support-based decomposition of $V$ attaining \eqref{eq:def_U}.  Denote \begin{equation}
            N_x:= \sum_{\alpha=1}^m c^\dagger_{\alpha,x}c_{\alpha,x};
        \end{equation}
        similarly define the operator $P_x:= \mathbb{I}[N_x >0]$ to project onto configurations where any particle is present.  
        Notice that since each term in $V$ annihilates the empty state, we may write \begin{equation}
          -\lVert V_X\rVert \sum_{x\in X} P_x \le   V_X \le \lVert V_X\rVert \sum_{x\in X} P_x
        \end{equation}
        as an operator inequality.  We find the following inequality: \begin{equation}
            V = \sum_X V_X \le \sum_{x\in \mathbb{Z}_L^d} P_x\sum_{X\ni x} \lVert V_X\rVert \le U\sum_{x\in \mathbb{Z}_L^d}P_x\le U\sum_{x\in \mathbb{Z}_L^d}N_x = UN.
        \end{equation}
        This provides the second inequality in \eqref{eq:prop_bound_U}, and the other inequality follows analogously.
    \end{proof}

\begin{prop}[Thermodynamic bound] \label{prop:thermo_bound}
Given fixed energy density $\mathcal{E}$ and number density $n>0$,  for sufficiently large $L$, \begin{equation}
    n^{1/d} \le  \max\left( \left(\frac{2\mathcal{E}}{a\mathfrak{c}}\right)^{1/(d+2)},\sqrt{\frac{2(U+aq_0^2)}{a\mathfrak{c}}} \right) \label{eq:thermo_bound}
\end{equation}
where \begin{equation}
    \mathfrak{c} := \frac{4\pi d}{d+2} \left(\frac{\mathrm{\Gamma}(1+d/2)}{m}\right)^{2/d}. \label{eq:def_mathfrakc}
\end{equation}
\end{prop}
\begin{proof}
    In the proof that follows, $\mathrm{o}(1)$ refers to constants that must vanish as $L\rightarrow \infty$.  First, combine \eqref{eq:mathcalE-define} and \eqref{eq:E0negative} with Proposition \ref{prop:bound_U} to find \begin{equation}
        \mathcal{E}L^d \ge \mathrm{tr}(\rho K) + \mathrm{tr}(\rho V) \ge \mathrm{tr}(\rho K) - UL^dn. \label{eq:trrhoKV}
    \end{equation}
Now we need to bound $\mathrm{tr}(\rho K)$, which can proceed following textbook arguments as $L\rightarrow \infty$.  The smallest possible kinetic energy corresponds to a sharp Fermi surface, by Pauli exclusion.  In a sector with fixed $N$, we have the identity \begin{equation}
    \mathrm{tr}(\rho K) \ge \sum_{N \text{ lowest energy }(q,\mu) \in \mathrm{BZ}}\epsilon_\mu(q) \ge mL^d\int\limits_0^{q_{\mathrm{FS}}} \frac{\mathrm{d}^dq}{(2\pi)^d} \; a\left(q^2-q_0^2\right) + \mathrm{o}(L^d), \label{eq:qFS1}
\end{equation}
where $q_{\mathrm{FS}}$ is chosen so that \begin{equation}
    \frac{N}{m} =  L^d\int\limits_0^{q_{\mathrm{FS}}} \frac{\mathrm{d}^dq}{(2\pi)^d}\; = \left(\frac{L}{2\pi}\right)^d \frac{\pi^{d/2} q_{\mathrm{FS}}^d}{\mathrm{\Gamma}(1+d/2)}. \label{eq:qFS2}
\end{equation}
Here we used Assumption \ref{assum:dispersion} which gives a crude lower bound on every candidate fermion's kinetic energy.  Dropping subleading terms in the large $L$ limit for presentational ease, and combining \eqref{eq:def_mathfrakc}, \eqref{eq:qFS1} and \eqref{eq:qFS2}, we find \begin{align}
    \mathrm{tr}(\rho K) &\ge N a \left(\frac{d}{d+2}q_{\mathrm{FS}}^2  - q_0^2\right) = Na \left(\mathfrak{c}n^{2/d} - q_0^2\right). \label{eq:trrhoK}
\end{align}
Combining \eqref{eq:trrhoKV} and \eqref{eq:trrhoK}, \begin{equation}
    \mathcal{E} \ge n\left(a \left(\mathfrak{c}n^{2/d}-q_0^2\right) - U\right),
\end{equation}
or equivalently, \begin{equation}
   a\mathfrak{c}n^{1+2/d} \le   \mathcal{E} + \left(U+aq_0^2\right)n \le 2\max \left(\mathcal{E},  \left(U+aq_0^2\right)n\right),
\end{equation}
which implies \eqref{eq:thermo_bound}.

Finally, to relax the assumption that $N$ is fixed, we can simply replace with $Nn^{2/d}$ with $\mathrm{tr}(\rho N^{1+2/d}L^{-2})$.  Jensen's inequality implies $\mathrm{tr}(\rho N)^{1+2/d}\le \mathrm{tr}(\rho N^{1+2/d})$, which means that we can still use \eqref{eq:trrhoK} as written in the general case.
\end{proof}

The bound in Proposition \ref{prop:thermo_bound} is not meant to be tight at all.  The essential point is that for sufficiently low energy density $\mathcal{E}$, the number density $n$ is necessarily small whenever $q_0$ is small.   We can use this fact to help formally motivate the remaining model assumptions that we carry with us through the rest of the paper.

\begin{assum}[Low-density limit]\label{assum:low-density}
    We assume the existence of a small dimensionless parameter $\eta$ such that the number density\footnote{A precise characterization for $\eta$ will appear in \eqref{eq:eta_inequalities}, but the reader should keep in mind the motivation above.} \begin{equation}
        n^{1/d} \le \mathrm{O}(1) \cdot \eta.
    \end{equation}
    The main small parameter in this problem is $\eta \ll 1$.   All other coefficients such as $u$ will scale sufficiently weakly with $\eta$ in order to prove our main result.   Similarly, we assume that for suitable O(1) constants $C_U$ and $C_U^\prime$, we have the following two inequalities: \begin{subequations}\begin{align}
       u &\le C_U \min \left(\mathfrak{a}^{4d+1} \eta^{12d+2d/\beta} , \;  \mathfrak{a}^{4d+3} \eta^{12d+7} \right) =: \frac{u_{\mathrm{c}}}{2},  \label{eq:define_uc} \\
       u \left(\log \frac{u_{\mathrm{c}}}{u}\right)^2 &\le C_U^\prime \frac{\mathfrak{a}^{d+3}q_0^{d-2} \eta^{3d+7}}{\widetilde{\mathfrak{a}}}. \label{eq:define_CUPrime}
    \end{align}\end{subequations}
    The poor scaling of $u$ with $\eta$ is an artifact of simplifying certain steps in later proofs.  Finally, we restrict the interaction length scale: for O(1) constant $C_{\ell_V}$, we define parameter \begin{equation} \label{eq:define_CLV}
       1\le  \ell_V \le C_{\ell_V}\mathfrak{a}^{-1}\eta^{-3}.
    \end{equation}
    Lastly, we will choose \begin{equation}
        \epsilon_{\mathrm{i,max}} = \frac{4\pi^2}{5}a\eta^2.
    \end{equation}
\end{assum}

Even if we want the interaction to be strictly on-site, there is no harm in choosing a larger value of $\ell_V$, which only serves as a bound on the maximum interaction length.  Of course, we can always restrict interactions to be more local than the bound requires.

Finally, let us return to a question raised above: can parametrically small $u$, consistent with Assumption~\ref{assum:low-density}, be consistent with a fundamentally strongly interacting IR theory?  We see no obstruction to this -- one potential strategy is to engineer higher order van Hove singularities which have strong interactions even when the bare UV interaction scale is parametrically weak \cite{IsobeFu2019}.  Note that we did not require that the IR theory is a metal vs. superconductor, so potential instabilities \cite{OjajarviEtAl2024} of higher-order van Hove singularities are not relevant for the purposes of this paper.  Orbital-ordering quantum critical points \cite{LoLeePhillips2013}, where emergent bosonic degrees of freedom can be made out of bare microscopic fermions, may represent another possibility.   We leave a  systematic analysis to future work.

\section{Main result}\label{sec:main}
We are now ready to state our main result.  In the discussion that follows, we define the microcanonical finite-size density matrix \begin{equation}
    \widetilde{\rho}_E := \frac{\mathrm{\Theta}(E-H_L)}{\mathrm{tr}(\mathrm{\Theta}(E-H_L))}.
\end{equation}
Similarly, we let $\widetilde{\rho}_{E,L}$ denote an arbitrary state on the full lattice Hilbert space with the property that $\mathrm{tr}_{\mathcal{H}}(\widetilde{\rho}_{E,L} A_L) = \mathrm{tr}_{\mathcal{H}_L}(\widetilde{\rho}_E A_L)$, for any operator $A_L$ supported in the embedding of the vertices in $\mathbb{Z}_L^d$ into $\mathbb{Z}^d$.

\begin{thm}[Emergent continuous translation symmetry]\label{thm:main} There exist O(1) constants $c_L$ and $c_e$, and dimensionless $\eta_{\mathrm{c}}$ which may depend on $\mathfrak{a}$ and $\widetilde{\mathfrak{a}}$, such that the following statements hold for any \begin{equation}
    \frac{\sqrt{5}q_0}{2\pi}<\eta<\eta_{\mathrm{c}}. \label{eq:eta_inequalities}
\end{equation} 
    Consider any site $x\in \mathbb{Z}^d$.   Embed the finite-size model $\mathbb{Z}_{L}^d$ centered at $x$, with $\widetilde{L} := \lfloor L/4\rfloor$ with \begin{equation}
        L = \left\lfloor \exp\left(\frac{c_L}{\eta} \log \frac{u_{\mathrm{c}}}{u} \right) \right\rfloor  \label{eq:peierls_L}
    \end{equation} for an O(1) constant $c_{L}$.  If $E_0$ denotes the ground state energy of the finite-size model, suppose that \begin{equation}
        \mathcal{E} = \frac{E-E_0}{L^d}< \mathcal{E}_{\mathrm{max}} :=  c_e \frac{q_0^{d-2} \mathfrak{a}^2 \eta^6}{\widetilde{\mathfrak{a}}(\log \frac{u_{\mathrm{c}}}{u})^2} W, \label{eq:E-E0_below_peierls}
    \end{equation}
    for some O(1) $c_e$.  Let $\rho$ be any mixed state obeying\footnote{The complement of $\mathbb{Z}_{\widetilde{L}}^d$ is understood as embedded in $\mathbb{Z}^d$ in the first term, and $\mathbb{Z}_L^d$ in the second term.} \begin{equation}
        \left\lVert \underset{(\mathbb{Z}_{\widetilde{L}}^d)^{\mathrm{c}}}{\mathrm{tr}} \rho -  \underset{(\mathbb{Z}_{\widetilde{L}}^d)^{\mathrm{c}}}{\mathrm{tr}}\widetilde{\rho}_{E,L} \right\rVert_1 \le \epsilon_\rho.  \label{eq:define_epsilon_rho}
    \end{equation}
    Then there exist quasilocal operators $\widetilde{g}^i_x$,  $\widetilde{\tau}^{ji}_x$, and $\widetilde{\mathfrak{s}}^i_x$ such that \begin{equation}
        \widetilde{P}^i := \sum_x \widetilde{g}^i_x
    \end{equation}
    acts as an approximate generator of spatial translations in the continuum.  Moreover, \begin{equation} \label{eq:thm_main_ward}
        \mathrm{i}[H_\infty,\widetilde{g}^i_x] + \sum_{j=1}^d \left(\widetilde{\tau}^{ji}_x - \widetilde{\tau}^{ji}_{x-e_j}  \right) = \widetilde{\mathfrak{s}}^i_x,
    \end{equation}
    and $\widetilde{\mathfrak{s}}^i_x$, the local source of the non-conservation of momentum component $i$ at $x$, is non-perturbatively small: for times \begin{equation}
        0<t < c_t\eta^{3} L ,\label{eq:t_bound}
    \end{equation} 
    we find 
    \begin{align}
        \mathrm{tr} \left[ \rho \int\limits_0^t \mathrm{d}t^\prime \left( \widetilde{\mathfrak{s}}_x^i(t^\prime) \right)^\dagger  \widetilde{\mathfrak{s}}_x^i(t^\prime) \right] \le  C_{\mathrm{mom}} \delta_{\mathrm{W}} W^2  |t|, \label{eq:thm_small_source}
    \end{align}
    where \begin{equation}
       \delta_{\mathrm{W}} :=  \exp\left(-\frac{a_{\mathrm{mom}}}{\eta}\log \frac{u_{\mathrm{c}}}{u} \right) + \epsilon_\rho
    \end{equation} and $c_t$ are $\eta$-independent constants that can depend on other dimensionless parameters in the problem, $C_{\mathrm{mom}}$ is polynomial $\eta^{-1}$, and $a_{\mathrm{mom}}$ is strictly O(1).
\end{thm}
\begin{proof}
    Provided in Section \ref{sec:thm_proof}.
\end{proof}

One may ask whether Theorem~\ref{thm:main} relies on some kind of ``trick" -- is it the case that there genuinely exist specific pure states where approximate momentum conservation persists for a long time?  The following corollary verifies that no such trick is possible: the Ward identity violation is small at every time, up to a non-perturbatively long time scale, in almost every state.  
\begin{cor}\label{cor:main}
    Work in the setting of Theorem~\ref{thm:main}.  Pick an arbitrary decomposition \begin{equation}
        \widetilde{\rho}_{E,L} =:\sum_\alpha p_\alpha \rho_\alpha , \label{eq:sum_psi_alpha}
    \end{equation}
    where $\rho_\alpha$ are arbitrary density matrices such that the decomposition holds.  Let $\mathbb{P}$ denote the probability measure over $p_\alpha$.  Then for two $\mathrm{poly}(\eta^{-1})$ parameters $A_{\mathbb{P}}$ and $A_t$,   \begin{equation}\label{eq:P_sixt}
        \mathbb{P}\left[ \mathrm{tr}\left( \rho_\alpha \widetilde{\mathfrak{s}}^i_x(t)^\dagger \widetilde{\mathfrak{s}}^i_x(t) \right)  \le A_{\mathbb{P}}\delta_{\mathrm{W}}^{1/4}\;  \text{ for all } |t| \le \min \left( c_t\eta^3 L , \; A_t\delta_{\mathrm{W}}^{-1/8} \right)  \right] \ge 1- 2\sqrt{\delta_{\mathrm{W}}}.
    \end{equation}
\end{cor}
\begin{proof}
    Provided in Section  \ref{sec:cor_proof}.
\end{proof}

The key point of Corollary \ref{cor:main} is that even if, e.g., we decompose the state $\rho$ from Theorem \ref{thm:main} into pure states after reducing into the box of size $\widetilde{L}$, the typical pure states sampled see a non-perturbatively small rate of momentum relaxation.   Moreover, the corollary applies to an arbitrary decomposition of $\widetilde{\rho}_{E,L}$; there is no basis in which momentum conservation appears to be spoiled in typical states.  

The main technical gap which is left open by Theorem~\ref{thm:main} is that we did not directly prove the emergent symmetry in the thermal (KMS) state in the infinite-volume limit.   On physical grounds, we do not expect any serious issues to arise here.  We have prepared ``microcanonical"-like states in non-perturbatively large subsystems, and verified the emergent symmetry on time scales where no quantum correlations can be developed between the local operators in \eqref{eq:thm_main_ward} and the boundaries where we ``glue" the finite-size microcanonical state into the infinite-volume system.   As such, if the analogue of Theorem~\ref{thm:main} does not hold for the infinite-volume Gibbs state, either the nature of the thermal state changes drastically between finite and infinite systems, and/or the canonical and microcanonical ensembles quantitatively differ in their predictions for local observables.   Verifying that the former does not happen may be plausible by following \cite{BrandaoCramer2015EnsembleEquivalence}, although this work relies on an assumption of short-range correlations which we do need to prove Theorem~\ref{thm:main}.   However, in the finite-size system, we are able to pass from our integrated microcanonical ensemble directly to the canonical ensemble, and rule out that potential obstruction.  Define the canonical Gibbs state: \begin{equation}
    \rho_{\beta,L} := \frac{\mathrm{e}^{-\beta H_L}}{\mathrm{tr}(\mathrm{e}^{-\beta H_L})} . \label{eq:gibbs}
\end{equation} 
\begin{cor}\label{cor:canonical}
    Work in the setting of Theorem~\ref{thm:main}.  Then for all \begin{equation}
        \beta > \beta_{\mathrm{c}} := \frac{(m+1)\log2 }{\mathcal{E}_{\mathrm{max}}}, \label{eq:beta_c}
    \end{equation}
    the qualitative conclusion \eqref{eq:thm_main_ward} also holds in the Gibbs state \eqref{eq:gibbs} (up to modified constants), so long as $\eta<\eta_{\mathrm{c}}^{\mathrm{Gibbs}}$.  Here $\eta_{\mathrm{c}}^{\mathrm{Gibbs}}$ is an O(1) constant.
\end{cor}
\begin{proof}
    Provided in Section \ref{sec:canonical_proof}.
\end{proof}

\section{Spatial locality}\label{sec:locality}
The first technical ingredient we need to review is the consequences of spatial locality.  This is captured by the classic Lieb-Robinson Theorem \cite{LiebRobinson1972FiniteVelocity,ChenLucasYin2023SpeedLimits}.  We use the generalization \cite{nachtergaele2017} to fermionic models as well.  

\subsection{Lieb-Robinson bounds}
In the discussion that follows, we write \begin{equation}
    A(t) : = \mathrm{e}^{\mathrm{i}Ht}A\mathrm{e}^{-\mathrm{i}Ht} = \mathrm{e}^{\mathrm{i}t \cdot \mathrm{ad}_H}A.
\end{equation}
When evolution is generated by something other than $H$ (or a unitarily-rotated $H$), we will usually write it out explicitly to avoid confusion.

The importance of spatial locality is easily reviewed by the following simple argument.  Let $A_Y$ be a local operator supported in subset $Y$, and consider an operator such as the Hamiltonian $H$ with a support-based decomposition.  Then \begin{equation}
   \lVert  [H,A_Y] \rVert  \le  \sum_{X: X\cap Y\ne \emptyset } \left\lVert [H_X,A_Y] \right\rVert \le 2 \lVert A_Y\rVert \sum_{X: X\cap Y\ne \emptyset }\lVert H_X\rVert.
\end{equation}
If we use the example of $[V,A_Y]$, then using \eqref{eq:def_U} we could write \begin{equation}
    \lVert [V,A_Y]\rVert \le 2U |Y| \cdot \lVert A_Y\rVert.
\end{equation}
There is by now a substantial literature improving upon these simple ideas to get strong bounds on operator evolution.  Since this paper relies on these techniques but does not largely develop them any further, we will mostly quote important results with citations, but no proofs.   For example, the first major result we will use is the Lieb-Robinson bound \cite{ChenLucasYin2023SpeedLimits}:

\begin{thm}[Lieb-Robinson bounds for local Hamiltonians] \label{thm:LR-local}
    Let $H$ be a strictly local bosonic operator where the restriction to each finite subset has bounded operator norm.   Let $A$ be any bounded local operator supported in region $S\subset \mathbb{Z}^d$;  similarly $A^\prime$ is supported in region $S^\prime$. Then there exist O(1) constants $v_{\mathrm{LR}}$, $\mu$ and $C$ such that if $A$ and/or $A^\prime$ is bosonic, 
    \begin{equation} \label{eq:LR_bound}
        \left\lVert \left[ A(t),A^\prime\right]\right\rVert \le 2\lVert A\rVert \lVert A^\prime\rVert C\min(|\partial S|, |\partial S^\prime|) \mathrm{e}^{-\mu (\mathsf{d}(S,S^\prime)-v_{\mathrm{LR}}t)}.
    \end{equation} 
    For two fermionic operators, one replaces the commutator above with an anticommutator $\lbrace A(t),A^\prime\rbrace$.
\end{thm}
    In particular, if we use $H=K$ from Definition \ref{def:model} in the bound above, we find that for some O(1) constant $c_v$ that depends only on $\ell_0$, \begin{equation}
        v_{\mathrm{LR}} \le c_v W. \label{eq:vLR_W}
    \end{equation}
    If we use the full $H$ from Definition \ref{def:model}, then we can instead use the simple bound\begin{equation}
        v_{\mathrm{LR}} \le c_v W \ell_V. \label{eq:vLR_Lv}
    \end{equation}
\begin{cor}[Lieb-Robinson bound for quasilocal Hamiltonians]\label{cor:LR-quasilocal}
    Suppose $H$ is quasilocal (Definition \ref{def:quasilocal}): $\lVert H\rVert_\kappa < \infty$.   When one observable (e.g. $A$) is bosonic, \eqref{eq:LR_bound} is replaced by \cite{YL23} \begin{equation} \label{eq:LR_bound_quasilocal}
        \left\lVert \left[ A(t),A^\prime\right]\right\rVert \le 2\lVert A\rVert \lVert A^\prime\rVert C\min(|\partial S|, |\partial S^\prime|) \mathrm{e}^{\alpha_{\mathrm{LR}}t - \kappa \mathsf{d}(S,S^\prime)^\beta }.
    \end{equation} 
    where, for an O(1) constant $c_\alpha$, \begin{equation}
        \alpha_{\mathrm{LR}} := c_\alpha \kappa^{-(d+1)/\beta}\lVert H\rVert_\kappa. \label{eq:define_alphaLR}
    \end{equation}

    Another useful form of the Lieb-Robinson bound is as follows: there exists a constant $C^\prime$ such that there exists an approximation $A^{(\ell)}$ supported in the set $S^{+\ell} := \lbrace x\in \mathbb{Z}^d : \mathsf{d}(x,S)\le \ell\rbrace$, for which \begin{align} \label{eq:LR_approx_quasilocal}
        \left\lVert A(t) - A^{(\ell)}(t) \right\rVert \le C^\prime \kappa_0^{-(d-1)/\beta} |\partial S| \mathrm{e}^{\alpha_{\mathrm{LR}}t-(\kappa -\kappa_0)\ell^\beta } \lVert A\rVert.
    \end{align}
\end{cor}

The bound in Corollary \ref{cor:LR-quasilocal} is not tight -- in particular, the commutator must be stretched exponentially small outside of a region of diameter $\mathrm{O}(t)$; see e.g. \cite{chenlucas2019,KuwaharaSaito2020LinearLightCones}.  We will not need to optimize these Lieb-Robinson bounds in this paper to obtain our main results.  The Lieb-Robinson bounds hold as is on the finite-size lattice as well, using the appropriate Manhattan distance for this graph.

\subsection{Spectral filtering}
One of the crucial applications of Lieb-Robinson bounds in this paper will be to perform spectral filtering.  The discussion here follows \cite{YL23} closely.   
\begin{defn}[$\Delta$-diagonal operator]
    Operator $A$ is $\Delta$-diagonal (with respect to $K$) if \begin{equation}
        \Delta \ge \limsup_{n\rightarrow\infty} \left[\frac{\lVert \mathrm{ad}_K^n A\rVert}{\lVert A\rVert }\right]^{1/n}.
    \end{equation}
    More intuitively, $A$ only couples microstates where the total kinetic energy of the fermions differs by at most $\Delta$.
\end{defn}

We quote without proof the following useful result from \cite{YL23}, which built on earlier work \cite{BachmannMichalakisNachtergaeleSims2012Automorphic}.

\begin{defn}[Filter function]\label{def:spectral_filtering}
    Given spectral gap $\Delta$, there exists an even function $w_\Delta(t)$, which is bounded: $0\le w_\Delta(t) <\Delta/\pi $ such that it is normalized: \begin{equation}
        \int\limits_{-\infty}^\infty \mathrm{d}t \; w_\Delta(t) = 1, \label{eq:wt_normalized}
    \end{equation}
    and nearly-exponentially decaying: for $\Delta |t|>\mathrm{e}^{1/\sqrt{2}}$, \begin{equation}
        w(t) \le  2(\mathrm{e}\Delta)^2 |t| \exp\left(-\frac{2\Delta |t|}{7\log^2(\Delta |t|)} \right), \label{eq:wt_decay}
    \end{equation}
    with compact support in the Fourier domain: \begin{equation}
        \widehat{w}(\omega) = 0 \qquad \text{if} \qquad |\omega|>\Delta.
    \end{equation}
    Concretely, for some constants $c_0$ and $c_1$, letting $a_1=c_1\Delta$ and (for $n>1$) $a_n = a_1/n \log^2 n$, \begin{equation}
        w_\Delta (t) := c_0\Delta \prod_{n=1}^\infty \left(\frac{\sin(a_nt)}{a_nt}\right)^2
    \end{equation}
    along with \begin{equation}
        \sum_{n=1}^\infty a_n =\frac{\Delta}{2}.
    \end{equation}

    Similarly, we define its integral: for $t>0$, \begin{equation}
        W_\Delta(t) = -W_\Delta(-t) = \int\limits_t^\infty \mathrm{d}s \; w_\Delta(s).
    \end{equation}
\end{defn}

\begin{prop}[Spectral filtering]\label{prop:spectral_filtering}
Define the following superoperators: \begin{subequations}\label{eq:def_superoperator_PA}
    \begin{align}
        \mathbb{P}A &:= \int\limits_{-\infty}^\infty \mathrm{d}t \; w_\Delta (t) \mathrm{e}^{\mathrm{i}t \cdot \mathrm{ad}_K}A \label{eq:def_superoperator_P}\\
        \mathbb{A}A &:=  \mathrm{i}\int\limits_{-\infty}^\infty \mathrm{d}t \; W_\Delta (t) \mathrm{e}^{\mathrm{i}t \cdot \mathrm{ad}_K}A. \label{eq:def_superoperator_A}
    \end{align}
\end{subequations}
Then $\mathbb{P}A$ is $\Delta$-diagonal and \begin{equation}
    [K, \mathbb{A}A]+A=\mathbb{P}A. \label{eq:KAA}
\end{equation}
\end{prop}
\begin{proof}
    This follows directly from Definition \ref{def:spectral_filtering}; see \cite{YL23} for more details.
\end{proof}

\begin{prop}[Filter function in imaginary time]\label{prop:filter_imaginary}
    There exists O(1) constants $c_\Phi^\prime, c_\Phi>0$ such that, given \begin{equation}
        \Phi(x):= c_\Phi^\prime \exp\left[-\frac{c_\Phi |x|}{\log^2(\mathrm{e}+|x|)}\right],
    \end{equation}
    the following inequality holds: \begin{equation}
        |w_\Delta(t+\mathrm{i}s)| \le \Delta  \mathrm{e}^{\Delta |s|}\Phi(\Delta t).
    \end{equation}
\end{prop}
\begin{proof}
    We begin with the following simple inequality: \begin{equation}
        \left|\frac{\sin (t+\mathrm{i}s)}{t+\mathrm{i}s}\right| \le \frac{\mathrm{e}^{|s|} }{\max(1,|t|)}. \label{eq:sinc_trick}
    \end{equation}
    To derive the bound $\mathrm{e}^{|s|}$, we use that $x^{-1}\sin x = \int_0^1 \mathrm{d}y \cos(yx)$ and bound the integral by the maximum of $|\cos(y(t+\mathrm{i}s))| \le \mathrm{e}^{|s|}$.  Now, \begin{align}
        |w_\Delta(t+\mathrm{i}s) | &\le c_0\Delta \prod_{n=1}^\infty \frac{\mathrm{e}^{2a_n |s|}}{\max(1,a_n|t|)^2 } \le  c_0\Delta \mathrm{e}^{\Delta |s|} \prod_{n=1}^{n_*(t)} \frac{1}{a_n^2t^2} \le c_0\Delta \mathrm{e}^{\Delta |s|}4^{-n_*(t)}
    \end{align}
    where $n_*$ is the maximum value of $n$ for which $c_1\Delta t > 4n\log^2n $. A direct calculation shows that  \begin{equation}
        n_* \ge  \frac{c_1\Delta t}{4 \log^2 (\mathrm{e}+c_1\Delta t)},
    \end{equation}
    so the proposition is proved for suitable $c_\Phi^\prime$ and $c_\Phi$.
\end{proof}
\subsection{Locality bounds for quasilocal operators}
The filter function in Definition \ref{def:spectral_filtering} is not strictly local, and it has weakly sub-exponential tails.  Therefore, the strictly local Lieb-Robinson bounds in Theorem \ref{thm:LR-local} will not apply to many of our manipulations below.  Thankfully, \cite{YL23} has already developed a number of generalizations of Lieb-Robinson bounds that do apply to filtered functions and quasilocal operators.  We will later need to use a number of these results amounting to various generalizations of Theorem~\ref{thm:LR-local} to quasilocal functions, and we collect them here.  These results will also keep track of how filtering modifies quasilocality.  The proofs of all results, unless explicitly given, can be found in \cite{YL23}.

The first result shows that the filtered operators $\mathbb{P}A$ and $\mathbb{A}A$ are quasilocal if $A$ is also quasilocal: \begin{prop}\label{prop:filter_quasilocal}
Let $v_K$ be the bare Lieb-Robinson velocity (Theorem \ref{thm:LR-local}) associated with time evolution by $K$, and \begin{equation}
    \ell_\Delta := 1+c_\ell \frac{v_K}{\Delta} \label{eq:define_ell_Delta}
\end{equation} 
where $c_\ell$ is an O(1) constant.  There exists an O(1) constant $c_\kappa$ such that for all
\begin{equation}
    \kappa < c_\kappa \ell_\Delta^{-\beta }, \label{eq:kappa_lDelta_bound}
\end{equation}
if $A$ is a quasilocal operator with $\lVert A\rVert_\kappa < \infty$,  there exists an O(1) constant $\mathcal{C}$ such that for any $\kappa_0>0$,\footnote{ChatGPT found a typo in \cite{YL23} where an exponent of $d-1$ in the logarithms of Eq. (S40) of that paper should be $d$.} \begin{subequations}
    \begin{align}
        \lVert \mathbb{P}A \rVert_{\kappa - \kappa_0} &\le \mathcal{C} \left(\ell_\Delta  \max (1, \log \kappa_0^{-1}) \right)^d \lVert A \rVert_\kappa, \\
        \lVert \mathbb{A}A \rVert_{\kappa - \kappa_0} &\le \Delta^{-1} \mathcal{C} \left(\ell_\Delta  \max (1, \log \kappa_0^{-1}) \right)^d \lVert A \rVert_\kappa,
    \end{align}
\end{subequations}
These results also hold for the anchored $\kappa$-norm $\lVert \mathbb{P}A_x\rVert_{\kappa;x}$ whenever each term in the operator $A_x$ acts non-trivially on site $x$.
\end{prop}

One small generalization of the results of \cite{YL23} which we will find useful is the following: 
\begin{cor}[Imaginary time offset]\label{cor:imaginary_time}
    Suppose that $\lVert A\rVert_\kappa < \infty$ and $A$ is $\Delta$-diagonal.    Then for any $\kappa_0>0$, \begin{equation}
        \left\lVert \mathrm{e}^{sK} A \mathrm{e}^{-sK}  \right\rVert_{\kappa - \kappa_0} \le  \mathcal{C} \left(\ell_\Delta  \max (1, \log \kappa_0^{-1}) \right)^d \lVert A \rVert_\kappa \mathrm{e}^{3\Delta |s|}. \label{eq:imag_time_kappa_bound}
    \end{equation}
\end{cor}
\begin{proof}
    Because $A$ is $\Delta$-diagonal, the conjugation in imaginary time is well-defined.   The key identity we use is: 
    \begin{lem}
        For $\Delta$-diagonal $A$, \begin{equation}
            A = \int\limits_{-\infty}^\infty \mathrm{d}t \; f_{\mathrm{filter}}(t) \mathrm{e}^{\mathrm{i}t\cdot \mathrm{ad}_K}A \label{eq:A_filter_to_itself}
        \end{equation}
        where \begin{equation}
            f_{\mathrm{filter}}(t):=\frac{w_{\Delta}(t)}{\pi w_{\Delta}(0)}\frac{\sin(2\Delta t)}{ t}
        \end{equation}
    \end{lem}
    \begin{proof}
       As in Definition \ref{def:spectral_filtering}, the integral amounts to a spectral filter.  Letting $\widetilde{w}_{\Delta}(\omega)$ denote the Fourier transform, we see that the filter function is \begin{equation}
           \widetilde{f}_{\mathrm{filter}}(\omega)= \int\limits_{-\infty}^\infty \mathrm{d}\omega^\prime \; \mathrm{\Theta}\left(2\Delta-|\omega^\prime|\right)\frac{\widetilde{w}_{\Delta}(\omega-\omega^\prime)}{2\pi w_{\Delta}(0)}.
       \end{equation} 
       As $\widetilde{w}_\Delta(\omega)$ has compact support, we see that $\widetilde{f}_{\mathrm{filter}}(\omega)=1$ for $|\omega|\le \Delta$, while $\widetilde{f}_{\mathrm{filter}}(\omega)=0$ for $|\omega|\ge 3\Delta$.  Since $A$ is $\Delta$-diagonal, we deduce the identity \eqref{eq:A_filter_to_itself}.
    \end{proof}
    
    Now, \begin{equation}
        \mathrm{e}^{sK} A \mathrm{e}^{-sK} = \int\limits_{\mathbb{R}-\mathrm{i}s}\mathrm{d}t\; f_{\mathrm{filter}}(t+\mathrm{i}s)\mathrm{e}^{\mathrm{i}t\cdot \mathrm{ad}_K}A,
    \end{equation}
    where the $t$ integral is understood in the complex plane and runs from negative to positive real numbers.  The absence of nearby singularities in $f_{\mathrm{filter}}(t)$ allows us to deform the integration contour to the usual real line $\mathbb{R}$, where we can apply Lieb-Robinson bounds. Using Proposition \ref{prop:filter_imaginary} and \eqref{eq:sinc_trick}, 
    we deduce that \begin{equation}
        |f_{\mathrm{filter}}(t+\mathrm{i}s)| \le  \Delta \mathrm{e}^{3\Delta |s|}\Phi(\Delta t) \label{eq:filter_in_imaginary_time}
    \end{equation}
    The same Lieb-Robinson bounds used to prove Proposition \ref{prop:filter_quasilocal} in \cite{YL23} can be applied here,\footnote{Some constants may need to be adjusted because \cite{YL23} used the bound \eqref{eq:wt_decay}, while we use the bound in Proposition \ref{prop:filter_imaginary} instead.  Since they have the same asymptotic form, however, the overall shape of the Lieb-Robinson bound will be identical.} with the additional factor of $\mathrm{e}^{3\Delta s}$; this implies \eqref{eq:imag_time_kappa_bound}.
\end{proof}

The next result shows that commutators of operators with bounded $\kappa$-norms also have bounded $\kappa$-norms, so long as at least one of them is small.  An analogous result holds for short time evolution by one such operator, which will be useful when studying how to generate quasilocal unitaries in the next section.

\begin{prop}[$\kappa$-norm of a commutator]\label{prop:kappa-norm-commutator}
   If $B$ is a bosonic observable obeying \begin{equation}
       \lVert B\rVert_\kappa \le c^\prime \kappa_0^{(3d+1)/\beta} \label{eq:Bkappa_bound}
   \end{equation}
   for some positive O(1) constant $c^\prime$, then for bosonic observable $A$, there exists a finite constant $c$ such that  \begin{equation}
     \max\left(   \left\lVert \mathrm{e}^{\mathrm{i}B}A\mathrm{e}^{-\mathrm{i}B} - A \right\rVert_{\kappa - \kappa_0 } , \; \lVert [B,A]\rVert_{\kappa-\kappa_0} \right)\le c \kappa_0^{-(2d-1)/\beta}\lVert B\rVert_\kappa \lVert A\rVert_\kappa.
   \end{equation}
   The bound on $\lVert [B,A]\rVert_{\kappa-\kappa_0}$ does not require \eqref{eq:Bkappa_bound}. 
\end{prop}
The final useful technical preliminary generalizes Proposition \ref{prop:kappa-norm-commutator} to the anchored norm.
\begin{prop}\label{prop:anchored-kappa-norm-commutator}
There exists an O(1) constant such that, given any bosonic operator $Q$, \begin{equation}
  \lVert [Q,A_{x}]\rVert_{\kappa-\kappa_0;x} \le   c_d \kappa_0^{-d/\beta} \lVert Q\rVert_\kappa \lVert A_{x}\rVert_{\kappa;x} \label{eq:anchored-kappa-commutator}
\end{equation}
The left hand side is \emph{not} evaluated in a simplicial decomposition, and we will not need this property in this paper. 
\end{prop}
\begin{proof} Given any two overlapping sets $Y$ and $Z$, we have the simple identity \begin{equation}
        \mathrm{e}^{(\kappa-\kappa_0)  \mathrm{diam}(Y\cup Z)^\beta } \le  \mathrm{e}^{(\kappa-\kappa_0)  \mathrm{diam}(Z)^\beta  + \kappa \mathrm{diam}(Y)^\beta } .
    \end{equation}
    Therefore, given any operator $Q$ with a support-based decomposition, \begin{align}
        \lVert [Q,A_{x}]\rVert_{\kappa-\kappa_0;x} &\le \sum_{Y,Z \; : \; Y\cap Z \ne \emptyset } \lVert [Q_Y,(A_{x})_Z] \rVert \mathrm{e}^{(\kappa-\kappa_0)  \mathrm{diam}(Y\cup Z\cup \lbrace x\rbrace )^\beta } \notag \\
        &\le 2\sum_{Z}|Z\cup \lbrace x\rbrace | \cdot \lVert Q\rVert _\kappa \mathrm{e}^{(\kappa-\kappa_0)  \mathrm{diam}(Z\cup \lbrace x\rbrace )^\beta  } \lVert (A_{x})_Z \rVert  \notag \\
        &\le \sum_{Z} c_d \kappa_0^{-d/\beta } \cdot \lVert Q\rVert _\kappa \mathrm{e}^{\kappa   \mathrm{diam}(Z\cup \lbrace x\rbrace )^\beta  } \lVert (A_{x})_Z \rVert 
    \end{align}
    where in the third line above, we used the fact that on the lattice $\mathbb{Z}_L^d$ with Manhattan distance, $\mathrm{diam}(Z) \ge \mathrm{O}(|Z|^{1/d})$, and bounded $x^d \mathrm{e}^{-\kappa_0 x^\beta} \le \mathrm{O}(\kappa_0^{-d/\beta})$.\footnote{Notice that in these $\kappa$-norms, we are no longer using simplicial decompositions, which is why we are re-deriving any locality bounds rather than reuse the results from \cite{YL23}.  Notice that this also caused a change to the exponent of $\kappa_0$ relative to Proposition \ref{prop:kappa-norm-commutator}, as the former result required a simplicial decomposition.}  From the definition of the anchored $\kappa$-norm we obtain \eqref{eq:anchored-kappa-commutator}.
    \end{proof}

\section{Emergent momentum density}\label{sec:momentum}
In this section, we will construct a quasilocal operator that represents an approximate conserved momentum density.  The choice of this operator is not particularly special, because intuitively we do the obvious thing and sum up $\sum q_i c^\dagger_{\mu,q}c_{\mu,q}$.   Technically, however, we cannot do that as written, because $q_i$ is badly behaved near the edges of the Brillouin zone; the resulting operator is non-local in space.  We will be able to fix  this issue precisely on the same low-density states where we expect (and will ultimately prove) that umklapp is suppressed.  For the purposes of this section, we neglect interactions in $H$ and focus on building a quasilocal momentum for the free fermions; we will later use Schrieffer-Wolff transformations to dress the simple momentum operator we construct below to account for interactions.

The key mathematical tool we will use are ``Gevrey functions" $G(x)$, whose useful properties are introduced in the proposition below:
\begin{prop}
    Pick any $1<\theta<\beta^{-1}$. Consider the function \begin{equation}
        G(x) := G_1 \mathrm{\Theta}(1-|x|) \exp\left(-\frac{1}{(1-x)^{1/(\theta-1)}} -\frac{1}{(1+x)^{1/(\theta-1)}}  \right),
    \end{equation}
    where the O(1) constant $G_1$ is chosen so that \begin{equation}
        \int\limits_{-\infty}^\infty \mathrm{d}x \; G(x) = 1.
    \end{equation}
    There exists a constant $a_1=\mathrm{\Theta}(1)$ such that \begin{equation}
        \sup_y \left| (\partial_x^n G)(y) \right| < a_1^{n+1}n^{n\theta}. \label{eq:nntheta}
    \end{equation}
\end{prop}
\begin{proof}
    Provided in Section 2 and Appendix A of \cite{mourrat2015globalwellposednessdynamicphi4}; see also references therein.
\end{proof}

\begin{defn}[Momentum]
Let $e_i$ denote a unit vector in the $i^{\mathrm{th}}$ direction in $\mathbb{Z}^d$.  Define the discrete quasilocal derivative matrix \begin{equation} \label{eq:diql}
    (\partial^i_{\mathrm{ql}})_{x,y} := \frac{1}{2}\sum_{r\ge 1}\mathcal{G}_r \left(\delta_{y,x+re_i} - \delta_{y,x-re_i}\right).
\end{equation}where for $r\in\mathbb{N}$ we define \begin{equation}
    \mathcal{G}_y := \frac{2}{\pi}\int\limits_0^\pi \mathrm{d}k \; \mathfrak{p}(k)\sin(yk)
\end{equation}
where the smooth function $\mathfrak{p}(k)$ is given by \begin{equation}
    \mathfrak{p}(k) := k\int\limits_{-13\pi/16}^{13\pi/16}\mathrm{d}k^\prime \; \frac{16}{\pi}G\left(\frac{16(k-k^\prime)}{\pi}\right)
\end{equation}
and obeys \begin{equation}
    \mathfrak{p}(k) = \left\lbrace\begin{array}{ll} k &\  |k| < \frac{3}{4}\pi \\ 0 &\ \frac{7}{8}\pi < |k| < \pi \end{array}\right.. \label{eq:pk=k}
\end{equation}
$\mathfrak{p}(k)$ can be continued to a smooth function on all of $\mathbb{R}$ which is $2\pi$-periodic. 

Then define the momentum density as the following Hermitian operator: \begin{equation}
    g^i_x := -\frac{\mathrm{i}}{2} \sum_{y\in\mathbb{Z}^d}\sum_{\alpha=1}^m (\partial^i_{\mathrm{ql}})_{x,y} \left(c^\dagger_{\alpha,x} c_{\alpha,y}-c^\dagger_{\alpha,y} c_{\alpha,x} \right).  \label{eq:gix_define}
\end{equation}
On the entire space, we can define \begin{equation}
    P^i := \sum_{x\in \mathbb{Z}^d}g^i_x.
\end{equation}
\end{defn}

In the finite-size model, $\mathcal{G}_y$ includes the sum over all $y$ which are equivalent mod $L$: \begin{equation}
    \mathcal{G}_y^{(L)}:=\sum_{n\in\mathbb{Z}}\mathcal{G}_{y+Ln}.
\end{equation}   The following proposition shows that $g^i_x$ can genuinely be interpreted as momentum density from one natural perspective: it counts the momentum naively carried by each fermion (so long as we avoid the edges of the Brillouin zone). 
Indeed in the finite-size model, a direct calculation by Fourier transforming \eqref{eq:gix_define} shows that \begin{equation}
    P^i = \sum_{x\in\mathbb{Z}_L^d}g^i_x= \sum_{\mu=1}^m\sum_{q\in \mathrm{BZ}}\mathfrak{p}(q_i)n_{\mu,q}. \label{eq:finitesize_Pi}
\end{equation}
Importantly, this simple calculation shows us that $P^i$ genuinely acts like a continuous translation generator on the low-energy degrees of freedom.   In particular, consider any function $\varphi$ which has compact support in the Fourier domain: $\varphi_{\alpha,q}=0$ if $|q|\ge 3\pi/4$ whenever $q\in [-\pi,\pi)^d$.\footnote{Of course, strictly in the finite-size model, we would need to make $\varphi_{\alpha,q}$ periodic.}  Then combining \eqref{eq:pk=k} and \eqref{eq:finitesize_Pi} shows that, using $c(\varphi)$ defined in Definition \ref{def:generalized_c},  \begin{equation}
    \mathrm{e}^{\mathrm{i}a^iP^i}c(\varphi)\mathrm{e}^{-\mathrm{i}a^iP^i} = c(\varphi_a) \qquad \text{where}\qquad \varphi_a(x):=\varphi(x+a). \label{eq:momentum_interpolated}
\end{equation}
Notice that $\varphi_a(x)$ is defined even when $a\notin \mathbb{Z}^d$, in which case it is an ``interpolated" translation (which remains quasilocal, due to the below Proposition \ref{prop:momentum_quasilocal} along with Lieb-Robinson bounds).  Exactly when $a\in \mathbb{Z}^d$, this is a perfect translation and agrees with the discrete translation symmetry of the model.

\begin{prop}[Quasilocality of (approximate) momentum]\label{prop:momentum_quasilocal}
     For any $\kappa>0$, $\left\lVert P^i \right\rVert_\kappa < \infty$. 
\end{prop}
\begin{proof}
    We explicitly evaluate $\partial_k^n \mathfrak{p}(k)$;  using \eqref{eq:nntheta} we deduce that \begin{equation}
        \sup_{k^\prime}\left|(\partial_k^n\mathfrak{p})(k^\prime)\right| \le \pi n \left(\frac{16a_1}{\pi}\right)^n n^{(n-1)\theta} + \pi \left(\frac{16a_1}{\pi}\right)^{n+1}n^{n\theta} < 2\pi \left(\frac{16a_1}{\pi}\right)^{n+1}n^{n\theta}. \label{eq:pk_kder_bound}
    \end{equation}
    To see that this implies quasilocality, let us perform the inverse Fourier transform: \begin{equation}
        \mathcal{G}_y = \frac{\mathrm{i}}{\pi}\int\limits_{-\pi}^\pi \mathrm{d}k \; \mathrm{e}^{-iky}\mathfrak{p}(k).
    \end{equation}
    Since $\mathfrak{p}(k)$ has compact support inside the integration domain $[-\pi,\pi)$, we can integrate by parts $n$ times and use the bound \eqref{eq:pk_kder_bound} to find \begin{equation}
        |\mathcal{G}_y| \le 2\pi \left(\frac{16a_1}{\pi}\right)^{n+1}n^{n\theta} |y|^{-n}.
    \end{equation}
    Now choose \begin{equation}
        n = \left\lfloor \left(\frac{\pi |y|}{32a_1}\right)^{1/\theta} \right\rfloor
    \end{equation}
    to deduce that for sufficiently large $|y|$,  \begin{equation}
        |\mathcal{G}_y| \le 32a_1 \cdot 2^{-n}\le 64a_1 \cdot 2^{-(\pi |y|/32a_1)^{1/\theta}}. \label{eq:Gy_decay}
    \end{equation}
    Since this decay beats the growth $\mathrm{poly}(|y|) \mathrm{e}^{\kappa |y|^\beta}$ for any $\beta<1/\theta$, we deduce that the sum in Definition \ref{def:quasilocal} converges, both on the infinite lattice and in the finite-size model.
\end{proof}

\section{Schrieffer-Wolff transformations}\label{sec:SWT}
In this section we construct a preprocessing unitary, known as a Schrieffer-Wolff transformation, which allows us to dress the bare fermions into a form where the suppression of dangerous umklapp is more manifest.

\subsection{Details of the iterative procedure}
To carry out the unitary rotations described above to a high-enough order in perturbation theory, we follow the standard iterative Schrieffer-Wolff procedure \cite{BravyiDiVincenzoLoss2011,AbaninDeRoeckHoHuveneers2017CMP,YL23}.   Similar techniques were used to develop a rigorous theory of quantum metastability in \cite{Yin:2024hjm}. Introduce a formal perturbative bookkeeping parameter $\lambda$ such that \begin{equation}
    H = K+\lambda V;
\end{equation} 
as usual we set $\lambda=1$ at the end of the calculation.  The Schrieffer-Wolff transformation will be chosen as follows:
\begin{defn}[Schrieffer-Wolff transformations]\label{def:SWT}
    A Schrieffer-Wolff transformation \begin{equation}
        U_* := \exp\left(-\sum_{j=1}^{r_*}\lambda^jS_j \right)
    \end{equation}
    $\Delta$-diagonalizes $H$, after rotation, up to order $\lambda^{r_*+1}$: \begin{equation}
        U_* (K+\lambda V)U_*^\dagger = K+D+\lambda^{r_*+1}R,\label{eq:Psomething}
    \end{equation}
    where $D$ is $\Delta$-diagonal and $R$ is a remainder term.  
\end{defn}
For the moment, let us formally write \begin{equation}
    U := \mathrm{e}^{-S(\lambda)}, \label{eq:UeSlambda}
\end{equation}
where the $\lambda$-dependence in anti-Hermitian $S$ is simply used for bookkeeping.  We will let \begin{equation}
    S(\lambda) = \sum_{j=1}^\infty \lambda^jS_j \label{eq:Slambda_taylor}
\end{equation}contain a ``formal" all-orders SWT, even though at the end of the calculation we will only go to finite order.  In particular, we will not check that this series actually converges to infinite order -- this is just a bookkeeping exercise.  Defining \begin{equation}
    S(\lambda):=\mathbb{A}F(\lambda) \label{eq:SAFlambda}
\end{equation}  where Hermitian $F(\lambda)$ is another operator to be determined, \eqref{eq:KAA} gives \begin{equation}
    [K,S] = \mathbb{P}F-F. \label{eq:KSPFF}
\end{equation}
We will define the $\Delta$-diagonal $D_j$ such that \begin{equation}
    \mathbb{P}[F(\lambda)] = \sum_{j=1}^{r_*}\lambda^j D_j + \mathrm{O}\left(\lambda^{r_*+1}\right)=:D. \label{eq:defining_D}
\end{equation}
\eqref{eq:Psomething}, \eqref{eq:KSPFF} and \eqref{eq:defining_D} then imply that \begin{align}
    \mathrm{e}^{-\mathrm{ad}_S}(K+\lambda V) = \lambda \mathrm{e}^{-\mathrm{ad}_S}V +K+D-F +  \sum_{j =1}^\infty \frac{1}{(j+1)!}(-\mathrm{ad}_S)^{j+1} K.
\end{align} 
We can choose $F$ so that \begin{equation}
    F =  \mathrm{e}^{-\mathrm{ad}_S}\lambda V + \sum_{j =1}^\infty \frac{1}{(j+1)!}(-\mathrm{ad}_S)^j (\mathbb{P}F-F). \label{eq:define_F}
\end{equation}
Notice that we can solve this equation iteratively for $F$, order by order in $\lambda$.  For example, we have \begin{subequations}
    \begin{align}
        F_1 &:= V, \label{eq:F1V} \\
        F_2 &:= [V,S_1]+ \frac{1}{2}[\mathbb{P}V-V,S_1] = \frac{1}{2}[\mathbb{P}V+V,\mathbb{A}V],\label{eq:F2V} 
    \end{align}
\end{subequations}
and so on.  

The key point of using a $\Delta$-diagonal transformation are the following two simple, yet crucial, observations.  Firstly, when $\Delta$ is sufficiently small, $\Delta$-diagonal $D$ only admits umklapp scattering when there are high-energy incoming and outgoing fermions.  We will formalize this in Theorem \ref{thm:no_umklapp}.  The other useful property is the following proposition, which we only state for the finite-size model on $\mathbb{Z}_L^d$, which is where we will perform all of our most technical manipulations.
\begin{prop}\label{prop:j+1}
        Every operator in $D_j$ and $R$ may be decomposed as a sum of terms of the form $\delta^{\mathrm{BZ}}_{q_1,\ldots, q_l, q_1^\prime,\ldots, q_l^\prime} c^\dagger_{\alpha_1,q_1^\prime}\cdots c^\dagger_{\alpha_l,q_l^\prime}c^\dagger_{\beta_1,q_1}\cdots c^\dagger_{\beta_l,q_l}$: namely, fermion number is conserved as is crystal momentum.   Moreover, each term in $D_j$ contains at most $j+1$ annihilation operators.
\end{prop}
\begin{proof}
    The first fact is a standard fact which follows from U(1) and discrete translation $\mathbb{Z}_L^d$ symmetries, which will be preserved by $F$ in the SWT.  
    
    As for the second fact, notice that the superoperators $\mathbb{P}$ and $\mathbb{A}$ preserve the number of creation and annihilation operators, which follows from \eqref{eq:def_superoperator_PA} and the fact that the operator $K$ is quadratic.  To see why $F_j$ (and hence $D_j$ and $S_j$) contain at most $j+1$ annihilation (and creation) operators, we may proceed inductively.  \eqref{eq:F1V} establishes the base case $j=1$.  For case $j+1$, notice that \eqref{eq:define_F} gives us contributions to $F_{j+1}$ involving lower order commutators of $F$ and $S$: there will be $k\ge 1$ commutators between terms from lower orders $a_0,\ldots, a_k$ obeying $j+1 = a_0+\cdots + a_k$.  Each commutator removes at least one creation/annihilation operator after normal ordering, so the total number of annihilation operators is bounded by $(a_0+1)+\cdots + (a_k+1) - k \le  (j+1)+1$, which completes the inductive proof.
\end{proof}

\subsection{Locality of the rotated Hamiltonian}
The previous two propositions imply that $K+D_j$ will suppress umklapp whenever typical states ``only have small-$q$ fermions".  Of course, establishing that typical states ``don't have large-$q$ fermions" in an actual interacting model is non-trivial and will be done in Section \ref{sec:peierls}.   It remains to show that the rotation to $K+D_j$ is  not too non-local, because this rotation will also be used to construct the approximately conserved momentum and stress tensor in Section \ref{sec:ward}, which we would like to be quasilocal. The locality of the SWT is established by the theorem below.

\begin{thm}[Locality of the SWT] \label{thm:SWT} Define parameter $V_0$ such that \begin{equation}
    \lVert V\rVert_{\kappa_0} \le V_0  \le U \mathrm{e}^{\kappa_0 [c_{\mathrm{simp}}\ell_V]^\beta}  , \label{eq:define_V0}
\end{equation}
where $c_{\mathrm{simp}}$ is a $d$-dependent O(1) constant characterizing the diameter of the smallest simplex which can enclose an arbitrary subset of a given diameter,  and the two constants \begin{subequations}
    \begin{align}
        \mathcal{C}_1 &:= \max\left(\mathcal{C}\left(\ell_\Delta \log \frac{12r_*}{\kappa_0} \right)^d  , \; 1\right), \\
        \mathcal{C}_2 &:= c \left(\frac{12r_*}{\kappa_0}\right)^{(2d-1)/\beta}.
    \end{align}
\end{subequations}
Suppose that
\begin{equation}
   \frac{V_0}{\Delta} < \min \left( \frac{1}{24\mathcal{C}_1^2\mathcal{C}_2} , \; \frac{c^\prime}{2\mathcal{C}_1} \left(\frac{\kappa_0}{12} \right)^{(3d+1)/\beta} \right) .\label{eq:bound_ustar}
\end{equation}
and that \eqref{eq:kappa_lDelta_bound} holds.
 There exists an order-$r_*$ SWT (Definition \ref{def:SWT}) using $U_* = \mathrm{e}^{-S_*}$ with $S_* := \lambda S_1 + \cdots + \lambda^{r_*} S_{r_*}$ with the following properties: \begin{equation}
     U_* (K+\lambda V)U_*^\dagger =K + \sum_{j=1}^{r_*}\lambda^j D_j + \lambda^{r_*+1}R =: \widetilde{H},
 \end{equation}
 where each $D_j$ is $\Delta$-diagonal and contains at most $(j+1)$-body interaction operators, and both $D_j$ and $R$ are quasilocal: \begin{subequations}
     \begin{align}
         \lVert D_j\rVert_{3\kappa_0/4} \le  \mathcal{C}_1 V_0  \left(\frac{12\mathcal{C}_1^2\mathcal{C}_2V_0}{\Delta}\right)^{j-1} , \label{eq:SWT_Dbound} \\
         \lVert R\rVert_{\kappa_0/2} \le  6\mathcal{C}_1V_0 \left(\frac{24\mathcal{C}_1^2\mathcal{C}_2V_0}{\Delta} \right)^{r_*} . \label{eq:SWT_Rbound}
     \end{align}
 \end{subequations}
\end{thm}
\begin{proof}
The SWT presented using \eqref{eq:UeSlambda}, \eqref{eq:SAFlambda} and \eqref{eq:define_F} makes each $D_j$ $\Delta$-diagonal by construction, and Proposition \ref{prop:j+1} shows that $D_j$ does not contain interactions involving more than $j+1$ fermions.

The rest of the proof is about verifying the quasilocality bounds on $D_j$ and $R$.  It is conceptually straightforward, but a little tedious.  We have to take \eqref{eq:define_F}, and repeatedly apply Proposition~\ref{prop:filter_quasilocal} and Proposition \ref{prop:kappa-norm-commutator} to show that $F_j$, $S_j$ and $D_j$ are all quasilocal. We will not aim for sharp bounds, instead trying to make the proof as readable as possible.

Imagine expanding out \eqref{eq:define_F} to obtain an expression for $F_j$.  We wish to bound $\lVert F_j\rVert_{\kappa_j}$ for a slowly decreasing sequence $\kappa_j$.   If we start with $\kappa_0$-norms, we will consider the sequence \begin{equation}
    \kappa_j := \kappa_0 \left(1-\frac{j-1}{4r_*}\right),
\end{equation}
with $j\in \frac{1}{3}\mathbb{Z}$, 
meaning that the difference between any two values of $\kappa$ is at least $\kappa_0/12r_*$. 


Now consider the defining equation for $F_j$ from \eqref{eq:define_F}. We can upper bound all of the resulting $\kappa$-norms efficiently by employing \eqref{eq:inequality_kappa_norm} and introducing the ``master generating functions" \begin{subequations}
\begin{align}
    \overline{F}(\lambda) &:= \sum_{j=1}^{\infty} \lambda^j \lVert F_j\rVert_{\kappa_{j}}, \\
    \overline{F}^{\mathbb{A}}(\lambda) &:= \sum_{j=1}^{\infty} \lambda^j \lVert \mathbb{A} F_j\rVert_{\kappa_{j+1/3}} \le  \frac{\mathcal{C}_1}{\Delta} \overline{F}(\lambda)  \\
    \overline{F}^{\mathbb{P}}(\lambda) &:= \sum_{j=1}^{\infty} \lambda^j \lVert \mathbb{P} F_j\rVert_{\kappa_{j+1/3}} \le  \mathcal{C}_1 \overline{F}(\lambda) 
\end{align}\end{subequations}
where the inequalities come from Proposition \ref{prop:filter_quasilocal}.  For now, we formally allow the sums above to go to $\infty$ rather than $r_*$ so that the manipulations below are easier to follow;  the eventual truncation to finite orders will be handled carefully shortly.  Because there are at most one added commutators, one application of $\mathbb{P}$ and one application of $\mathbb{A}$ per iteration of the SWT, as in \eqref{eq:F2V},  \eqref{eq:define_F} and Proposition \ref{prop:kappa-norm-commutator} imply that \begin{equation}
    \overline{F} \le \frac{\lambda \lVert V\rVert_{\kappa_0}}{1-\mathcal{C}_2 \overline{F}^{\mathbb{A}}} + \frac{\mathcal{C}_2 \overline{F}^{\mathbb{A}}}{1-\mathcal{C}_2 \overline{F}^{\mathbb{A}}} \left(\overline{F}^{\mathbb{P}}+ \overline{F}\right) \label{eq:overlineF-recursion}
\end{equation}
if we ignore all factorial factors in \eqref{eq:define_F} (which can only worsen the bounds).  Every coefficient in the Taylor series of $\overline{F}$ is bounded by the series $M(\lambda)$ obeying  \begin{equation}
    \sum_{j=1}^\infty \lambda^jM_j = M  = \lambda  V_0 + \frac{3\mathcal{C}_1^2\mathcal{C}_2 }{\Delta}M^2 =:f_1(M). \label{eq:M_equation}
\end{equation}
This can be shown by the following trick: inductively proceed by assuming that $\lVert F_j\rVert_{\kappa_j} \le M_j$ (the base case $j=1$ is obvious).  \eqref{eq:overlineF-recursion} would be consistent if coefficient-wise, $M_j\ge [f_2(M)]_j$ where \begin{equation}
    f_2(M):=  \frac{\lambda V_0 + \mathcal{C}_2\mathcal{C}_1\Delta^{-1}(1+\mathcal{C}_1)M^2}{1-\mathcal{C}_2\mathcal{C}_1\Delta^{-1}M} .
\end{equation}
 Now since \begin{equation}
    f_1(M) - f_2(M) = \frac{2 \mathcal{C}_1\mathcal{C}_2\Delta^{-1}(\mathcal{C}_1-1)M^2}{1-\mathcal{C}_1\mathcal{C}_2\Delta^{-1}M} \ge 0,
\end{equation}
the coefficients of the series in \eqref{eq:M_equation} are an upper bound on the desired coefficients $\lVert F_j\rVert_{\kappa_j}$.

Now we quote the following standard fact from combinatorics \cite{flajolet}: \begin{prop}
    Given a generating function $G(z)$ obeying \begin{equation}
        \sum_{n=0}^\infty z^n G_n = G(z) \le 1+zG(z)^2, \label{eq:GzCatalan-recursion}
    \end{equation}
    we have, if $G_0=G_1=1$, \begin{equation}
        G_n \le \frac{1}{n+1}\left(\begin{array}{c} 2n \\ n \end{array}\right) < 4^n \qquad \text{if $n\ge 1$}.
    \end{equation}
\end{prop}
A straightforward modification of \eqref{eq:GzCatalan-recursion} gives that if $G(z) \le a + bzG(z)^2$, we can rescale $G\rightarrow G/a$ and $z\rightarrow abz$ to deduce $ G_n \le a \left(4ab\right)^n$.
Comparing to \eqref{eq:overlineF-recursion}, and using \eqref{eq:inequality_kappa_norm} and \eqref{eq:defining_D}, we deduce \eqref{eq:SWT_Dbound} from \begin{equation}
    \lVert F_j\rVert_{3\kappa_0/4} \le V_0 \left(\frac{12\mathcal{C}_1^2\mathcal{C}_2V_0}{\Delta}\right)^{j-1}. \label{eq:Fj_bound}
\end{equation}  

Critically, in this argument, we do \emph{not} actually need the series for $\overline{F}$ to converge to all orders in $\lambda$ in order to control the first $r_*$ coefficients in $F_j$, which gave us $D_j$.  Indeed, as in the theorem statement, we will only keep the first $r_*$ orders in $S$.  We would have lost control of the $\kappa$-norms at a finite order because we cannot keep decreasing $\kappa_j$ by a fixed amount.  Hence, we now need to work through the consequences of this truncation, which modifies \eqref{eq:define_F} starting at order $r_*+1$.  Below this order, we can indeed keep the exact iterative formulas for $D_j$ from \eqref{eq:define_F};  what we need to do is control all deviations that arise at order $r_*+1$, which will go into the remainder term $R$ in the SWT.  The remainder of the proof is now about keeping track of $R$ and showing it is quasilocal.

As a first step, we ask what happens when we truncate \begin{equation}
    S = \sum_{j=1}^{r_*}\lambda^j S_j . \label{eq:S_lambda_series}
\end{equation} to finite order.  (Remember that $\lambda=1$ is a bookkeeping parameter.)  We note the bound\begin{equation} \label{eq:S3kappa4}
    \lVert S \rVert_{3\kappa_0/4} = \left\lVert \mathbb{A} \sum_{j=1}^{r_*}F_j \right\rVert_{3\kappa_0/4} \le \frac{\mathcal{C}_1 V_0}{\Delta} \sum_{j=0}^{r_*-1}\left(\frac{12\mathcal{C}_1^2\mathcal{C}_2 V_0}{\Delta} \right)^j <  \frac{2\mathcal{C}_1 V_0}{\Delta} =: s_* < 1,
\end{equation}
which follows from \eqref{eq:bound_ustar} and \eqref{eq:Fj_bound}, using \eqref{eq:inequality_kappa_norm} to lower to $3\kappa_0/4$,  the fact that the geometric series $\frac{1}{2}+\frac{1}{4}+\cdots = 1$, and the above manipulations bounding $\lVert F_j\rVert_\kappa$.   Define the strictly finite order polynomial \begin{equation}
  K+\sum_{j=1}^{r_*^2+1} \lambda^j Z_j  := Z := (K+\lambda V) + \sum_{j=0}^{r_*-1} \frac{(-\mathrm{ad}_S)^j }{(j+1)!}[K+\lambda V,S] = K + \sum_{j=1}^{r_*}\lambda^j D_j + \lambda^{r_*+1}R_Z, \label{eq:Zseries}
\end{equation}
where the last statement comes from the definition of $D_j = \mathbb{P}F_j$, along with \eqref{eq:KSPFF} and \eqref{eq:define_F}.  We also defined $R_Z$ as part of the remainder $R$ in the overall SWT.    Taylor's remainder theorem states that \begin{equation}
    \mathrm{e}^{-S}(K+\lambda V)\mathrm{e}^S - Z = \frac{1}{r_*!}\int\limits_0^1 \mathrm{d}z \;  (1-z)^{r_*} \mathrm{e}^{-zS}(-\mathrm{ad}_S)^{r_*+1}(K+\lambda V)\mathrm{e}^{zS}.
\end{equation}
At $\lambda=1$, we have, for any $\kappa^\prime \ge \kappa_0/12r_*$,   \begin{equation}
    \lVert [K+V,S]\rVert_{3\kappa_0/4 - \kappa^\prime} \le \lVert D-F\rVert_{3\kappa_0/4} + \lVert[V,S]\rVert_{3\kappa_0/4 - \kappa^\prime} \le 2(1+\mathcal{C}_1+\mathcal{C}_2s_*)V_0
\end{equation}
where we used \eqref{eq:KSPFF} along with Proposition \ref{prop:kappa-norm-commutator} in the last inequality.  We may similarly control the remaining $r_*$ commutators with $S$, decreasing $3\kappa_0/4$ to a value at least as large as $7\kappa_0/12$: \begin{equation}
    \lVert (-\mathrm{ad}_S)^{r_*+1}(K+\lambda V) \rVert_{7\kappa_0/12}\le 2(\mathcal{C}_2s_*)^{r_*} (1+\mathcal{C}_1+\mathcal{C}_2s_*)V_0.
\end{equation} Next, comparing \eqref{eq:Bkappa_bound} to  \eqref{eq:bound_ustar}, we may also apply Proposition \ref{prop:kappa-norm-commutator} to the remaining conjugation by $\mathrm{e}^{-zS}$ for every $z\in [0,1]$, decreasing $\kappa$ by a factor $\kappa_0/12$.   Therefore, defining \begin{equation}
    R_{\mathrm{Taylor}} := \mathrm{e}^{-S}(K+\lambda V)\mathrm{e}^S -Z,
\end{equation}we find  \begin{equation} \label{eq:RTaylor_bound}
    \left\lVert R_{\mathrm{Taylor}} \right\rVert_{\kappa_0/2} \le 2\frac{1+\mathcal{C}_2s_*}{(r_*+1)!}  (\mathcal{C}_2s_*)^{r_*} (1+\mathcal{C}_1+\mathcal{C}_2s_*)V_0.
\end{equation}

Notice that the net remainder is $R=R_{\mathrm{Taylor}}+R_Z$.  So we need to show that $R_Z$ is also small.  To do so, it will be useful to formally think of $\lambda$ as a tunable parameter for the remainder of the proof -- this is now acceptable because $Z$ is a finite polynomial and all operators act on a finite-dimensional Hilbert space in the finite-size model.  In the discussion that follows, write $S(\lambda)$ for the series \eqref{eq:S_lambda_series}, along with $F(\lambda)$ and $Z(\lambda)$.  Notice the useful property that a version of Proposition \ref{prop:kappa-norm-commutator} generalizes: assuming $\kappa^\prime \ge \kappa_0/12r_*$ and defining, for quasilocal $A$,  \begin{equation}
    \overline{A}(\lambda)_\kappa  := \sum_{j=1}^{r_*^2+1} \lambda^j \lVert A_j\rVert_\kappa
\end{equation} similar to before, we find a useful sequence of inequalities:
\begin{align}
    \lVert[A(\lambda),B(\lambda)]\rVert_{\kappa - \kappa^\prime} &\le \sum_j\lambda^j \lVert [A,B]_j \rVert_{\kappa-\kappa^\prime}  \le  \sum_{a,b}\lambda^{a+b}\lVert [A_a,B_b]\rVert_{\kappa-\kappa^\prime} \notag \\
    &\le \mathcal{C}_2\sum_{a,b}\lambda^{a+b}\lVert A_a\rVert_{\kappa}\lVert B_b\rVert_{\kappa} = \mathcal{C}_2 \overline{A}(\lambda)_\kappa\overline{B}(\lambda)_\kappa .
\end{align}
Above $[A,B]_j$ denotes the $\lambda^j$ term of $[A(\lambda),B(\lambda)]$.   The reason to do this is the elementary inequality \begin{equation}
    \left\lVert \sum_{j>r_*} Z_j \right\rVert_\kappa \le \lambda^{-(r_*+1)}\overline{Z-K}(\lambda)_\kappa  . \label{eq:simpletrick_RZ_bound}
\end{equation}  
We will thus choose a value of $\lambda \ge 1$ that allows us to show that the left hand side is exponentially small in $r_*$.

Now we use these properties iteratively.  For convenience, let \begin{equation}
    \alpha := \frac{12\mathcal{C}_1^2\mathcal{C}_2V_0}{\Delta} = 6\mathcal{C}_1\mathcal{C}_2s_* <  \frac{1}{2}.  \label{eq:alpha<1/2}
\end{equation}  Again, we have fewer than $3r_*$ consecutive commutators in \eqref{eq:Zseries}, which defines $Z$, so we may simply repeat the above identities to show that \begin{equation}
    \overline{S}(\lambda)_{3\kappa_0/4} \le \lambda \frac{\mathcal{C}_1V_0}{\Delta} \sum_{j=0}^{r_*-1}(\alpha \lambda)^j < \lambda \frac{\mathcal{C}_1 V_0}{\Delta }\frac{1}{1-\alpha \lambda} \label{eq:Slambda3/4bound}
\end{equation}
and similarly, $\overline{F}(\lambda)\le \lambda V_0/(1-\alpha \lambda)$.  Therefore, \begin{equation}
    \overline{Z-K}(\lambda)_{\kappa_0/2} \le \lambda V_0 + \lambda \sum_{j=0}^{r_*-1} \frac{\left(\mathcal{C}_2\overline{S}(\lambda)_{3\kappa_0/4} \right)^j}{(j+1)!}(2(1+\mathcal{C}_1)+\mathcal{C}_2\overline{S}(\lambda))V_0. \label{eq:ZminusKnorm}
\end{equation}
Now notice that from \eqref{eq:bound_ustar}, if we take \begin{equation}
    \lambda = \frac{1}{2\alpha}, \label{eq:lambda=1/2alpha}
\end{equation} since $\mathcal{C}_1 \ge 1$, we can use \eqref{eq:alpha<1/2} and \eqref{eq:Slambda3/4bound} to find, for this choice of $\lambda$,
\begin{equation}
     \mathcal{C}_2\overline{S}(\lambda)_{3\kappa_0/4} < \frac{2\mathcal{C}_1\mathcal{C}_2V_0 \lambda }{\Delta}  \le \frac{1}{12}. \label{eq:C2Slambda3/4}
\end{equation}
Combining \eqref{eq:simpletrick_RZ_bound}, \eqref{eq:ZminusKnorm}, \eqref{eq:lambda=1/2alpha}, and \eqref{eq:C2Slambda3/4} we deduce \begin{equation}
    \lVert R_Z\rVert_{\kappa_0/2}\le \left(\frac{24\mathcal{C}_1^2\mathcal{C}_2V_0}{\Delta}\right)^{r_*} \left(1+ \frac{2(1+\mathcal{C}_1)+\mathcal{C}_2\overline{S}}{1-\mathcal{C}_2\overline{S}}\right)V_0 \le \frac{60}{11}\mathcal{C}_1V_0\left(\frac{24\mathcal{C}_1^2\mathcal{C}_2V_0}{\Delta}\right)^{r_*}. \label{eq:RZ-kappa-bound}
\end{equation}
Similarly, we can apply the bounds $\mathcal{C}_1 \ge 1$ and \eqref{eq:alpha<1/2} to \eqref{eq:RTaylor_bound} to find that \begin{align}
    \left\lVert R_{\mathrm{Taylor}} \right\rVert_{\kappa_0/2} \le 
    3\mathcal{C}_1V_0(\mathcal{C}_2s_*)^{r_*} \le \frac{\mathcal{C}_1 V_0}{4} \left(\frac{24\mathcal{C}_1^2\mathcal{C}_2V_0}{\Delta} .\right)^{r_*}.
    \label{eq:RTaylor_bound_2}
\end{align}
Combining \eqref{eq:RZ-kappa-bound} and \eqref{eq:RTaylor_bound_2} we obtain \eqref{eq:SWT_Rbound}.
\end{proof}

Happily, the SWT rotation $U_*$ we constructed above is quasilocal, and therefore it transforms local operators into quasilocal operators.  We quantify this via the following corollary: 

\begin{cor}[SWT preserves quasilocality]\label{cor:SWT_quasilocal}
    Let $A$ be a strictly local operator supported on $S\subset\mathbb{Z}_L^d$, and $U_*$ be the SWT from Theorem~\ref{thm:SWT}.   Let $\widetilde{A}^{(\ell)}$ be a local approximation to $\widetilde{A} := U_*^\dagger A U_*$ supported in $S^{+\ell}$, as defined in Corollary~\ref{cor:LR-quasilocal}.  Then \begin{equation} \label{eq:corSWT_quasilocal}
        \left\lVert \widetilde{A} - \widetilde{A}^{(\ell )}\right\rVert \le C^\prime |\partial S|  \lVert A \rVert \mathrm{e}^{-\kappa_0\ell^\beta/2},
    \end{equation}
    where \begin{equation}
        C^\prime = C\left(\frac{4}{3\kappa_0}\right)^{(d-1)/\beta} \exp\left( \left(\frac{4}{3\kappa_0}\right)^{(d+1)/\beta} \lVert S_*\rVert_{3\kappa_0/4} \right)  .
    \end{equation}
    
    Let $A_x$ be a quasilocal operator with $\lVert A\rVert_{\kappa;x}<\infty$ for some $\kappa \le \kappa_0/2$.  Then for O(1) constant $C_{\mathrm{dress}}$, \begin{equation}
        \left\lVert U_*^\dagger A_x U_* \right\rVert_{\kappa/2 ;x} \le C_{\mathrm{dress}} \cdot C^\prime \kappa^{-d/\beta} \lVert A_x\rVert_{\kappa;x} .\label{eq:corSWT_quasilocal2}
    \end{equation}
\end{cor}
\begin{proof}
    Use \eqref{eq:S3kappa4}, but not overly-simplifying the final answer, along with the definitions in Theorem~\ref{thm:SWT}.  Apply Corollary \ref{cor:LR-quasilocal} to time evolution for time 1 generated by $S_1+\cdots + S_{r_*}$ from the SWT in Theorem~\ref{thm:SWT}.   Reducing from $3\kappa_0/4$ to $\kappa_0/2$ gives \eqref{eq:corSWT_quasilocal}.

    To prove \eqref{eq:corSWT_quasilocal2}, decompose \begin{equation}
        A_x = \sum_{j=0}^{\lfloor dL/2\rfloor} A_{x,j}
    \end{equation}
    where $A_{x,j}$ is supported in $\lbrace x\rbrace^{+j}$.    Now we may write \begin{equation}
        U_*^\dagger A_x U_*  := \sum_{\ell=0}^{\lfloor dL/2\rfloor} \widetilde{A}_x^{(\ell)} = \sum_{\ell=0}^{\lfloor dL/2\rfloor} \sum_{r=0}^{\ell} \left[ A_{x,r}^{(\ell -r)} -  A_{x,r}^{(\ell -r-1)} \right].
    \end{equation}
    Here we define $A_{x,r}^{(-1)}=0$, so the sum telescopes.  From \eqref{eq:corSWT_quasilocal}, \begin{align}
        \left\lVert \widetilde{A}_x^{(\ell)}\right\rVert_{} &\le \sum_{r=0}^\ell \left\lVert A_{x,r}^{(\ell -r)} -  A_{x,r}^{(\ell -r-1)} \right\rVert_{} \le \sum_{r=0}^\ell \left[ \left\lVert U_*^\dagger A_{x,r} U_* -  A_{x,r}^{(\ell -r-1)} \right\rVert_{}  + \left\lVert A_{x,r}^{(\ell -r)} -  U_*^\dagger A_{x,r} U_* \right\rVert_{}   \right] \notag \\
        &\le 4d C^\prime\sum_{r=0}^\ell (1+2\ell )^{d-1}\mathrm{e}^{-\kappa_0 \max(0,\ell-r-1)^\beta /2}\lVert A_{x,r}\rVert  \notag \\
        &\le 4d C^\prime \mathrm{e}^{\kappa_0/2}\sum_{r=0}^\ell (1+2\ell )^{d-1}\mathrm{e}^{-\kappa \ell ^\beta }\lVert A_{x,r}\rVert  \mathrm{e}^{\kappa r^\beta } \notag \\
        &\le 4d C^\prime \mathrm{e}^{\kappa_0/2} (1+2\ell )^{d-1}\mathrm{e}^{-\kappa \ell ^\beta }\lVert A_{x}\rVert_{\kappa;x}.
    \end{align}
    Since the anchored $\kappa$-norm uses the diameter of a set we may write \begin{align}
         \left\lVert U_*^\dagger A_x U_* \right\rVert_{\kappa/2 ;x} &\le \sum_{\ell=0}^{\lfloor dL/2\rfloor } \mathrm{e}^{(\kappa/2) (2\ell)^\beta}\left\lVert A^{(\ell)}_x \right\rVert \le \mathrm{O}(1)\cdot C^\prime  \sum_{\ell=0}^{\lfloor dL/2\rfloor } \mathrm{e}^{(\kappa/2) (2\ell)^\beta}\left\lVert A_x \right\rVert_{\kappa;x} \mathrm{e}^{-\kappa \ell^\beta }(1+2\ell)^{d-1} \notag \\
         &\le \mathrm{O}(1) \cdot C^\prime \kappa^{-d/\beta}\left\lVert A_x \right\rVert_{\kappa;x} 
    \end{align}
    which completes the proof.
\end{proof}

\section{Microcanonical quantum Peierls condition} \label{sec:peierls}
The next task is to show that in typical low-energy states, we are unlikely to see a large-$q$ fermion capable of umklapp.  Although physically obvious, proving this in a non-perturbative way is not obvious.  This lengthy and technical section will establish this result.

\subsection{Low-energy states without umklapp scattering}

\begin{defn}[Integrated microcanonical ensemble]
    In the finite-size model, define \begin{equation}
        Q_E := \mathrm{\Theta}(E-\widetilde{H}) \label{eq:define_QE}
    \end{equation}along with the finite-size integrated microcanonical ensemble \begin{equation}
        \rho_E := \frac{Q_E}{\mathrm{tr}(Q_E)} =: \frac{Q_E}{\Omega(E)}.
    \end{equation}
\end{defn}
Next, we define the projector $Q_h$, which projects onto states with a bare fermion of energy $\ge 4h$: \begin{equation}
        Q_h := \mathbb{I}\left(\sum_{\mu,q\; : \; \epsilon_\mu(q)\ge 4h} c^\dagger_{\mu,q}c_{\mu,q} \ge 1\right),
    \end{equation}
    along with the probability that this rare event is realized in the finite size box: \begin{equation}
        p_{\mathrm{u}} := \mathrm{tr}(Q_h \rho_E).
    \end{equation}
So long as $h$ is chosen small enough, by Assumption \ref{assum:dispersion}, all fermions not detected by $Q_h$ will lie very far from the edges of the Brillouin zone.  Therefore, we should not see very many umklapp events.  To make this more precise, we can import the technology from Section \ref{sec:momentum}:  
\begin{thm}[No umklapp outside of $Q_h$]\label{thm:no_umklapp}
Assume $h$, $a$ and $q_0$ obey the following inequalities: \begin{equation}
        aq_0^2 < h \le \frac{\pi^2 a}{40(r_*+1)^2}, \label{eq:a_q0_h_inequalities}
    \end{equation} 
    and \begin{equation}
       \Delta \le \frac{h}{6(r_*+1)}. \label{eq:Delta_a_inequality}
    \end{equation}Then there are no umklapp processes when $Q_h=0$: \begin{equation}
        \left[D, P^i \right]=\left[D, P^i \right]Q_h = \left[DQ_h, P^i\right]. \label{eq:DPi_commutator}
    \end{equation}
    In fact, the following stronger property holds: every $j$-body motif of the form $c^\dagger_{\mu_1^\prime,q_1^\prime}\cdots c_{\mu_j,q_j}$  (which has $j\le r_*+1$) in a $\Delta$-diagonal operator obeys the constraint\footnote{Note that the sums in \eqref{eq:mathfrakp-sum} are both 0 on terms in the global $D$.  We will need the stronger version of this equation in Section \ref{sec:ward}.} \begin{equation}
        \mathfrak{p}\left(\sum_{a=1}^{j} (q_{a}^{i\prime} - q_{a}) \right) =  \sum_{a=1}^{j}\left(\mathfrak{p}(q_{a}^{i\prime}) - \mathfrak{p}(q_{a}^i) \right) \label{eq:mathfrakp-sum}
    \end{equation}
    for each spatial component $i$, so long as each $\epsilon_{\mu_a}(q_a)\le 4h$ (or, each $\epsilon_{\mu_a^\prime}(q_a^\prime)\le 4h$).
\end{thm}
\begin{proof}
    The goal is to choose $h$ so that any process violating \eqref{eq:mathfrakp-sum} is impossible if all incoming particles do not have energy $4h$, since such states are annihilated by $Q_h$. Clearly, if \eqref{eq:mathfrakp-sum} holds, then the weaker condition \eqref{eq:DPi_commutator} also holds: in the global operator $D$, all operators have $\sum (q_i^\prime-q_i)\in 2\pi \mathbb{Z}$, so evidently both sides of \eqref{eq:mathfrakp-sum} equal 0.

If every incoming particle has energy at most $4h$, Assumption \ref{assum:dispersion} implies \begin{equation}
    |q_i|^2 \le q_0^2+\frac{4h}{a}.
\end{equation}
$\Delta$-diagonality and the same assumption then imply \begin{equation}
    4hj+\Delta \ge \sum_{a=1}^{j}\epsilon_{\mu_a}(q^\prime_a) \ge \sum_{a=1}^{j}a\left(|q^\prime_a|^2 - q_0^2\right).
\end{equation}
Now notice that if all inequalities in \eqref{eq:a_q0_h_inequalities} and \eqref{eq:Delta_a_inequality} hold: \begin{align}
    \sum_{a=1}^j \left(|q_a| + |q_a^\prime|\right) \le (r_*+1) \left[\sqrt{\frac{5h}{a}} + \sqrt{\frac{5h}{a} + \frac{h}{6a}} \right]\le \pi \left[\frac{1}{\sqrt{8}} + \sqrt{\frac{31}{240}} \right]<\frac{3\pi}{4}.
\end{align}
    Therefore in every term of \eqref{eq:mathfrakp-sum} we may replace $\mathfrak{p}(q^i)=q^i$, in which case the identity is trivial.  An analogous argument holds if all outgoing particles have energy at most $4h$.
\end{proof}

\subsection{Rarity of umklapp-admissible states}
We now define the small parameter $\eta$ such that  \begin{equation}
    \eta := \frac{q_{\mathrm{c}}}{2\pi}:= \frac{1}{2\pi}\sqrt{\frac{5h}{a}}. \label{eq:relate_eta_h}
\end{equation}
Similarly, we define the dimensionless parameter \begin{equation}
    \delta := \frac{\Delta}{W}.
\end{equation}
The main result of this section is the following theorem:

\begin{thm}[$p_{\mathrm{u}}$ is non-perturbatively small] \label{thm:peierls}
    Given Assumption \ref{assum:dispersion} for  $0<\epsilon_{\mathrm{i}}\le h$, and Assumption~\ref{assum:low-density}, and the finite-size model in Definition \ref{def:finite-size}, there exist sufficiently small O(1) $C_\Delta$ and $c_p$ (and $C_U$ from \eqref{eq:define_uc}) such that the following inequalities hold for all $\eta < \eta_{\mathrm{c}}$, where $\eta_{\mathrm{c}}$ is an O(1) number:   \begin{equation}
        p_{\mathrm{u}} \le A_p \exp\left(- \frac{c_p}{\eta}\log \frac{u_{\mathrm{c}}}{u} \right) , \label{eq:pu_peierls}
    \end{equation}
    in a box of size $L$ given by \eqref{eq:peierls_L}, so long as the energy density relative to the ground state energy $E_0$ obeys \eqref{eq:E-E0_below_peierls}, and \begin{equation}
        \delta = C_\Delta \mathfrak{a}\eta^3.
    \end{equation} $A_p$ has at most polynomial dependence on dimensionless parameters such as $\mathfrak{a}$ and $\eta$.
\end{thm}

Proving this result will make up the remainder of the section.  We stress again that the bounds required for the theorem to hold are not expected to be optimal -- with one exception.  The scaling $u^{1/\eta}$ is likely optimized, due to the simple argument given at the beginning of the paper in Figure~\ref{fig:umklapp}:  $\sim 1/\eta$ virtual interactions should indeed be capable of a resonant umklapp scattering process.

\subsection{Energy cost of removing a particle}
We will need to develop a number of technical tools to prove Theorem \ref{thm:peierls}.  The first step is to collect some simple estimates regarding the commutators of the Hamiltonian with fermion operators $c(\phi)$.
\begin{prop}\label{prop:Dc_commutator}
    If $\langle \phi|\phi\rangle = 1$, there exists an O(1) $c_1$, such that for any quasilocal bosonic $D$: \begin{equation}
         \lVert [D,c(\phi)]\rVert \le c_1 \kappa^{-d/2\beta} \lVert D\rVert_\kappa, \label{eq:Dcphicommutator}
    \end{equation}
    as long as $\kappa <1$.
\end{prop}
\begin{proof}
First, let us assume that $D$ is a strictly local operator of range $R$; we will relax this later. Defining $[D,c_{\alpha,x}] =: A_{\alpha,x}$, \begin{equation}
    [D,c(\phi)] = \sum_{x\in \mathbb{Z}_L^d}\sum_{\alpha=1}^m \phi_{\alpha,x} [D,c_{\alpha,x}] = \sum_{x\in \mathbb{Z}_L^d}\sum_{\alpha=1}^m \phi_{\alpha,x} A_{\alpha,x}.
\end{equation}
Next, we use a simple trick \cite{Christiansen_2024} to avoid using the triangle inequality to overly bound the operator norm of the commutator.  Since $A_{\alpha,x}$ are fermionic operators, we know that if $|x-y|>2R$, $\lbrace A_{\alpha,x}, A_{\alpha^\prime,y}\rbrace = 0$ since the two fermionic operators have disjoint support.   As such,  \begin{align}
    \lVert [D,c(\phi)]  \rVert^2 &\le \left\lVert \left\lbrace [D,c(\phi)]^\dagger, [D,c(\phi)]  \right\rbrace\right\rVert =\left\lVert \sum_{x\in \mathbb{Z}_L^d}\sum_{y\; : \; |x-y| \le 2R} \sum_{\alpha,\alpha^\prime} \overline{\phi}_{\alpha,x}\phi_{\alpha^\prime,y} \lbrace A^\dagger_{\alpha,x}, A_{\alpha^\prime,y}\rbrace  \right\rVert \notag \\
    &\le 2\sum_{x\in \mathbb{Z}_L^d}\sum_{y\; : \; |x-y| \le 2R}\sum_{\alpha,\alpha^\prime } |\phi_{\alpha,x}||\phi_{\alpha^\prime,y}| \lVert A_{\alpha,x}\rVert \lVert A_{\alpha^\prime,y}\rVert  \notag \\
    &\le 4\lVert D\rVert_{\kappa=0}^2  \sum_{x\in \mathbb{Z}_L^d}\sum_{y\; : \; |x-y| \le 2R} \sum_{\alpha,\alpha^\prime } 2 |\phi_{\alpha,x}|^2 \le 8m  (4R+1)^d\lVert D\rVert_{\kappa=0}^2
\end{align} 
where $(4R+1)^d$ is a crude upper bound on the number of sites within distance $2R$ of any other site on the square lattice, and the last step uses submultiplicativity along with $\lVert c_{\alpha,x}\rVert = 1$. We are being sloppy about constants above, the crucial thing was just to avoid any explicit volume dependence.

When $D$ is only quasilocal, each $A_{\alpha,x}$ is quasilocal.  Let us organize the operators into scales (grouped by exponentials): \begin{equation}
    A_{\alpha,x} =: \sum_{\ell=0}^{\ell_*} A_{\alpha,x}^{(\ell)}
\end{equation}
where each coefficient in $A_{\alpha,x}^{(\ell)}$ has support in a region whose diameter lies in the interval $(2^{\ell},2^{\ell+1}]$ if $\ell >1$, and $\ell_* = \lceil \log_2 L\rceil $.  We put any remaining short-distance term into $\ell=1$.   Using the triangle inequality we have \begin{align}
    \lVert [D,c(\phi)]\rVert &\le \sum_{\ell=0}^{\ell_*} \left\lVert \sum_{\alpha,x}\phi_{\alpha,x} A_{\alpha,x}^{(\ell)}\right\rVert \le \sum_{\ell=1}^{\ell_*}\sqrt{8m \cdot 6^d}\left(\mathrm{e}^{\kappa-\kappa 2^{\ell \beta }} \lVert D\rVert_\kappa \right) 2^{(\ell+1) d/2} \notag \\
    &\le \mathrm{e} \sqrt{8m\cdot 24^d} \lVert D\rVert_\kappa  \int\limits_0^\infty \mathrm{d}s \; s^{-1+d/2}\mathrm{e}^{-\kappa s^\beta} \notag \\
    &\le \mathrm{e}\sqrt{8m\cdot 24^d} \frac{1}{\beta}\mathrm{\Gamma}\left(\frac{d}{2\beta }\right) \cdot \kappa^{-d/2\beta } \lVert D\rVert_\kappa.
\end{align}
In the first line, we used a crude bound that at scale $2^\ell$, the old constant $(4R+1)^d$ is bounded by $6^d 2^{(\ell+1) d}$.  Collecting the coefficient above as $c_1$, we obtain \eqref{eq:Dcphicommutator} so long as $\kappa=\mathrm{O}(1)$.  In particular as $\kappa \rightarrow 0$, the exponential 
\end{proof}

Now, our intuition is that we should be able to remove a large-$K$ fermion and (on average) lower the energy of any state.  To make this idea precise will take a lot of work, and the first step is simply to find a quasilocal $c(\phi)$ that removes only large-$K$ modes.  Our spectral filtering techniques from Section \ref{sec:locality} imply that this is possible; we now provide an explicit construction.  Our goal in this proof will be to remove fermions with energy $\epsilon_\mu(q) \ge h$, where \begin{equation}
    h < \frac{W}{4} \label{eq:hW4}
\end{equation} is a parameter we will choose later to optimize constants in Theorem \ref{thm:peierls}.   Define the following spectral filter in Fourier space: \begin{equation}
    \widetilde{f}(\omega):= \frac{\widetilde{w}_h(\omega)}{2\pi w_h(0)}  *  \mathbb{I}[3h \le \omega \le h+W].
\end{equation}
where $*$ denotes convolution.  Notice the following useful properties: \begin{equation}
  \widetilde{f}(\omega) = \left\lbrace \begin{array}{ll}
  0 &\ \omega \le 2h \\ 1 &\ 4h \le \omega \le W  \end{array}\right.,    \label{eq:useful_f}
\end{equation}
while the Fourier transform of $\widetilde{f}(\omega)$ is  \begin{equation}
    f(t) = \frac{w_h(t)}{2\pi w_h(0)} \frac{\mathrm{e}^{\mathrm{i}(h+W)t} - \mathrm{e}^{3\mathrm{i}ht}}{\mathrm{i}t}.
\end{equation}
Also define \begin{equation}
    \widetilde{g}(\omega):= \sqrt{\frac{h}{\omega}}\widetilde{f}(\omega),
\end{equation}
along with the single-particle orbital wave functions \begin{equation}
    \varphi_{\alpha,x} := \widetilde{g}(\mathsf{K})|\alpha,x\rangle ,
\end{equation}
and the corresponding annihilation operators \begin{equation}
    \widetilde{c}_{\alpha,x} := c(\varphi_{\alpha,x}) = \frac{1}{L^{d/2}}\sum_{q\in\mathrm{BZ}}\sum_{\mu=1}^m\mathrm{e}^{\mathrm{i}q\cdot x} \overline{\mathsf{U}_{\mu \alpha}}(q) \sqrt{\frac{h}{\epsilon_\mu(q)}} \widetilde{f}(\epsilon_\mu(q)) c_{\mu,q} \label{eq:ctilde_ax}
\end{equation}
Notice that by construction, every $\widetilde{c}_{\alpha ,x}$ only removes fermions whose energy $\epsilon_\mu(q)\ge 2h$, which is exactly what we wanted.  We note that, as is obvious by a pigeon-hole argument, there are linear dependencies amongst $\widetilde{c}_{\alpha,x}$; this is not a problem.

For the discussion that follows, we introduce the superoperator notation \begin{equation}
    \mathbb{T}_s A := \mathrm{e}^{sK}A\mathrm{e}^{-sK},
\end{equation}
with the useful identity \begin{equation}
    \partial_s (\mathbb{T}_sA) = [K,\mathbb{T}_sA]. \label{eq:dsTsA}
\end{equation}
The reason why we introduce $\mathbb{T}_s$ will become clearer as we introduce the repair channel.  The remaining key result of this section is the following simple locality estimate: 
\begin{prop}\label{prop:ctilde-locality}
    For any fermion $c(\phi_x)$ supported entirely at site $x\in\mathbb{Z}_L^d$, \begin{equation}
       | \lbrace c^\dagger(\phi_x), \mathbb{T}_s \widetilde{c}_{\alpha,0}\rbrace | \le  F_x(s)
    \end{equation}
    where there exist constants $c_{\mathrm{LR}}>0$ such that \begin{equation}
        F_x(s) := c_{\mathrm{LR}}\mathrm{e}^{-2hs}\Phi\left(\frac{h|x|}{W}\right). \label{eq:Fxs_LR}
    \end{equation}
    By translation invariance, analogous bounds hold for an operator initially supported anywhere else.
\end{prop}
\begin{proof}
    The idea is to convert \eqref{eq:ctilde_ax} to an equation involving real time evolution.  First use the identity (which holds for any $E>0$) \begin{equation}
        \sqrt{\frac{h}{E}}= \sqrt{\frac{h}{\pi}}\int\limits_0^\infty \mathrm{d}t^\prime \; \frac{\mathrm{e}^{-Et^\prime}}{\sqrt{t^\prime}},
    \end{equation}
    to write \begin{align}
        \mathbb{T}_s \widetilde{c}_{\alpha,x} &= \int\limits_0^\infty \mathrm{d}t^\prime \sqrt{\frac{h}{\pi t^\prime}} \int\limits_{\mathbb{R}-\mathrm{i}s} \mathrm{d}t \; f(t+\mathrm{i}s)\mathrm{e}^{\mathrm{i}(t-\mathrm{i}t^\prime ) \cdot \mathrm{ad}_K}c_{\alpha,x} \notag \\
        &= \int\limits_0^\infty \mathrm{d}t^\prime \sqrt{\frac{h}{\pi t^\prime}} \int\limits_{\mathbb{R}} \mathrm{d}t \; f(t+\mathrm{i}(s+t^\prime))\mathrm{e}^{\mathrm{i}t \cdot \mathrm{ad}_K}c_{\alpha,x}
    \end{align}
    where we shifted the contour integral avoiding any singularities. Now using \eqref{eq:filter_in_imaginary_time}, \begin{equation}
        \left|f(t+\mathrm{i}s) \right| \le \frac{\mathrm{e}^{hs}\Phi(ht)}{2\pi w_h(0)} \mathrm{e}^{-3hs} \cdot 2\min\left(W,\frac{1}{|t|}\right)\le  c_f \mathrm{e}^{-2hs}\frac{W\Phi(ht) }{\max(1,W|t|)}
    \end{equation}
    for O(1) constant $c_f$, we can now apply the Lieb-Robinson bound (Theorem \ref{thm:LR-local}) to control the spatial growth of this operator under time evolution generated by $K$: for O(1) constants $c_f^\prime $, \begin{align}
        F_x(s) &\le 2\int\limits_0^\infty \mathrm{d}t^\prime \sqrt{\frac{h}{\pi t^\prime}} \int\limits_0^\infty \mathrm{d}t \;  c_f^\prime  \mathrm{e}^{-2h(s+t^\prime)}\frac{W\Phi(ht)}{\max(1,W|t|)}  \min\left(1,\mathrm{e}^{\mu (v_{\mathrm{LR}}t - |x|)}\right).
    \end{align}For very large $|x|$, the integral is dominated near $|x|=v_{\mathrm{LR}}t$ which leads to \eqref{eq:Fxs_LR}.  
    
    For small $x$, we can bound $F_x(s) \le \mathrm{e}^{-2hs}$ because we may write \begin{equation}
        \mathbb{T}_s \widetilde{c}_{\alpha,0} = c(\psi_{\alpha,s}).
    \end{equation}
    As described below \eqref{eq:ctilde_ax}, each mode supported in $c(\psi_{\alpha,s})$ has energy $\epsilon_\mu(q) \ge 2h$.   Working in the mode eigenbasis, we deduce that \begin{equation}
       \sqrt{ \langle \psi_{\alpha,s}|\psi_{\alpha,s}\rangle} \le \mathrm{e}^{-2hs}.
    \end{equation}
    Therefore \eqref{eq:Fxs_LR} is also valid for sufficiently large $c_{\mathrm{LR}}$.
\end{proof}

\subsection{The repair channel}
A key technical ingredient in proving the microcanonical Peierls repair is to show that there exists a quantum channel that efficiently removes ``UV" fermions.   In particular, let us consider an abstract fermionic operator $A$ that removes one net fermion: \begin{equation}
    [N,A] = -A.
\end{equation}
At a very high level, the goal is to consider a Lindbladian process that corresponds to evolving with an $A$ which removes large-$K$ fermions, such as $\widetilde{c}_{\alpha,x}$.  Unfortunately, we will see that a more sophisticated channel will be required in order to get strong Peierls repair bounds.  We first begin by trying this naive choice and seeing what goes wrong.  

\subsubsection{First order repair}
To start, imagine a channel that is generated from time evolution under a Lindbladian made out of jump operators (we return to the actual choice of channel in Section \ref{sec:repair_channel_make}).  Define the notation \begin{subequations}
    \begin{align}
        \mathcal{D}_A(\rho) &:= A\rho A^\dagger - \frac{1}{2}\left\lbrace A^\dagger A , \rho \right\rbrace, \label{eq:define_mathcal_DA}\\
        \mathcal{D}_A^\dagger (H) &= A^\dagger H A - \frac{1}{2}\left\lbrace A^\dagger A , H \right\rbrace = \frac{1}{2}A^\dagger [H,A] + \frac{1}{2}[A^\dagger, H]A. \label{eq:DdaggerA}
    \end{align}
\end{subequations}
\eqref{eq:DdaggerA} makes $\mathcal{D}_A^\dagger$ have a manifestly quasilocal action when $A$ is quasilocal. 

A natural choice of candidate Lindbladian is generated by the channel \begin{equation}
    \mathcal{L}_0 := \sum_{q \in \mathrm{BZ}}\sum_{\mu=1}^m \widetilde{f}(\epsilon_\mu(q))^2 \mathcal{D}_{c_{\mu,q}}. 
\end{equation}
Next let us understand how the average energy of a state changes after a bit of evolution by $\mathcal{L}_0$. 
\begin{prop} \label{prop:first_step_repair_bound}
    The following inequality holds: \begin{equation}
        \mathcal{L}_0^\dagger (K+D) \le -\frac{1}{2}\overline{C}_0 + \overline{B}_0 \label{eq:first_step_repair_bound}
    \end{equation}where we define \begin{subequations}
        \begin{align}
            \overline{C}_0 &:= \sum_{q \in \mathrm{BZ}}\sum_{\mu=1}^m \widetilde{g}(\epsilon_\mu(q))^2 \epsilon_\mu(q) c^\dagger_{\mu,q}c_{\mu,q}, \\
            \overline{B}_0 &:= \frac{1}{2h} \sum_{x \in \mathbb{Z}_L^d}\sum_{\alpha=1}^m [D,\widetilde{c}_{\alpha,x}]^\dagger [D,\widetilde{c}_{\alpha,x}]. \label{eq:B0_def}
        \end{align}
    \end{subequations}
    $\overline{C}_0$ is proportional to the rate at which fermions with kinetic energy $\ge 2h$ are lost from the system, whereas $\overline{B}_0$ is a potential rate at which energy is injected into the system by adjusting the interactions.  
\end{prop}
\begin{proof}
    Using \eqref{eq:DdaggerA} we see that \begin{subequations}
        \begin{align}
            \mathcal{D}_{c_{\mu,q}}^\dagger(K) &:= -\epsilon_\mu(q) c^\dagger_{\mu,q}c_{\mu,q}, \\
            \mathcal{D}_{c_{\mu,q}}^\dagger(D) &:= \frac{1}{2}c^\dagger_{\mu,q}[D,c_{\mu,q}] + \frac{1}{2}[c^\dagger_{\mu,q},D]c_{\mu,q} \le \frac{1}{2}\left(\epsilon_\mu(q) c^\dagger_{\mu,q}c_{\mu,q} + \frac{[D,c_{\mu,q}]^\dagger [D,c_{\mu,q}]}{\epsilon_\mu(q)} \right)
        \end{align}
    \end{subequations}
    where the operator inequality follows from completing the square.  Since we will only apply the second inequality to modes with $\widetilde{g} \ne 0$, i.e. those with $\epsilon_\mu(q)>0$, the second inequality is valid as written. Next, use  the completeness relation for switching from $(\mu,q)$ to $(\alpha,x)$ bases along with \eqref{eq:ctilde_ax} and \eqref{eq:B0_def} to obtain  \begin{align}
       \overline{B}_0 &= \sum_{q, q^\prime \in \mathrm{BZ}}\sum_{\mu,\mu^\prime,\alpha=1}^m \sum_{x \in \mathbb{Z}_L^d} \frac{\mathrm{e}^{\mathrm{i}x\cdot (q^\prime-q)}}{L^d} \frac{\widetilde{f}(\epsilon_\mu(q))\widetilde{f}(\epsilon_{\mu^\prime}(q^\prime))}{2\sqrt{\epsilon_\mu(q)\epsilon_{\mu^\prime}(q^\prime)}}\mathsf{U}_{\mu^\prime \alpha}(q^\prime)\overline{\mathsf{U}_{\mu\alpha}}(q) [D,c_{\mu^\prime,q^\prime}]^\dagger [D,c_{\mu,q}] \notag \\
       &= \sum_{q \in \mathrm{BZ}}\sum_{\mu=1}^m\frac{\widetilde{f}(\epsilon_\mu(q))^2}{2\epsilon_\mu(q)}[D,c_{\mu,q}]^\dagger [D,c_{\mu,q}].
    \end{align}
    Combining these formulas together we obtain \eqref{eq:first_step_repair_bound}.
\end{proof}
That the first term in \eqref{eq:first_step_repair_bound} is negative is a good sign -- it suggests that we indeed are removing kinetic energy from the system.   When $h$ is sufficiently large compared to $U$, we may even be able to guarantee that energy is removed.  However, the problem is that $\overline{B}_0$ is not extremely small, and (as we will see) this would make it challenging to prove Theorem \ref{thm:peierls} with a strong bound on the likelihood of detecting an energetic fermion.  Therefore, we will need a more sophisticated channel that reduces the positive coefficient in \eqref{eq:first_step_repair_bound}.

\subsubsection{Higher order corrections to the repair}
The key strategy to fix the problem identified above will be to write $\mathcal{L}_1 = \mathcal{L}_0 + \cdots $ where we will add additional terms that cancel $\overline{B}_0$ in the inequality \eqref{eq:first_step_repair_bound}.  We will iterate this process repeatedly until the positive correction is acceptably small.

To see how this can work, we choose a fermionic quasilocal $A$ with the property that for a fixed $\Omega>0$ (whose explicit value we will eventually fix in the proof of Theorem \ref{thm:peierls}), \begin{equation}
    \lim_{s\rightarrow \infty } \left( \mathrm{e}^{\Omega s} \lVert \mathbb{T}_s A \rVert   \right) < \infty . \label{eq:TsA_exponential_decay}
\end{equation}
 We also introduce the following superoperators, which are guaranteed to exist due to \eqref{eq:TsA_exponential_decay}:  \begin{equation}
        \mathcal{G}_A(\rho) := 2\Omega \int\limits_0^\infty \mathrm{d}s \; \mathrm{e}^{\Omega s}\mathcal{D}_{\mathbb{T}_sA}(\rho).
    \end{equation}
 Lastly, we introduce the operators, which again all exist due to \eqref{eq:TsA_exponential_decay}: \begin{subequations}\begin{align}
    Z_A &:= 2\Omega \int\limits_0^\infty \mathrm{d}s \; \mathrm{e}^{\Omega s} \left(\mathbb{T}_sA\right)^\dagger \mathbb{T}_sA, \label{eq:ZA_define} \\
    C_A &:= \frac{\Omega}{2}Z_A + \Omega A^\dagger A, \label{eq:def_CA} \\
    B_A &:= 2\int\limits_0^\infty \mathrm{d}s  \; \mathrm{e}^{\Omega s} [D,\mathbb{T}_sA]^\dagger [D,\mathbb{T}_sA].
\end{align}\end{subequations}
The key facts are that \begin{equation}
    C_A \ge \frac{\Omega}{2}Z_A \ge 0 \label{eq:CAZA2}
\end{equation}along with the following proposition: 
\begin{prop}\label{prop:GAdaggerK+D}
    The following operator inequality holds: \begin{equation}
        \mathcal{G}_A^\dagger (K+D) \le -\frac{1}{2}C_A - \frac{\Omega}{2}A^\dagger A + B_A. \label{eq:GAdaggerK+D}
    \end{equation}
\end{prop}
\begin{proof}
    First we evaluate $\mathcal{G}_A^\dagger(K)$: using \eqref{eq:dsTsA} and \eqref{eq:DdaggerA}, \begin{align}
        \mathcal{G}_A^\dagger(K) &= \Omega\int\limits_0^\infty \mathrm{d}s \; \mathrm{e}^{\Omega s} \left((\mathbb{T}_sA)^\dagger [K,\mathbb{T}_sA] + [K,\mathbb{T}_sA]^\dagger \mathbb{T}_sA \right) \notag \\
        &= \Omega\int\limits_0^\infty \mathrm{d}s \; \mathrm{e}^{\Omega s} \left((\mathbb{T}_sA)^\dagger  \partial_s (\mathbb{T}_sA) + \left(\partial_s (\mathbb{T}_sA)^\dagger \right) \mathbb{T}_sA \right)= - \Omega A^\dagger A -\frac{\Omega}{2}Z_A = -C_A \label{eq:GAdaggerK}
    \end{align}
    where we integrated by parts in the second line.  Then, using \eqref{eq:DdaggerA}, \begin{align}
        \mathcal{G}_A^\dagger(D) &= \Omega\int\limits_0^\infty \mathrm{d}s \; \mathrm{e}^{\Omega s}\left((\mathbb{T}_sA)^\dagger [D,\mathbb{T}_sA] + [D,\mathbb{T}_sA]^\dagger \mathbb{T}_sA \right) \notag \\
        &\le \int\limits_0^\infty \mathrm{d}s \; \mathrm{e}^{\Omega s}\left(\frac{\Omega^2}{2} (\mathbb{T}_sA)^\dagger \mathbb{T}_sA + 2[D,\mathbb{T}_sA]^\dagger[D,\mathbb{T}_sA]  \right) = \frac{\Omega}{4}Z_A +B_A \label{eq:GAdaggerD}
    \end{align} 
    where the second line uses a completing the squares identity.  Combining \eqref{eq:GAdaggerK} and \eqref{eq:GAdaggerD} we find \eqref{eq:GAdaggerK+D}.
\end{proof}

Now the strategy is clear.   Let us write \begin{equation}
    A_{1; \alpha,x} := \frac{1}{\sqrt{h\Omega }}[D,\widetilde{c}_{\alpha,x}],
\end{equation}
and \begin{equation}
    \mathcal{L}_1 := \sum_{\alpha=1}^m \sum_{x\in\mathbb{Z}_L^d}\mathcal{G}_{A_{1;\alpha,x}},
\end{equation}
so that after combining Proposition \ref{prop:first_step_repair_bound} and Proposition \ref{prop:GAdaggerK+D}:  \begin{align}
    \left(\mathcal{L}_0+\mathcal{L}_1\right)^\dagger(K+D) &\le -\frac{1}{2}\overline{C}_0 + \overline{B}_0 - \sum_{\alpha=1}^m \sum_{x\in \mathbb{Z}_L^d}\left( \frac{1}{2}C_{A_{1;\alpha,x}} +  \frac{\Omega}{2h\Omega } [D,\widetilde{c}_{\alpha,x}]^\dagger[D,\widetilde{c}_{\alpha,x}] - B_{A_{1;\alpha,x}}  \right) \notag \\
    &\le -\frac{1}{2}\left(\overline{C}_0+\overline{C}_1\right) + \frac{\Omega}{2} \int \mathrm{d}\mu_2(\sigma_2) \; A_{2;\sigma_2}^\dagger A_{2;\sigma_2} \label{eq:L1daggerK+D}
\end{align}
where we define \begin{equation}
    \overline{C}_1 := \sum_{\alpha=1}^m\sum_{x\in\mathbb{Z}_L^d} C_{A_{1;\alpha,x}} \ge 0
\end{equation}
and we package the labels $(\alpha,x,s) \rightarrow \sigma_2$ along with  the integration measure $\int \mathrm{d}\mu_2 = \sum_\alpha\sum_x \int_0^\infty  \mathrm{d}s$, so that \begin{equation}
    A_{2;\sigma} :=  \frac{2}{\sqrt{\Omega}}\mathrm{e}^{\Omega s/2}[D,\mathbb{T}_sA_{1;\alpha,x}].
\end{equation}  

This last bit of bookkeeping is useful because it makes clear how to iterate this procedure to higher orders.  For example at second order, we will interpret each $\sigma_1$ label from the previous iteration as labeling a new operator that we need to remove, so we will add more $\mathcal{G}$ channels to compensate for the positive offset in \eqref{eq:L1daggerK+D}.  After $n-1$ orders of this iteration, if we choose for the next order  \begin{subequations}\begin{align}
A_{n;(\sigma_{n-1},s_{n-1})} &:= \frac{2}{\sqrt{\Omega}} \mathrm{e}^{\Omega s_{n-1}/2}[D, \mathbb{T}_{s_{n-1}}A_{n-1;\sigma_{n-1}}] \label{eq:define-An} \\
    \mathcal{L}_n &:= \int \mathrm{d}\mu_n(\sigma_n)\; \mathcal{G}_{A_{n;\sigma_n}}, \\
    \overline{C}_n &:= \int \mathrm{d}\mu_n(\sigma_n)\; C_{A_{n;\sigma_n}},
\end{align}\end{subequations}
then repeatedly applying Proposition \ref{prop:GAdaggerK+D} leads to \begin{equation} \label{eq:Lndagger_K+D}
    \left(\sum_{j=0}^n \mathcal{L}_j \right)^\dagger (K+D) \le -\frac{1}{2}\sum_{j=0}^n \overline{C}_j + \frac{\Omega}{2}\int \mathrm{d}\mu_{n+1}(\sigma_{n+1}) \; A^\dagger_{n+1;\sigma_{n+1}}A_{n+1;\sigma_{n+1}}.
\end{equation}

\subsubsection{Quasilocality of the repair generator}
Our next goal is to show that under certain conditions, the remaining positive term in \eqref{eq:Lndagger_K+D} can indeed become very small, at least up to a very high order in perturbation theory.   In order to show this, it is helpful to keep track of the locality of $A_{n;\sigma_n}$.  For this we introduce a new notion of $\kappa$-norm that is more suitable for the structure of the repair generator $\mathcal{L}_n$: 
\begin{defn}[Repair $\kappa$-norm]\label{def:anchor}
    Let $\sigma_n = (x, \overline{\sigma}_n)$.  Given the collection of operators $\lbrace A_{n;(x;\overline{\sigma}_n)}\rbrace$, we define the \emph{repair norm} \begin{equation}
        \mathsf{A}_{n, \kappa }(s) := \sup_{x\in \mathbb{Z}_L^d} \sqrt{\int \mathrm{d}\mu_n(\overline{\sigma}_n)\;   \lVert \mathbb{T}_s A_{n;(x,\overline{\sigma}_n)}\rVert_{\kappa,x}^2 } . \label{eq:Ankappa_def}
    \end{equation}
\end{defn}
For later purposes, we also note the simple sequence of inequalities \begin{equation}
    \lVert A \rVert \le \sum_X \lVert A_X\rVert \le \lVert A\rVert_{\kappa;x}. \label{eq:operatornorm-to-kappanorm}
\end{equation}

\begin{prop}\label{prop:repair_decay}
Choose parameters so that \begin{align}\label{eq:Omega_h_inequalities}
        \Omega &\le h.
    \end{align}
    For the families of $\lbrace A_n\rbrace$ defined in \eqref{eq:define-An}, there exists an O(1) constant $\mathcal{C}_*^\prime$ such that for every $1\le n\le r_*+1$, and any $s\in[0,\infty)$, \begin{equation} \label{eq:An_exp_decay}
        \mathsf{A}_{n, \kappa-n\kappa/2(r_*+1)}(s) \le  \mathcal{C}_* \vartheta^n \mathrm{e}^{-(2h-3n\Delta)s}
    \end{equation}
    where \begin{subequations}\begin{align}
    \mathcal{C}_* &:= \mathcal{C}_*^\prime \left(\frac{W}{h}\right)^d, \\ 
        \vartheta &:= \frac{\sqrt{2}\mathcal{C}\lVert D\rVert_\kappa}{\sqrt{h\Omega}} \left(\ell_\Delta \max\left(1,\log \frac{4(r_*+1)}{\kappa}\right)\right)^d  \left(\frac{4(r_*+1)}{\kappa}\right)^{d/\beta}\label{eq:define_vartheta}
        \end{align}
    \end{subequations}
\end{prop}
\begin{proof}
    Let $\kappa_1 = \kappa/4(r_*+1)$ for simplicity.  Using Proposition \ref{prop:anchored-kappa-norm-commutator}, \begin{align}
    \lVert \mathbb{T}_{s_n}A_{n;(x,\overline{\sigma}_n)}\rVert_{\kappa-2n\kappa_1;x} &= \frac{2}{\sqrt{\Omega}} \mathrm{e}^{\Omega s_{n-1}/2} \left\lVert \left[\mathbb{T}_{s_n}D, \; \mathbb{T}_{s_n+s_{n-1}}A_{n-1;(x,\overline{\sigma}_{n-1})}\right]\right\rVert_{\kappa-2n\kappa_1;x} \notag \\
    &\le \frac{2}{\sqrt{\Omega}} \mathrm{e}^{\Omega s_{n-1}/2} c \kappa_1^{-d/\beta}\lVert \mathbb{T}_{s_n}D\rVert_{\kappa-(2n-1)\kappa_1} \notag \\
    &\qquad \cdot \lVert \mathbb{T}_{s_n+s_{n-1}}A_{n-1;(x,\overline{\sigma}_{n-1})}\rVert_{\kappa-2(n-1)\kappa_1;x} \notag \\
    &\le \frac{2\mathcal{C}}{\sqrt{\Omega}} \mathrm{e}^{\Omega s_{n-1}/2} c \kappa_1^{-d/\beta}\left(\ell_\Delta \max\left(1,\log \frac{1}{\kappa_1}\right)\right)^d\mathrm{e}^{3\Delta s_{n}}\lVert D\rVert_\kappa \notag \\
    &\qquad \cdot \lVert \mathbb{T}_{s_n+s_{n-1}}A_{n-1;(x,\overline{\sigma}_{n-1})}\rVert_{\kappa-2(n-1)\kappa_1;x}. 
\end{align}
The final inequality used Corollary \ref{cor:imaginary_time}.  If we iterate this procedure down to the base order $n=0$, we find \begin{align}
    \lVert \mathbb{T}_{s_n}A_{n;(x,\overline{\sigma}_n)}\rVert_{\kappa-2n\kappa_1;x} \le \frac{1}{2\sqrt{h}} \left(\sqrt{2h}\vartheta  \right)^n \lVert \mathbb{T}_{s_1+\cdots +s_n}\widetilde{c}_{\alpha,x}\rVert_{\kappa;x} \mathrm{e}^{3\Delta ns_n} \prod_{j=1}^{n-1} \mathrm{e}^{(3\Delta(n-j)+\Omega/2)s_j}.
\end{align}
\begin{lem}\label{lem:Twidetildec}
      Suppose that \begin{equation}
        \kappa  < \min\left(\left(\frac{h}{W}\right)^\beta , \; \frac{c_\kappa}{\ell_\Delta^\beta}\right). \label{eq:kappaWhbeta<1}
    \end{equation} Then there exists an O(1) constant $\mathcal{C}_0$ such that \begin{equation}
        \lVert \mathbb{T}_{s} \widetilde{c}_{\alpha,x}\rVert_{\kappa;x} \le \mathcal{C}_0 \left(\frac{W}{h}\right)^d \mathrm{e}^{-2hs}. \label{eq:Ankappax_bound2}
    \end{equation}
\end{lem}
\begin{proof}
    This follows from Proposition \ref{prop:ctilde-locality}, which implies that \begin{align}
        \lVert \mathbb{T}_s \widetilde{c}_{\alpha,x}\rVert_{\kappa;x} &\le  \mathrm{e}^{-2hs}c_{\mathrm{LR}}\sum_{y\in \mathbb{Z}_L^d} \mathrm{e}^{\kappa |y|^\beta}\Phi\left(\frac{h}{W}|y|\right) \notag \\
        &< c_{\mathrm{int}} c_{\mathrm{LR}} \mathrm{e}^{-2hs} \int \mathrm{d}^du \left(\frac{W}{h}\right)^d \exp\left(\kappa \left(\frac{W}{h}\right)^\beta \lVert u\rVert_1^\beta \right) \Phi(u) .
    \end{align}
    Here $c_{\mathrm{int}}$ is an O(1) constant that comes from bounding the sum by an integral; it is guaranteed to not be too large by our previous assumption \eqref{eq:hW4}.   Carrying out the integral over $u$ implies \eqref{eq:Ankappax_bound2}.
\end{proof}

    Using \eqref{eq:Omega_h_inequalities} and Lemma \ref{lem:Twidetildec}, \begin{equation}
        \lVert \mathbb{T}_{s_n}A_{n;(x,\overline{\sigma}_n)}\rVert_{\kappa-2n\kappa_1;x} \le \frac{1}{2\sqrt{h}}\mathrm{e}^{-(2h-3n\Delta)s_n} \mathcal{C}_0\left(\frac{W}{h} \right)^d \left(\sqrt{2h}\vartheta  \right)^n \mathrm{e}^{-h(s_1+\cdots +s_{n-1})}.
    \end{equation}
    Finally, we can integrate over $\mathrm{d}\mu_n(\overline{\sigma}_n)$, which amounts to integrating over $s_1,\ldots, s_{n-1}$: \begin{equation}
        \mathsf{A}_{n,\kappa-2n\kappa_1}(s_n)^2 \le \frac{m}{2} \mathcal{C}_0^2\left(\frac{W}{h} \right)^{2d} \mathrm{e}^{-2(2h-3n\Delta)s_n} \vartheta^{2n}
    \end{equation}
    After defining $\mathcal{C}_*^\prime = \sqrt{\frac{1}{2}m}\mathcal{C}_0$, 
    we obtain \eqref{eq:An_exp_decay}.
\end{proof}
\begin{lem}\label{lem:vartheta}
    There exists O(1) constant $\eta_{\mathrm{c}}$ such that $\vartheta < 1/2$ for all $0<\eta<\eta_{\mathrm{c}}$.
\end{lem}
\begin{proof}
    Provided in Section \ref{sec:lem_proof}.
\end{proof}

\begin{prop}\label{prop:repair_lower_energy}
    Run the iterative algorithm above until scale $n=r_*$, and let \begin{equation}
        \mathcal{L}_* := \sum_{j=0}^{r_*}\mathcal{L}_j.
    \end{equation}
    Further define \begin{equation}
        \Gamma := \sum_{q\in \mathrm{BZ}}\sum_{\mu=1}^m \widetilde{f}(\epsilon_\mu(q))^2 c^\dagger_{\mu,q}c_{\mu,q}+  \sum_{n=1}^{r_*} \int \mathrm{d}\mu_n(\sigma_n) \; Z_{A_{n;\sigma_n}}.
    \end{equation}
    Then \begin{equation}
        \mathcal{L}_*^\dagger(K+D) \le -\frac{\Omega}{4}\Gamma  + e_* I \label{eq:repair_lower_energy}
    \end{equation}
    where $e_*$ is non-perturbatively small, up to a volume prefactor: \begin{equation} \label{eq:define_e_star}
        e_* := L^d \mathcal{C}_*^2\frac{\Omega}{2} \vartheta^{2(r_*+1)}
    \end{equation}
\end{prop}
\begin{proof}
    Applying \eqref{eq:CAZA2} to   \eqref{eq:Lndagger_K+D}, we see that \begin{align}
        \mathcal{L}_*^\dagger(K+D) &\le -\frac{1}{2}\sum_{n=0}^{r_*}\overline{C}_n + \frac{\Omega}{2}\int \mathrm{d}\mu_{r_*+1}(\sigma_{r_*+1}) \; A^\dagger_{r_*+1;\sigma_{r_*+1}}A_{r_*+1;\sigma_{r_*+1}} \notag \\
        &\le -\frac{\Omega}{4} \Gamma + \frac{\Omega}{2}\mathsf{A}_{r_*+1, \kappa/2}(0)^2 L^d I. \label{eq:L*K+D}
    \end{align}
    The second term above comes from the simple observation that \begin{align}
        L^d\mathsf{A}_{r_*+1,\kappa/2}(0)^2 &\ge \sum_{x\in \mathbb{Z}_L^d}\int \mathrm{d}\mu_{r_*+1}(\overline{\sigma}_{r_*+1})\lVert A_{r_*+1;(x,\overline{\sigma}_{r_*+1})}\rVert_{\kappa/2;x}^2 \ge \int \mathrm{d}\mu_{r_*+1}(\sigma_{r_*+1}) \lVert A_{r_*+1;\sigma_{r_*+1}} \rVert^2 \notag \\
        &\ge \left\lVert\int \mathrm{d}\mu_{r_*+1}(\sigma_{r_*+1}) \; A^\dagger_{r_*+1;\sigma_{r_*+1}}A_{r_*+1;\sigma_{r_*+1}} \right \rVert . \label{eq:L*K+D2}
    \end{align}
    Here we used \eqref{eq:operatornorm-to-kappanorm} and the triangle inequality.  Using Proposition \ref{prop:repair_decay} along with \eqref{eq:L*K+D}, we obtain \eqref{eq:repair_lower_energy}.
\end{proof}
\subsubsection{The repair channel removes only one fermion} \label{sec:repair_channel_make}
Now we will build an actual repair channel $\mathcal{R}$ that removes a high energy fermion.   For the discussion that follows, we use the following notation:  \begin{equation}
    \mathcal{L}_*(\rho) := \int \mathrm{d}\mu_\lambda \; \left[A_\lambda \rho A_\lambda^\dagger - \frac{1}{2}\left\lbrace A^\dagger_\lambda A_\lambda, \rho \right\rbrace  \right]=: \mathcal{J}(\rho) - \frac{1}{2}\left\lbrace \Gamma, \rho \right\rbrace .
\end{equation}
The measure $\mathrm{d}\mu_\lambda$ contains a discrete sum over $n$ and the continuous measure $\mathrm{d}s \mathrm{d}\mu_n(\sigma_n)$ for each $0\le n\le r_*$, with the jump operators $A_\lambda \rightarrow \sqrt{2\Omega}\mathrm{e}^{\Omega s/2}\mathbb{T}_s A_{n;\sigma_n} $ for $n>0$, and $\widetilde{f}(\epsilon_\mu(q))c_{\mu,q}$ for $n=0$.   Also, for convenience moving forwards, we will assume \begin{equation}
    \Omega=h. \label{eq:Omega=h}
\end{equation}
\begin{defn}[Repair channel]
For dimensionless auxiliary time $0\le \tau \le 1$, define the repair channel \begin{equation}
    \mathcal{R}(\rho) := \mathrm{e}^{-\Gamma/2}\rho \mathrm{e}^{-\Gamma/2} + \mathcal{R}_+(\rho)
\end{equation}
where \begin{equation}
    \mathcal{R}_+(\rho):= \int\limits_0^1\mathrm{d}\tau \; \mathcal{J}\left( \mathrm{e}^{-\Gamma \tau/2}\rho \mathrm{e}^{-\Gamma \tau/2}\right).
\end{equation}
\end{defn}
A straightforward calculation verifies that $\mathcal{R}$ is CPTP.   
\begin{prop} \label{prop:R+daggerI}
    The following operator inequality holds: \begin{equation}
        \mathcal{R}_+^\dagger(I) \ge \frac{Q_h}{2}. \label{eq:RplusdaggerI}
    \end{equation}
\end{prop}
\begin{proof}
    First we notice that \begin{equation}
    \mathcal{R}_+^\dagger(I) = \int\limits_0^1 \mathrm{d}\tau \; \mathrm{e}^{-\Gamma \tau/2} \mathcal{J}^\dagger(I)\mathrm{e}^{-\Gamma \tau/2}  = \int\limits_0^1 \mathrm{d}\tau \; \Gamma \mathrm{e}^{-\Gamma\tau } = I-\mathrm{e}^{-\Gamma } \ge \Gamma(I+\Gamma)^{-1}. \label{eq:RplusdaggerI1}
    \end{equation}
    L\"owner's Theorem on holomorphic extension implies that $x(1+x)^{-1}$ is an operator monotone function:   $A(I+A)^{-1} \ge B(I+B)^{-1}$ if $A \ge B$.  Combining   \eqref{eq:RplusdaggerI1} and the following inequality, which follows from \eqref{eq:useful_f}: \begin{equation}
        \Gamma = \sum_{q\in\mathrm{BZ}}\sum_{\mu=1}^m \widetilde{f}(\epsilon_\mu(q))^2 c^\dagger_{\mu,q}c_{\mu,q} + [\text{contributions from $\mathcal{L}_{n\ge 1}$}] \ge Q_h, \label{eq:RplusdaggerI2}
    \end{equation}
    implies \eqref{eq:RplusdaggerI}, since $\mathrm{spec}(Q_h)=\lbrace 0,1\rbrace$.
\end{proof}
\begin{prop}\label{prop:R+I}
    If $\vartheta < 1/2$, where $\vartheta$ was defined in \eqref{eq:define_vartheta}, then \begin{equation}
        \mathcal{R}_+(I) \le \mathcal{J}(I) \le \left(m + 2\mathcal{C}_*^2\vartheta^2 \right)L^d \cdot I
    \end{equation}
\end{prop}
\begin{proof}
We begin with the simple identity \begin{equation}
    \mathcal{R}_+(I) \le \int\limits_0^1 \mathrm{d}\tau \; \mathcal{J}(I)  = \int \mathrm{d}\mu_\lambda \; A_\lambda A_\lambda^\dagger \le \int \mathrm{d}\mu_\lambda \lVert A_\lambda \rVert^2  \cdot  I.  
\end{equation}
At order $n=0$, we have fewer than $mL^d$ operators $\lbrace A_\lambda\rbrace  \supset \lbrace \widetilde{f}(\epsilon_\mu(q)) c_{\mu,q} \rbrace $, contributing net norm at most $mL^d$, using \eqref{eq:cphi_norm}.    At orders $1\le n\le r_*$, we use \eqref{eq:Ankappa_def}, \eqref{eq:operatornorm-to-kappanorm}, and Proposition \ref{prop:repair_decay} to see that \begin{align}
  2\Omega  \int\limits_0^\infty \mathrm{d}s \sum_{n=1}^{r_*}\int \mathrm{d}\mu_n(\sigma_n)\; \lVert \mathbb{T}_s A_{n;\sigma_n}\rVert^2 \mathrm{e}^{\Omega s} &\le 2\Omega  \int\limits_0^\infty \mathrm{d}s\sum_{n=1}^{r_*}L^d \mathsf{A}_{n,\kappa/2}(s)^2\mathrm{e}^{\Omega s} < \sum_{n=1}^{r_*} \frac{2\Omega L^d\mathcal{C}_*^2\vartheta^{2n}}{4h-6n\Delta -\Omega  } \notag \\
  &<  L^d \mathcal{C}_*^2\sum_{n=1}^\infty 
\vartheta^{2n}<2L^d \mathcal{C}_*^2 \vartheta^2 \end{align}
using that $\vartheta<1/2$.  This completes the proof.
\end{proof}
\begin{prop} \label{prop:RdaggerHminusH}
    The following operator inequality holds: \begin{equation}
        \mathcal{R}^\dagger(\widetilde{H})-\widetilde{H} \le -\frac{h}{4}\left(I-\mathrm{e}^{-\Gamma}\right) + (e_* + 2\lVert R\Vert)I. \label{eq:RdaggerH-H}
    \end{equation}
\end{prop}
\begin{proof}
For any operator $H$, we have the following identity: \begin{align}
    \mathcal{R}^\dagger(H) - H &= \mathrm{e}^{-\Gamma/2} H \mathrm{e}^{-\Gamma/2}+ \int\limits_0^1\mathrm{d}\tau \; \mathrm{e}^{-\Gamma \tau/2} \mathcal{J}^\dagger(H) \mathrm{e}^{-\Gamma \tau/2}   - H \notag \\
    &= \mathrm{e}^{-\Gamma/2} H \mathrm{e}^{-\Gamma/2}-H+ \int\limits_0^1\mathrm{d}\tau \; \mathrm{e}^{-\Gamma \tau/2} \left(\mathcal{L}_*^\dagger(H) + \frac{1}{2}\lbrace \Gamma, H\rbrace \right) \mathrm{e}^{-\Gamma \tau/2} \notag \\
    &= \mathrm{e}^{-\Gamma/2} H \mathrm{e}^{-\Gamma/2}-H+ \int\limits_0^1\mathrm{d}\tau \; \mathrm{e}^{-\Gamma \tau/2} \mathcal{L}_*^\dagger(H)  \mathrm{e}^{-\Gamma \tau/2} - \int\limits_0^1 \mathrm{d}\tau \; \partial_\tau\left(\mathrm{e}^{-\Gamma \tau/2} H  \mathrm{e}^{-\Gamma \tau/2}\right) \notag \\
    &= \int\limits_0^1 \mathrm{d}\tau \; \mathrm{e}^{-\Gamma \tau/2} \mathcal{L}_*^\dagger(H)\mathrm{e}^{-\Gamma \tau/2}.
\end{align}
Now apply this to the SWT rotated Hamiltonian $\widetilde{H} = K+D+R$, and apply Proposition \ref{prop:repair_lower_energy}: \begin{align}
    \mathcal{R}^\dagger(\widetilde{H}) - \widetilde{H} &\le \int\limits_0^1 \mathrm{d}\tau \; \mathrm{e}^{-\Gamma \tau/2} \left( - \frac{h}{4}\Gamma  + e_* I  \right)\mathrm{e}^{-\Gamma \tau/2} + \mathcal{R}^\dagger(R)-R  \label{eq:RdaggerH-H2}
\end{align}
which simplifies to \eqref{eq:RdaggerH-H}.  
\end{proof}

\subsection{The reinsertion channel}
Now that we have analyzed how to safely remove kinetic energy from UV fermions with $\mathcal{R}$, we wish to show that these states are very atypical by constructing a large number of orthogonal low-energy states that have less energy than any state we repaired. 
\subsubsection{Reinserting low energy fermions}
In order to do this, we define a reinsertion channel as follows: 
\begin{defn}[Reinsertion channel]
     Define a set of ``soft" modes \begin{equation}
        S_{\mathcal{A}} := \left\lbrace (\mu,q) \; : \; \frac{\epsilon_{\mathrm{i}}}{2} \le \epsilon_\mu(q) \le \epsilon_{\mathrm{i}} \right\rbrace  \cap  \mathrm{BZ}.
    \end{equation}
    Define the \emph{reinsertion channel} \begin{equation}
        \mathcal{A}(\rho) := \frac{1}{|S_{\mathcal{A}}|}\sum_{(\mu,q)\in S_{\mathcal{A}}} \mathcal{A}_{\mu,q}(\rho):= \frac{1}{|S_{\mathcal{A}}|}\sum_{(\mu,q)\in S_{\mathcal{A}}} \left( c^\dagger_{\mu,q}\rho c_{\mu,q}  +n_{\mu,q} \rho n_{\mu,q} \right), \label{eq:define_mathcal_A}
    \end{equation}
    which we can physically interpret as choosing a random fermion mode in $S_{\mathcal{A}}$ and adding a fermion if one is not already present.
\end{defn}
\begin{prop}[Energy cost of reinsertion]\label{prop:AdaggerHminusH}
    The following operator inequality holds: \begin{equation}
        \mathcal{A}^\dagger(\widetilde{H})-\widetilde{H} \le \left(\epsilon_{\mathrm{i}}+ 3c_1\kappa^{-d/2\beta}\lVert D\rVert_\kappa + 3\lVert R\rVert \right)I =: h_{\mathcal{A}}I. \label{eq:AdaggerH-H}
    \end{equation}
\end{prop}
\begin{proof}
Notice the following useful identity for any operator $A$: \begin{equation}
    \mathcal{A}_{\mu,q}^\dagger(A) = c_{\mu,q}[A,c_{\mu,q}^\dagger]+ (I-n_{\mu,q})A + n_{\mu,q}An_{\mu,q} = A+c_{\mu,q}[A,c_{\mu,q}^\dagger]+n_{\mu,q}[A,n_{\mu,q}] .
\end{equation}
  Using this identity, we see that \begin{subequations}
        \begin{align}
            \mathcal{A}^\dagger(K) -K &= \frac{1}{|S_{\mathcal{A}}|}\sum_{(\mu,q)\in S_{\mathcal{A}}} \epsilon_\mu(q) c_{\mu,q}c_{\mu,q}^\dagger \le \epsilon_{\mathrm{i}}I  \\
            \mathcal{A}^\dagger(D) -D &\le \frac{1}{|S_{\mathcal{A}}|}\sum_{(\mu,q)\in S_{\mathcal{A}}} \left( \lVert c_{\mu,q}\rVert \lVert [D,c_{\mu,q}^\dagger]\rVert I +\lVert n_{\mu,q}\rVert \lVert [D,n_{\mu,q}]\rVert I \right) \notag \\
            &\le \sup_{(\mu,q)\in S_{\mathcal{A}}} 3\lVert [D,c_{\mu,q}^\dagger]\rVert I \le 3c_1\kappa^{-d/2\beta}\lVert D\rVert_\kappa I  ,  \\
            \mathcal{A}^\dagger(R) -R &\le 3 \lVert R \rVert I ,. 
        \end{align}
    \end{subequations}
    In the middle inequality, we used Proposition \ref{prop:Dc_commutator}.  Combining these inequalities   gives \eqref{eq:AdaggerH-H}.
\end{proof}
Finally, we define the following useful projector onto states that have $\le b$ fermions: \begin{equation}
    Q_b := \mathbb{I}(N_{\mathcal{A}}\le b)
\end{equation}
where \begin{equation}
    N_{\mathcal{A}} := \sum_{(\mu,q)\in S_{\mathcal{A}}} n_{\mu,q}.
\end{equation}
Choose $b$ so that, for some $0<\nu < \frac{1}{2}$ which we optimize later, \begin{equation}
    b := \lfloor \nu |S_{\mathcal{A}}| \rfloor \ge 0.
\end{equation}
\begin{prop}[Reinsertion channel action on $Q_b$]\label{prop:reinsertion_I}
    The following operator inequality holds: \begin{equation}
        \mathcal{A}^{\circ \ell}(I) \le (2\nu)^\ell Q_b + 2^\ell (I-Q_b).
    \end{equation}
\end{prop}
\begin{proof}
    Plugging into \eqref{eq:define_mathcal_A}, we observe the following useful identity: \begin{equation}
        \mathcal{A}^{\circ \ell}(I) = \frac{1}{|S_{\mathcal{A}}|^\ell} \sum_{(\mu_1,q_1),\ldots, (\mu_\ell,q_\ell)\in S_{\mathcal{A}}} \sum_{\mathcal{O} \in \lbrace c,n\rbrace } \mathcal{O}^\dagger_{\mu_\ell,q_\ell}\cdots \mathcal{O}^\dagger_{\mu_1,q_1}\mathcal{O}_{\mu_1,q_1} \cdots \mathcal{O}_{\mu_\ell,q_\ell} \le \left(\frac{2}{|S_{\mathcal{A}}|}N_{\mathcal{A}}\right)^\ell .
    \end{equation}
    To obtain the last inequality, notice that the only situation where we cannot rearrange the operators above to always be of the form $\mathcal{O}^\dagger_{\mu,q}\mathcal{O}_{\mu,q} = n_{\mu,q}$ is if we have $c^\dagger_{\mu,q} c^\dagger_{\mu,q}=0$ or $c^\dagger_{\mu,q} n_{\mu,q} = 0$.   Simply replacing all of those zero coefficients in the sum over positive semidefinite operators with the ``intended" $n_{\mu,q}$ leads to the final inequality above. 
    
     Without the final inequality, it is also the case that $\mathcal{A}^{\circ \ell}(I)$ is a sum over products of $n_{\mu,q}$.  It therefore commutes with $Q_b$, so we may safely write \begin{align}
        \mathcal{A}^{\circ \ell}(I) [Q_b + (I-Q_b)] &\le Q_b\left(\frac{2N_{\mathcal{A}}}{|S_{\mathcal{A}}|}\right)^\ell Q_b + (I-Q_b) \left(\frac{2N_{\mathcal{A}}}{|S_{\mathcal{A}}|}\right)^\ell(I-Q_b) \notag \\
        &\le (2\nu)^\ell Q_b + 2^\ell (I-Q_b),
    \end{align}
    which proves the proposition.
\end{proof}
\subsubsection{Energy change from the modified repair channel}

\begin{defn}[Modified repair channel]
Choose an integer $\ell$, and constant $h_{\mathcal{A}}$, so that \begin{equation}
    1 \le \ell \le  \left\lfloor \frac{h}{8h_{\mathcal{A}}} \right\rfloor. \label{eq:hhA-inequality}
\end{equation}
We then define the \emph{modified repair channel} \begin{equation}
    \widetilde{\mathcal{R}}(\rho) := \mathrm{e}^{-\Gamma/2}\rho \mathrm{e}^{-\Gamma/2} + \mathcal{A}^{\circ \ell}(\mathcal{R}_+(\rho)).
\end{equation}
\end{defn}
Define the unnormalized density matrix conditioned on repair: \begin{equation}
    \omega_E := \mathcal{A}^{\circ \ell}(\mathcal{R}_+(\rho_E)),
\end{equation}
along with the repair probability
\begin{equation}
    p_{\mathrm{r}} := \mathrm{tr}(\omega_E ) .
\end{equation}
Notice the following useful inequality due to Proposition \ref{prop:R+daggerI}: \begin{equation}
    p_{\mathrm{r}} = \mathrm{tr}\left(\mathcal{R}_+(\rho_E)\right) \ge \frac{1}{2} \mathrm{tr}(Q_h\rho_E) = \frac{1}{2}p_{\mathrm{u}}.
\end{equation}

 Define the non-interacting negative energy scale \begin{equation}
    E_{\mathrm{FS}}:= \sum_{(\mu,q)}\epsilon_\mu(q) \mathrm{\Theta}(-\epsilon_\mu(q)),
\end{equation}
so that we have the following elementary inequality: \begin{equation}
    K \ge E_{\mathrm{FS}}I + \frac{1}{2} \epsilon_{\mathrm{i}} N_{\mathcal{A}}.
\end{equation}
\begin{prop}[Bounding $p_{\mathrm{u}}$] \label{prop:bound_pu} Suppose that \begin{equation}
   4\lVert D\rVert_\kappa  < \epsilon_{\mathrm{u}} < \frac{1}{L^d}\left(E_{\mathrm{FS}}+ \frac{1}{2} \epsilon_{\mathrm{i}}(b+1)-E\right). \label{eq:D_EFS_inequality}
\end{equation} Then the probability of a UV fermion being present in $\rho_E$ is bounded by \begin{align} \label{eq:bigprop-main}
    p_{\mathrm{u}} \le \frac{16}{h} \left[e_* + 2\lVert R\rVert + (E-E_0)\left(m+2\mathcal{C}_*^2\vartheta^2\right)L^d \left( (2\nu)^\ell + 2^\ell \alpha_* \right)  \right]
\end{align}
where the constant \begin{equation}
    \alpha_* := \left( \frac{\lVert R\rVert}{(\epsilon_{\mathrm{u}}-2\lVert D\rVert_\kappa) L^d}  + 2^{-L^d \epsilon_{\mathrm{u}}/2\Delta}\right)^2. \label{eq:define_alpha_star}
\end{equation}
\end{prop}
\begin{proof}
    Combining $\rho_E \le I/\Omega(E)$ with Proposition \ref{prop:R+I} and Proposition \ref{prop:reinsertion_I} gives \begin{equation}
       \omega_E= \mathcal{A}^{\circ \ell}(\mathcal{R}_+(\rho_E)) \le \frac{m+2\mathcal{C}_*^2\vartheta^2}{\Omega(E)}L^d\mathcal{A}^{\circ \ell}(I) \le \frac{m+2\mathcal{C}_*^2\vartheta^2}{\Omega(E)}L^d \left( (2\nu)^\ell Q_b + 2^\ell (I-Q_b) \right). \label{eq:omegaE-bound}
    \end{equation}
Now the idea is to choose $b$ and $\ell$ so that $\mathrm{tr}(Q_E(I-Q_b))$ is exponentially suppressed.  Since the first term is also exponentially suppressed, we will conclude that $p_{\mathrm{r}}$ is exponentially small.  To make this precise, we will invoke the following ``energy-space localization" technique \cite{YinNandkishoreLucas2024EigenstateLocalization}, also applied to a microcanonical Peierls method in \cite{me26}.  Earlier work \cite{AradKuwaharaLandau2016EnergyDistributions} also uses similar ideas:  
    \begin{lem}[Energy-space localization]\label{lem:localization}
 Defining $Q_K(\mu):= \mathbb{I}(K\ge E+\mu)$,  \begin{equation}
            \lVert Q_K(\epsilon_{\mathrm{u}}L^d) Q_E \rVert \le \exp\left( -L^d \frac{\epsilon_{\mathrm{u}}}{2\Delta }\log \frac{\epsilon_{\mathrm{u}}}{2\lVert D\rVert_\kappa} \right)+\frac{\lVert R\rVert}{(\epsilon_{\mathrm{u}}-2\lVert D\rVert_\kappa) L^d} \label{eq:localization}
        \end{equation}
    \end{lem}
    \begin{proof}
        We begin with the useful exact identity \begin{align}
           Q_K(\mu)(D+R)Q_E &=  Q_K(\mu)(\widetilde{H}-K)Q_E \notag \\
           &= Q_K(\mu)Q_E(\widetilde{H}-E)Q_E - Q_K(\mu)(K-E)Q_K(\mu)Q_E.
        \end{align}
Now choose the left $\langle l|$ and right $|r\rangle$ singular vectors of the matrix $Q_K(\mu)Q_E$ with maximal singular value $\sigma \le 1$: $Q_E|r \rangle = |r\rangle$ and $\langle l|Q_K(\mu) = \langle l|$, along with $Q_K(\mu)|r\rangle = \sigma |l\rangle $ and $Q_E|l\rangle = \sigma |r\rangle$.  Now using the operator inequalities $Q_E(\widetilde{H}-E)Q_E \le 0$ and $Q_K(\mu)(K-E)Q_K(\mu) \ge \mu Q_K(\mu) $, \begin{align}
    \langle l| \left[Q_K(\mu)Q_E(\widetilde{H}-E)Q_E - Q_K(\mu)(K-E)Q_K(\mu)Q_E\right]|r\rangle &= \sigma \left[ \langle r|(\widetilde{H}-E)|r\rangle - \langle l|(K-E)|l\rangle  \right] \notag \\
    &\le -\sigma \mu .
\end{align}
Therefore, 
\begin{equation}
           \sigma =  \lVert Q_K(\mu)Q_E\rVert \le \frac{1}{\mu}\lVert Q_K(\mu)(D+R)Q_E\rVert \le \frac{1}{\mu}\left( \lVert D\rVert \lVert Q_K(\mu-\Delta)Q_E\rVert  + \lVert R\rVert  \right).
        \end{equation}
        The last inequality uses the fact that $D$ is $\Delta$-diagonal.  Now we can iterate this inequality repeatedly: letting \begin{equation}
            \mathfrak{q} := \left\lceil\frac{\mu}{2\Delta} \right\rceil ,
        \end{equation}
        we see that \begin{equation}
            \sigma \le \left(\frac{2\lVert D\rVert}{\mu}\right)^{\mathfrak{q}} +  \frac{\lVert R\rVert }{\mu}\left(1-\frac{2\lVert D\rVert}{\mu}\right)^{-1}.
        \end{equation}
    Using that $\lVert D\rVert \le L^d \lVert D\rVert_\kappa$, we obtain \eqref{eq:localization}.
    \end{proof}

With the lemma in hand, we are now ready to pick $E$, $b$, and $\ell$. 
Due to \eqref{eq:D_EFS_inequality}, Lemma \ref{lem:localization} will give an exponential suppression to the likelihood of seeing more than $b$ excitations in a low energy state.  Assuming these inequalities hold, then we may write \begin{equation}
    p_{\mathrm{low}}:= \mathrm{tr}(Q_E\omega_E) \le \left(m+2\mathcal{C}_*^2\vartheta^2\right)L^d \left((2\nu)^\ell + 2^\ell \left\lVert Q_K\left(E_{\mathrm{FS}}+\frac{1}{2}\epsilon_{\mathrm{i}}(b+1)-E\right) Q_E \right\rVert^2 \right).
\end{equation}
The idea is that $p_{\mathrm{low}}$, the probability that the repair acted on a state with $\widetilde{H} \le E$ and we stayed in the low energy subspace, is exponentially small: the first term suppressed by $\ell$ (which we will need to choose later), and the second term suppressed by $L^d$ from Lemma \ref{lem:localization}.

At the same time, the repair should -- by construction -- \emph{lower} the energy on average.  Therefore, if $p_{\mathrm{low}}$ is very small, then the probability of repairing $p_{\mathrm{r}}$ must have been small in the first place!  To make this quantitative, we use  Proposition \ref{prop:RdaggerHminusH} and Proposition \ref{prop:AdaggerHminusH} to see that \begin{align}
    \mathrm{tr}\left(\widetilde{H}\omega_E \right) &= \mathrm{tr}\left( \mathcal{R}_+^\dagger\left(\mathcal{A}^{\circ \ell \dagger } \left(\widetilde{H}\right)\right)\rho_E \right) \le \mathrm{tr}\left( \mathcal{R}_+^\dagger\left(\widetilde{H} + \ell h_{\mathcal{A}}I\right)\rho_E \right)  \notag \\
    &\le \mathrm{tr}\left(\left(\widetilde{H} - \mathrm{e}^{-\Gamma/2}\widetilde{H} \mathrm{e}^{-\Gamma/2}- \frac{h}{4}\left(I-\mathrm{e}^{-\Gamma}\right) + (e_*+2\lVert R\rVert)I \right)\rho_E\right) + \ell h_A p_{\mathrm{r}} \notag \\
    &\le  \mathrm{tr}\left(\left(\widetilde{H}- \mathrm{e}^{-\Gamma/2}\widetilde{H} \mathrm{e}^{-\Gamma/2}\right) \rho_E\right) - \left(\frac{h}{4}-\ell h_{\mathcal{A}}\right)p_{\mathrm{r}}+ e_*+2\lVert R\rVert. \label{eq:widetildeHomegaE}
\end{align}
\begin{lem}\label{lem:simple_dissipator}
    Given any Hermitian $F=F^\dagger $ and the channel $\mathcal{D}$ from \eqref{eq:define_mathcal_DA}, \begin{equation}
        \mathrm{tr}\left(\rho_E \mathcal{D}_F^\dagger(\widetilde{H}) \right)\ge 0.
    \end{equation}
\end{lem}
\begin{proof}
    Expand in the eigenbasis of $\widetilde{H}$, $|E_1\rangle$: \begin{align}
        \mathrm{tr}\left(\rho_E \mathcal{D}_F^\dagger(\widetilde{H}) \right) &= \sum_{E_1, E_2} |\langle E_1| F|E_2\rangle|^2 (E_2-E_1) \langle E_1|\rho_E|E_1\rangle \notag \\
        &=\sum_{E_1, E_2} |\langle E_1| F|E_2\rangle|^2 (E_2-E_1) \frac{\langle E_1|\rho_E|E_1\rangle - \langle E_2|\rho_E|E_2\rangle}{2}.
    \end{align}
    Since $\langle E_1|\rho_E|E_1\rangle$ is a decreasing function of $E_1$ (a step function), the product of the last two terms in the above sum is always non-negative, which completes the proof.
\end{proof}
Now we apply Lemma \ref{lem:simple_dissipator} to the first term in \eqref{eq:widetildeHomegaE}: \begin{align}
    \mathrm{tr}\left(\left(\widetilde{H}- \mathrm{e}^{-\Gamma/2}\widetilde{H} \mathrm{e}^{-\Gamma/2}\right) \rho_E\right) \le \mathrm{tr}\left(\left(\widetilde{H}- \frac{1}{2}\left\lbrace \mathrm{e}^{-\Gamma}, \widetilde{H}\right\rbrace \right) \rho_E\right) = \mathrm{tr}\left(\widetilde{H}\rho_E \left(I-\mathrm{e}^{-\Gamma}\right)\right). \label{eq:widetildeHomegaE2}
\end{align}
Combining \eqref{eq:widetildeHomegaE} and \eqref{eq:widetildeHomegaE2},
\begin{align}
    \mathrm{tr}\left( \left(E-\widetilde{H}\right) \omega_E \right) &\ge \mathrm{tr}\left(E\omega_E -\widetilde{H}\left(I-\mathrm{e}^{-\Gamma}\right)\rho_E \right) + \left(\frac{h}{4}-\ell h_{\mathcal{A}}\right)p_{\mathrm{r}}- e_*-2\lVert R\rVert \notag \\
    &\ge \mathrm{tr}\left(\left(E-\widetilde{H}\right)\left(I-\mathrm{e}^{-\Gamma}\right)\rho_E \right) + \left(\frac{h}{4}-\ell h_{\mathcal{A}}\right)p_{\mathrm{r}}- e_*-2\lVert R\rVert. \label{eq:EminusHomegaE}
\end{align}
where in the second line, we used $\mathrm{tr}(\omega_E) = \mathrm{tr}(\rho_E - \mathrm{e}^{-\Gamma/2}\rho_E\mathrm{e}^{-\Gamma/2})$ along with cyclicity of the trace to simplify the expression.  Now use the fact that $\rho_E (E-\widetilde{H}) \ge 0$ is a symmetric positive semidefinite matrix, as is $I-\mathrm{e}^{-\Gamma}$, so their trace is non-negative: we may remove the first term in the inequality above for free.  Similarly, \begin{equation}
    \mathrm{tr}\left(\sqrt{\omega_E}(E-\widetilde{H}) \sqrt{\omega_E}\right) \le (E-E_0)\mathrm{tr}\left(\sqrt{\omega_E} Q_E \sqrt{\omega_E}\right) = (E-E_0)\mathrm{tr}(Q_E\omega_E). \label{eq:EminusE0pr}
\end{equation}
Combining \eqref{eq:omegaE-bound}, \eqref{eq:EminusHomegaE}, and \eqref{eq:EminusE0pr}, 
\begin{equation}
  (E-E_0)\left(m+2\mathcal{C}_*^2\vartheta^2\right)L^d \left( (2\nu)^\ell + 2^\ell \lVert Q_E(I-Q_b)\rVert^2  \right) \ge \left(\frac{h}{4}-\ell h_{\mathcal{A}}\right)p_{\mathrm{r}}- e_*-2\lVert R\rVert . \label{eq:bigprop-last}
\end{equation}
We can square $\lVert Q_E (I-Q_b)\rVert^2$ because we are taking a trace over the product of projectors.  Combining Lemma \ref{lem:localization}, \eqref{eq:hhA-inequality}, and  \eqref{eq:bigprop-last} leads to \eqref{eq:bigprop-main}.
\end{proof}

\subsection{Proof of Theorem \ref{thm:peierls}}\label{sec:peierls_proof}
We are now ready to prove the microcanonical Peierls repair theorem.  We have already assembled all of the ingredients, and what remains is to, at long last, collect all inequalities we have found together and ask for what parameter regimes they can all be satisfied.  The output will include justifying earlier requirements such as \eqref{eq:define_uc} and \eqref{eq:E-E0_below_peierls}, with precise O(1) prefactors in them, along with ultimately proving \eqref{eq:pu_peierls}.

\subsubsection{Fixing $\Delta$ and $\kappa$}

We are interested in the regime of small $\eta$.  Using \eqref{eq:relate_eta_h} we deduce that we should take \begin{equation}
    h = \frac{4\pi^2}{5}a\eta^2 =: C_h a\eta^2 . \label{eq:choosing_h}
\end{equation}
Here and below, constants such as $C_h$ are understood as O(1) constants that do not depend on any model parameters that may be parametrically small (such as $\eta$, $a/W$, etc.).   With this choice, we obey \eqref{eq:eta_inequalities}, and Theorem \ref{thm:no_umklapp} guarantees that $P^i$ is conserved so long as we are in the $Q_h=0$ sector.  We propose to stop the SWT at order $r_*\sim \eta^{-1}$.  To be concrete, we need both inequalities of \eqref{eq:a_q0_h_inequalities} to hold, which implies that we may take \begin{equation}
    r_*+1 = \left\lfloor \sqrt{\frac{\pi^2 a}{40h}} \right\rfloor  = \left\lfloor \frac{1}{4\sqrt{2}\eta}\right\rfloor.
\end{equation}
  Using \eqref{eq:Omega_h_inequalities} and \eqref{eq:Omega=h}, we can also immediately fix $\Delta$; a simple choice is \begin{equation}
    \Delta = \frac{h}{12(r_*+1)} \le  C_\Delta a\eta ^3 . \label{eq:Delta_a3}
\end{equation}
for some suitable O(1) choice $C_\Delta$.  
Notice that \eqref{eq:Delta_a_inequality} is easily satisfied for sufficiently small $\eta$.

The next step is to constrain the original $\kappa_0$ from Theorem~\ref{thm:SWT} using \eqref{eq:vLR_W},  \eqref{eq:kappaWhbeta<1}, and \eqref{eq:choosing_h}: \begin{equation}
    \kappa_0 = C_\kappa \mathfrak{a}^\beta  \eta^{3\beta} \le  \frac{1}{2} \min\left(\left(\frac{h}{W}\right)^\beta , \;   \frac{c_\kappa}{\ell_\Delta^\beta}, \; C_{\ell_V}^{-\beta}\mathfrak{a}^\beta \eta^{3\beta} \right) . \label{eq:choosing_kappa}
\end{equation} 
Recall the definition of $\mathfrak{a}$ in \eqref{eq:define_mathfrak_a_v}, and notice that since $\Delta$ is small compared to $h$, the second term in the minimum above wins: $\ell_\Delta \sim \delta^{-1}\sim \mathfrak{a}^{-1}\eta^{-3}$.    With this bound,  the interaction range $\ell_V$ of the original model obeys $\kappa_0\ell_V^\beta < 1$ due to \eqref{eq:define_CLV}.    We may, without loss of generality, take $V_0 = C_VU$ in \eqref{eq:define_V0}, with $C_V$ an O(1) constant.   Therefore, \eqref{eq:bound_ustar} implies the following useful bounds: 
\begin{align}
        \frac{u}{\delta} &\le \mathrm{O}(1) \cdot  \min\left( \left(\ell_\Delta \log \frac{r_*}{\kappa_0}\right)^{-2d}\left(\frac{\kappa_0}{r_*}\right)^{(2d-1)/\beta}, \; \left(\ell_\Delta \log \frac{r_*}{\kappa_0}\right)^{-d}\kappa_0^{(3d+1)/\beta}\right).
        \end{align}
        For convenience, in what follows we remove logarithms to reduce clutter in our formulas.  We strengthen the required bound to
        \begin{align}
        \frac{u}{\delta} \le \mathrm{O}(1) \cdot \min \left( \mathfrak{a}^{4d-1 + \epsilon} \eta^{12d-3 + (2d-1)/\beta  + \epsilon } , \; \mathfrak{a}^{4d+1+\epsilon }\eta^{12d+3+\epsilon} \right). \label{eq:long_u_delta}
\end{align}
We can absorb any remaining loss at finite size into the O(1) prefactor.  Combining \eqref{eq:Delta_a3} and \eqref{eq:long_u_delta}, and weakening the already suboptimal exponents to remove $+\epsilon$, we obtain \eqref{eq:define_uc}.
  Similarly, from Theorem \ref{thm:SWT}, using similar weakenings of logarithmic scalings for simplicity: \begin{subequations}\label{eq:DR_scaling}\begin{align}
    \lVert D\rVert_{\kappa_0/2} &< 2\mathcal{C}_1 V_0 < C_D \mathfrak{a}^{-d-1} \eta^{-3d-1} U =: \overline{D}, \\
    \lVert R\rVert_{\kappa_0/2} &< 3 \overline{D} \exp\left( -\frac{C_R}{\eta} \log \frac{u_{\mathrm{c}}}{u} \right).
\end{align}\end{subequations}
In the second expression above, a key thing is the non-perturbative decay as $u\rightarrow 0$ at fixed $\eta$.  If we choose $u\sim u_{\mathrm{c}}$ to be as large as possible, we still see non-perturbative decay in $\eta^{-1}$ without the additional $u$-dependence.  

\subsubsection{Proof of Lemma \ref{lem:vartheta}}\label{sec:lem_proof}
We are now ready to check that $\vartheta<1/2$, as required by Proposition~\ref{prop:R+I} (where we finally plug in $\kappa=\kappa_0/2$ to connect with Section~\ref{sec:SWT}) and the subsequent manipulations.  Indeed, \begin{align}
    \vartheta &= \sqrt{2} \frac{\lVert D\rVert_{\kappa_0/2}}{h} \mathcal{C}_1 \left(\frac{8 (r_*+1)}{\kappa_0}\right)^{d/\beta} < 2\sqrt{2} \frac{V_0}{h} \mathcal{C}_1^2 \left(\frac{8 (r_*+1)}{\kappa_0}\right)^{d/\beta} \notag \\
    &<12C_{\vartheta}^\prime\frac{V_0}{h}\mathcal{C}_1^2\mathcal{C}_2 = C_\vartheta^\prime \frac{V_0 \mathcal{C}_1^2\mathcal{C}_2}{\Delta (r_*+1)} < C_\vartheta \frac{u}{u_{\mathrm{c}}} \frac{1}{r_*+1}. \label{eq:goodbound_vartheta}
\end{align}
where the first inequality uses \eqref{eq:SWT_Dbound} and the second line introduces suitable O(1) constants $C_\vartheta^\prime$ and $C_\vartheta$, and uses \eqref{eq:bound_ustar} which depend only on $d$ and $\beta$.  This is possible because the exponent $d/\beta$ in the first line is no larger than the exponent $(2d-1)/\beta$ in front of $r_*/\kappa_0$ in the definition of $\mathcal{C}_2$.  Since $u/u_{\mathrm{c}}<1/2$ by Assumption~\ref{assum:low-density}, so long as $r_* > C_\vartheta - 1$, we establish $\vartheta < 1/2$.

\subsubsection{Fixing the reinsertion parameters}

Finally we need to fix the reinsertion coefficients: $\ell$, $|S_{\mathcal{A}}|$, $h_{\mathcal{A}}$, and $\epsilon_{\mathrm{i}}$.  To understand how to do this, we start with \eqref{eq:D_EFS_inequality}.
Using the variational principle and considering the trial Hartree-Fock state where all modes with $\epsilon_\mu(q)\le 0$ are occupied, we get the simple bound \begin{equation}
    E_0 \le E_{\mathrm{FS}}  +\lVert D +R \rVert \le E_{\mathrm{FS}}+ L^d \left(\lVert D\rVert_{\kappa_0/2} + \lVert R\rVert_{\kappa_0/2} \right).
\end{equation}
Therefore we can safely choose \begin{equation}
    E-E_0 \le \frac{1}{2}\epsilon_{\mathrm{i}}\nu |S_{\mathcal{A}}|- L^d \left(5\lVert D\rVert_{\kappa_0/2} + \lVert R\rVert_{\kappa_0/2} \right). \label{eq:EminusE0Ld}
\end{equation}
Using the second part of Assumption \ref{assum:dispersion}, we can now choose a set $S_{\mathcal{A}}$.  We are guaranteed that this set has a size given by \eqref{eq:epsiloni-size}: \begin{equation}
   \mathcal{E} =  \frac{E-E_0}{L^d} \le \frac{\nu q_0^{d-2}\epsilon_{\mathrm{i}}^2}{2\widetilde{a}} - \frac{\epsilon_{\mathrm{i}}\nu}{2L^d} - 5\lVert D\rVert_{\kappa_0/2} - \lVert R\rVert_{\kappa_0/2} \label{eq:peierls_proof_mathcalE}
\end{equation}
Let us choose \begin{equation}
    \mathcal{E}_{\mathcal{A}}:=\frac{\nu q_0^{d-2}\epsilon_{\mathrm{i}}^2}{2\widetilde{a}} > \mathcal{E} + 9\overline{D} + \lVert R\rVert_{\kappa_0/2}+\frac{\epsilon_{\mathrm{i}}\nu}{2L^d}. \label{eq:peierls_proof_mathcalE_2}
\end{equation}
The first inequality in \eqref{eq:D_EFS_inequality} will hold if we take \begin{equation} \label{eq:epsilonu6D}
    \epsilon_{\mathrm{u}}=6\overline{D}.
\end{equation}
We will address the second inequality in \eqref{eq:D_EFS_inequality} shortly.  
\eqref{eq:define_alpha_star} then is bounded by, with $C_\alpha$ a polynomial prefactor in $\eta^{-1}$, \begin{equation}
    \alpha_*<C_\alpha \exp\left(-\frac{2C_R}{\eta}\log \frac{u_{\mathrm{c}}}{u}\right).
\end{equation}
The constant $C_\alpha$ is chosen to ensure that the doubly-exponential decay in $\eta^{-1}$ from the second term in \eqref{eq:define_alpha_star} is accounted for; it may depend algebraically on $\mathfrak{a}$ or $\eta$ etc.

Finally, we choose parameters $\nu =1/4$ and O(1) constants $c_\ell<\min(C_R,1/\sqrt{8})$ and $c_{\mathrm{i}}$ such that \begin{subequations}
    \begin{align}
        \ell &=  \left\lceil  \frac{c_\ell}{\eta} \log \frac{u_{\mathrm{c}}}{u} \right\rceil , \\
        \epsilon_{\mathrm{i}} &= c_{\mathrm{i}}\frac{h}{\ell}.
    \end{align}
\end{subequations} 
The latter choice is certainly consistent with $\epsilon_{\mathrm{i}}<h$ as stated in the theorem statement.   $c_\ell$ is chosen sufficiently small so that $\alpha_*<C_\alpha 2^{-2\ell}$, while $c_{\mathrm{i}}<1/8$ is required by \eqref{eq:hhA-inequality}: we take $c_{\mathrm{i}}=1/16$, which is fine for sufficiently small $\eta$.  We choose $\eta_{\mathrm{c}}$ (which can depend on $\mathfrak{a}$ and $\widetilde{\mathfrak{a}}$) to be small enough so that for every $\eta<\eta_{\mathrm{c}}$, \begin{equation}\label{eq:nu_finitesize}
   \frac{\nu \epsilon_{\mathrm{i}} }{2L^d}= \frac{\epsilon_{\mathrm{i}} }{8L^d} \le \frac{\mathcal{E}_{\mathcal{A}}}{8}.
\end{equation} This ensures that the finite size correction from \eqref{eq:peierls_proof_mathcalE_2} is sufficiently small so as to not corrupt the final scaling, and such a choice is always possible because of the scaling \eqref{eq:peierls_L} which we shortly justify.  Indeed, we now return to the second inequality in \eqref{eq:D_EFS_inequality}: \begin{align}
    \frac{E_{\mathrm{FS}} - E + \frac{1}{2}\epsilon_{\mathrm{i}}(b+1) }{L^d} &> \frac{\nu \epsilon_{\mathrm{i}}(\mathcal{N}_{\mathcal{A}}-1)}{2L^d} - \mathcal{E}- \overline{D} - \lVert R\rVert_{\kappa_0/2} = \mathcal{E}_A - \mathcal{E}-\overline{D}-\lVert R\rVert_{\kappa_0/2} \notag \\
    &>8\overline{D},
\end{align}
which verifies \eqref{eq:D_EFS_inequality} given \eqref{eq:epsilonu6D}.  We further note that using \eqref{eq:define_CUPrime}, \eqref{eq:E-E0_below_peierls}, and \eqref{eq:nu_finitesize}, we have \begin{equation}
    \max\left(\mathcal{E} , \; 9\overline{D} + \lVert R\rVert_{\kappa_0/2}, \;\frac{\epsilon_{\mathrm{i}}\nu}{2L^d} \right) \le \frac{\mathcal{E}_{\mathcal{A}}}{4},
\end{equation}
for sufficient $c_e$, $C_U^\prime$ and $\eta_{\mathrm{c}}$, ensuring that $\mathcal{E}>0$ and the proof holds up to finite energy density.

Using \eqref{eq:AdaggerH-H} and \eqref{eq:hhA-inequality}, \begin{equation}
    h_{\mathcal{A}}< \frac{C_ha\eta^2}{16\ell } +  3\overline{D}\left(c_1 \left(\frac{2}{C_\kappa}\right)^{d/2\beta}\mathfrak{a}^{-d/2}\eta^{-3d/2}+ 3 \mathrm{e}^{-(C_R/\eta)\log(u_{\mathrm{c}}/u)} \right) < \frac{h}{8\ell}
\end{equation}
where the second inequality follows from \eqref{eq:define_CUPrime}.
Using the definition of $e_*$ in \eqref{eq:define_e_star}, we see that, using the stronger bound on $\vartheta$ in \eqref{eq:goodbound_vartheta},   \begin{align} \label{eq:estar_bound}
    e_* &< \frac{h}{2}L^d\mathcal{C}_*^2 \left(\frac{u}{u_{\mathrm{c}}}\right)^{2(r_*+1)}< c_{e_*} \frac{hL^d}{\mathfrak{a}^{2d}\eta^{4d}} \left(\frac{u}{u_{\mathrm{c}}}\right)^{2(r_*+1)}.
\end{align}
for an O(1) constant $c_{e_*}$.
Now combine these estimates into the estimate of $p_{\mathrm{u}}$, \eqref{eq:bigprop-main}, from Proposition \ref{prop:bound_pu}: using \eqref{eq:estar_bound} for the first term, \eqref{eq:DR_scaling} for the second term (with an extra factor of $L^d$ due to the global operator norm), and combining \eqref{eq:peierls_proof_mathcalE} and \eqref{eq:peierls_proof_mathcalE_2} to bound $(E-E_0) \le \mathcal{E}_{\mathcal{A}}L^d$, we obtain:  \begin{align}
    p_{\mathrm{u}} &\le \frac{16L^d}{h} \left[ \frac{2c_{e_*}h}{\mathfrak{a}^{2d}\eta^{4d}} \mathrm{e}^{-2\lfloor1/(4\sqrt{2}\eta)\rfloor\log (u_{\mathrm{c}}/u) } + 6\overline{D}\mathrm{e}^{-(C_R/\eta) \log (u_{\mathrm{c}}/u) } + \frac{\mathrm{O}(1)\cdot \mathcal{E}_{\mathcal{A}}L^d}{\mathfrak{a}^{2d} \eta^{4d}} \left(2^{-\ell} + 2^\ell \alpha_* \right) \right] \notag \\
    &\le  \mathrm{O}(1)\cdot 2^{-\ell /2} \left[\frac{1}{(\mathfrak{a}\eta^2)^{2d}}+  \frac{\overline{D}}{h}+ \frac{h q_0^{d-2} C_\alpha }{ \widetilde{\mathfrak{a}}\mathfrak{a}^{2d}\eta^{4d} \ell^2}  \right].
\end{align}
In the second line, we used the bounds on $c_\ell$, along with choosing\begin{equation} \label{eq:choice-of-L}
    L = \left\lfloor \exp\left(\frac{\log 2}{8d}\cdot \frac{c_\ell}{\eta}\log\frac{u_{\mathrm{c}}}{u}  \right)  \right\rfloor = \left\lfloor \exp\left(\frac{1}{4d}\cdot \frac{c_p}{\eta}\log\frac{u_{\mathrm{c}}}{u}  \right)  \right\rfloor \le \left\lfloor 2^{\ell/(8d) } \right\rfloor ,
\end{equation}
which ensures scaling \eqref{eq:peierls_L}, along with $L^{2d} < 2^{\ell /2}$ and $\alpha_* < C_\alpha 2^{-2\ell}$.   Note that we have also defined the scaling $c_p$ explicitly in the formula above.  

\section{Approximate Ward identity in typical states}\label{sec:ward}

\subsection{Spatial decomposition of the Hamiltonian}

Some notation will be useful for the discussion that follows.  Recall that $e_i$ is the unit vector in direction $i$ on $\mathbb{Z}^d$ or $\mathbb{Z}_L^d$. Define \begin{equation}
    H_* := K+D = \widetilde{H}-R.
\end{equation}
Since $R$ can explicitly have dangerous umklapp processes, we will not even attempt to control momentum conservation due to $R$.  We will need to do a better job with $H_*$.    In what follows, we introduce a translation covariant decomposition \begin{equation}
    H_* = \sum_{x\in \mathbb{Z}_L^d} h_x. \label{eq:H*decomposition}
\end{equation}
A careful way to do this is to choose any translation-covariant support-based decomposition of $F$, introduced in Section~\ref{sec:SWT}, and write \begin{equation}
    h_x := \mathbb{P} \left(\frac{\mathsf{K}_x + \mathsf{K}_x^\dagger}{2} + \sum_{j=1}^{r_*} \mathsf{F}_{j,x}\right) \label{eq:H*decomposition2}
\end{equation}
where, given a suitable support-based decomposition of $F$ which retains at most $(j+1)$-body interactions in each $F_j$, we define: \begin{equation}
    \mathsf{F}_{j,x} := \sum_{X\ni x}\frac{1}{|X|}F_{j,X}. \label{eq:define_mathsfFjx}
\end{equation}
\eqref{eq:wt_normalized} implies that $\mathbb{P}K=K$; as such, from \eqref{eq:defining_D}, we see that \eqref{eq:H*decomposition} and \eqref{eq:H*decomposition2} are consistent.  

A small remark here is further in order:  because we could use a  quartic simplicial decomposition to define $U$ in \eqref{eq:def_U}, the bounds from Theorem~\ref{thm:SWT} on the quasilocality of $F_j$ may be freely applied to a simplicial decomposition $F_{j,X}$; because the filtering is done with $K$, which does not increase the order of any monomial, we are guaranteed the existence of the desired decomposition in \eqref{eq:define_mathsfFjx}.

\begin{prop}[$h_x$ is quasilocal when anchored at $x$] \label{prop:hx_quasilocal}
    If $\kappa$ obeys \eqref{eq:kappa_lDelta_bound}, \begin{equation} \label{eq:hxkappa4x}
        \lVert h_x\rVert_{\kappa_0/4;x} \le \mathcal{C}\left(\ell_\Delta \max\left(1,\log\frac{4}{\kappa_0}\right)\right)^{d} \left( \left\lVert \frac{\mathsf{K}_x + \mathsf{K}_x^\dagger}{2} \right\rVert_{\kappa_0/2}+ 2V_0\right).
    \end{equation}
\end{prop}
\begin{proof}
    Each term in $h_x$ has support at $x$ by construction, so we may apply Proposition \ref{prop:filter_quasilocal}.  As discussed below Definition~\ref{def:quasilocal}, we may use the original support-based decomposition used for $F_j$ in \eqref{eq:define_mathsfFjx}, which leads to an identical upper bound on $\lVert \mathsf{F}_{j,x}\rVert_{\kappa;x}$ as $\lVert F_j\rVert_\kappa$.   From \eqref{eq:bound_ustar} and \eqref{eq:Fj_bound}, we see that \begin{equation}
        \sum_{j=1}^{r_*}\lVert F_j \rVert_{\kappa_0/4} \le \lVert F_1\rVert_{\kappa_0/2} \sum_{j=1}^{r_*}2^{-(j-1)} \le 2V_0.
    \end{equation} 
    Hence we obtain \eqref{eq:hxkappa4x}.
\end{proof}

\subsection{Three notions of discrete derivative}
A crucial part of our construction will be multiple notions of discrete derivatives, which we now introduce.  One natural approximation to the derivative is, for any operator $A$, \begin{equation}
    \partial^i_{P} A  := -\mathrm{i}[P^i, A],
\end{equation}
in perfect/obvious analogy with the fact that $H$ generates time-translations in quantum mechanics.   Another natural approximation to an explicitly localized operator $\lbrace A_z\rbrace$ comes from defining \begin{equation}
    \partial^i_{\mathrm{ql}}A_x := \sum_y (\partial^i_{\mathrm{ql}})_{x,y}A_y.
\end{equation}
$\partial^i_{\mathrm{ql}}$ was defined in \eqref{eq:diql}.  To understand the difference between these two objects, it is useful to think about decomposing an $\ell$-body interaction in $h_x$ in the Fourier basis.  We emphasize that this is not a quasilocal change of basis; nevertheless, this discussion will be very illuminating to understand the construction that follows.  Defining $q_{\mathrm{ex}} := q_1^\prime + \cdots + q_\ell^\prime - q_1-\cdots - q_\ell$,  \begin{align}
    h_x &\supset c_{\alpha_1^\prime,x+z_1^\prime}^\dagger \cdots c_{\alpha^\prime_\ell, x+z_\ell^\prime}^\dagger c_{\alpha_1,x+z_1} \cdots c_{\alpha_\ell,x+z_\ell}  \notag \\
    &\rightarrow \frac{1}{L^{d\ell}}\sum_{q_1,\ldots, q_\ell^\prime } \mathrm{e}^{-\mathrm{i}q_{\mathrm{ex}}\cdot x} \mathrm{e}^{\mathrm{i}q_1 \cdot z_1} \cdots \mathrm{e}^{-\mathrm{i}q_\ell^\prime \cdot z_\ell^\prime} c_{\alpha_1^\prime,q_1^\prime}^\dagger \cdots c_{\alpha^\prime_\ell, q_\ell^\prime}^\dagger c_{\alpha_1,q_1} \cdots c_{\alpha_\ell,q_\ell} =: \mathcal{O}_x.
\end{align}
Since all the $x$-dependence in this motif now sits entirely in the exponential, \begin{equation}
    \partial^i_{\mathrm{ql}}\mathcal{O}_x= -\mathrm{i}\mathfrak{p}(q_{\mathrm{ex}}^i) \mathcal{O}_x, \label{eq:diqlOx}
\end{equation}
using the definitions of $\partial^i_{\mathrm{ql}}$ and $\mathfrak{p}$ from Section~\ref{sec:momentum}.  In contrast, the $P^i$ commutator acts as a derivation:  $\partial_P^i(AB) = (\partial_P^iA)B+A(\partial_P^iB)$.  Since $\partial^i_P c_{\alpha,q} = \mathrm{i}\mathfrak{p}(q_i)c_{\alpha,q}$ and $\partial^i_P c_{\alpha,q}^\dagger = -\mathrm{i}\mathfrak{p}(q_i)c_{\alpha,q}^\dagger$, \begin{equation}
    \partial^i_P \mathcal{O}_x = -\mathrm{i}\left[\mathfrak{p}(q_1^\prime) + \cdots + \mathfrak{p}(q_\ell^\prime) - \mathfrak{p}(q_1)-\cdots - \mathfrak{p}(q_\ell) \right]\mathcal{O}_x. \label{eq:diPOx}
\end{equation}
We see that the difference $\partial^i_P\mathcal{O}_x - \partial^i_{\mathrm{ql}}\mathcal{O}_x$ is only non-zero when at least one of $q_{\mathrm{ex}}$, $q_i$, or a $q_i^\prime$ is large ($|q|>3\pi/4$).

A final set of definitions we will find useful is the following naive finite-difference derivative acting on any operator: \begin{equation}
    \partial^i_{\mathrm{e}}A_x := A_x - A_{x-e_i},
\end{equation}
along with the following simple construction for a divergence-free operator (up to a desired source and sink): 
\begin{prop}[Discrete vector field with specified divergence]\label{prop:chi}
    Given $u,v\in \mathbb{Z}_L^d$, construct a shortest Manhattan distance path between $u$ and $v$ as follows:  write $v-u=(a_1,\ldots, a_d)$ and minimize each $|a_j|$ mod $L$.\footnote{To break the tie if $L$ is even, take $L/2$ instead of $-L/2$.}  A canonical shortest path is $(u,u+\mathrm{sign}(a_1)e_1,\ldots, u+a_1e_1, u+a_1e_1 + \mathrm{sign}(a_2)e_2,\ldots, v)$; label this path $\gamma_{u\rightarrow v}$.

    Using this canonical shortest path, define the function $\chi^i_{x;u\rightarrow v}$ to be 0 if the edge from $x$ to $x+e_i$ is not included in the canonical path $\gamma_{u\rightarrow v}$, and $\pm1$ otherwise, with the sign determining whether or not the edge is aligned with $\gamma_{u\rightarrow v}$.  To write this as an equation, for convenience we use translation covariance to set $u=0$, translating the resulting equation appropriately for the general case.  Set $\chi_{x; u\rightarrow u}=0$, while for $v\ne u$,  \begin{equation}
        \chi^i_{x; 0\rightarrow v} = \left\lbrace \begin{array}{ll} +1 &\ x_j=v_j \text{ if }j<i, \; x_j=0 \text{ if }j>i, \; 0\le x_i<v_i \\ -1 &\ x_j=v_j \text{ if }j<i, \; x_j=0 \text{ if }j>i, \; 0> x_i\ge v_i \\ 0 &\ \text{else} \end{array}\right..
    \end{equation}
    Then the following identity holds: \begin{equation}
        \sum_{i=1}^d \partial^i_{\mathrm{e}}\chi^i_{x; u\rightarrow v} = \delta_{x,u}-\delta_{x,v}. \label{eq:div_chi}
    \end{equation}
\end{prop}
\begin{proof}
    Recall that without loss of generality we work with $u=0$.  \eqref{eq:div_chi} is trivial if $u=v$ since then both the left and right hand side are zero.  Otherwise, letting $z_i := (v_1,\ldots, v_i,0,\ldots0)$,  \begin{align}
        \sum_{i=1}^d \partial^i_{\mathrm{e}}\chi^i_{x; 0\rightarrow v} &= \sum_{i=1}^d \left[\chi^i_{x;0\rightarrow v} - \chi^i_{x-e_i;0\rightarrow v} \right] = \sum_{i=1}^d (\delta_{x_i,0}-\delta_{x_i,v_i})\prod_{j<i}\delta_{x_j,v_j} \prod_{j>i}\delta_{x_j,0}.
    \end{align}
    To understand the last equality, notice that a fixed $\partial^i_{\mathrm{e}}\chi^i_x$ is sensitive only to coordinate changes in direction $i$, and the difference is nonzero only at the endpoints (the remaining signs are easily checked for either sign of $v_i$; if $v_i=0$ the term automatically vanishes).  Performing the telescoping sum we obtain \eqref{eq:div_chi} at $u=0$. 
\end{proof}
\begin{prop}\label{prop:chi_manhattan}
    If $\chi^i_{x; u\rightarrow v}\ne 0$, then $|x-u|+|x-v| = |u-v|$.  
\end{prop}
\begin{proof}
    Notice that $\chi^i_{x; u\rightarrow v}\ne 0$ only when $x$ lies on the path $\gamma_{u\rightarrow v}$.  For any such point, by the construction above, the desired Manhattan distance equality holds.
\end{proof}

\subsection{Constructing a stress tensor}

We now introduce a natural notion of stress tensor, which is a very  direct analogy to the charge and energy currents constructed in \cite{KapustinSpodyneiko2020,KapustinSpodyneiko2021}.  We do not claim this is the only possible stress tensor that makes sense;  however, the subsequent two propositions will show that our choice is both a quasilocal operator and it obeys a natural (approximate) Ward identity.
\begin{defn}[Stress tensor]
    Define the stress tensor as the following operator: \begin{equation} \label{eq:define_tauji}
        \tau^{ji}_x := \frac{1}{2}\sum_{y,z\in\mathbb{Z}_L^d}\chi^j_{x;y\rightarrow z}J^i_{yz} - \frac{1}{2} \delta^{ij}\sum_{r\ge 1}\mathcal{G}_r\sum_{s=-r+1}^r h_{x+se_i},
    \end{equation}
    where the antisymmetric $J^i_{xy}=-J^i_{yx}$ is defined as \begin{equation}
        J^i_{xy} := \mathrm{i}[h_x, g^i_y] - \mathrm{i}[h_y,g^i_x].
    \end{equation}
    The global stress tensor operator is simply \begin{equation}
        \tau^{ji} := \sum_{x\in\mathbb{Z}_L^d}\tau^{ji}_x.
    \end{equation}
\end{defn}

\begin{prop}[Sourced momentum continuity equation]\label{prop:ward}
    The following operator identity holds: \begin{equation}
        \mathrm{i}[H_*,g^i_x] +\sum_{j=1}^d\partial^j_{\mathrm{e}} \tau^{ji}_x  = \overline{\mathfrak{s}}^i_x := \partial^i_P h_x - \partial^i_{\mathrm{ql}}h_x. \label{eq:ward}
    \end{equation}
    Moreover, the momentum conservation-violating source $\overline{\mathfrak{s}}^i_x$ obeys: \begin{equation}
        \overline{\mathfrak{s}}^i_x = Q_h \overline{\mathfrak{s}}^i_x Q_h. \label{eq:mathfraks-Qh}
    \end{equation}
\end{prop}
\begin{proof}
    This follows from a direct calculation.  Using Proposition \ref{prop:chi}, \begin{align}
       \frac{1}{2} \sum_{j=1}^d \partial^j_{\mathrm{e}} \sum_{y,z\in\mathbb{Z}_L^d}\chi^j_{x;y\rightarrow z}J^i_{yz} &= \frac{1}{2}\sum_{y,z\in\mathbb{Z}_L^d}(\delta_{xy} - \delta_{xz})J^i_{yz} =  \sum_{y\in\mathbb{Z}_L^d}J^i_{xy} = -\mathrm{i}[P^i,h_x]-\mathrm{i}[H_*,g_x^i]. \label{eq:ward_derive_1}
    \end{align}
    Similarly, \begin{align}
        \frac{1}{2} \partial^i_{\mathrm{e}}\sum_{r\ge 1}\mathcal{G}_r \sum_{s=-r+1}^r h_{x+se_i} &= \frac{1}{2} \sum_{r\ge 1}\mathcal{G}_r \sum_{s=-r+1}^r (h_{x+se_i} - h_{x+(s-1)e_i}) \notag \\
        &= \frac{1}{2}\sum_{r\ge 1}\mathcal{G}_r (h_{x+re_i}-h_{x-re_i}) = \partial^i_{\mathrm{ql}}h_x. \label{eq:ward_derive_2}
    \end{align}
    Combining \eqref{eq:ward_derive_1} and \eqref{eq:ward_derive_2} we obtain \eqref{eq:ward}.

    \eqref{eq:mathfraks-Qh} follows from the fact that $\overline{\mathfrak{s}}^i_x$ is Hermitian, along with $\overline{\mathfrak{s}}^i_x(I-Q_h)=0$.  This latter identity is a consequence of Theorem~\ref{thm:no_umklapp}, along with \eqref{eq:diqlOx} and \eqref{eq:diPOx}. 
\end{proof}

\begin{prop}\label{prop:tau_quasilocal}
   If $\lVert h_x\rVert_{\kappa;x}$ and $\lVert g^i_x\rVert_{\kappa;x}$ are finite, then $\tau^{ji}$ is a quasilocal operator: $\lVert \tau^{ji}_x\rVert_{\kappa/4;x} < \infty$. 
\end{prop}
\begin{proof}
    The triangle inequality implies that \begin{equation}
        \left\lVert \tau^{ji}_x\right\rVert_{\kappa/4;x} \le \left\lVert \frac{1}{2}\sum_{y,z\in\mathbb{Z}_L^d}\chi^j_{x;y\rightarrow z} J^i_{yz} \right\rVert_{\kappa/4;x} + \left\lVert \frac{1}{2} \sum_{r\ge 1}\mathcal{G}_r \sum_{s=-r+1}^r h_{x+se_i}\right\rVert_{\kappa/4;x} . \label{eq:tau_quasilocal_expand}
    \end{equation}
    We address the contributions from each term separately. 
    
    In the first term, the object of interest is $ \lVert [h_y,g^i_z]\rVert_{\kappa/4;x}$ for points $x$ that lie on the shortest path $\gamma_{y\rightarrow z}$.   If we expand out the two operators \begin{subequations}
        \begin{align}
            h_y &:= \sum_{r\ge 0}h_{y,r} \\
            g^i_z &:= \sum_{s\ge 0} g_{z,s},
        \end{align}
    \end{subequations}
    where $h_{y,r}$ is supported on sites within a distance $r$ of $y$ (and contains only terms that cannot be included in $h_{y,r-1}$), then $\lVert h_{y,r}\rVert \le \lVert h_y\rVert_{\kappa,y} \mathrm{e}^{-\kappa r^\beta}$ due to quasilocality.   The commutator $[h_{y,r},g_{z,s}]=0$ if $r+s<|y-z|$, as these two operators cannot share any overlapping support.  Proposition \ref{prop:chi_manhattan} moreover implies that \begin{equation}
        \mathrm{supp} [h_{y,r},g_{z,s}] \subset \mathsf{B}_{2(r+s)+1}(x) := \lbrace u\in \mathbb{Z}_L^d :|x-u|\le 2(r+s)+1\rbrace;
    \end{equation}
    because $x$ lies on the shortest path between $y$ and $z$.  Putting these facts together, along with the fact that $\mathrm{diam}(\mathsf{B}_R)\le 2R+1$ and that $y,z\in \mathsf{B}_{r+s}(x)$, we conclude that   \begin{align}
        \left\lVert \sum_{y,z\in\mathbb{Z}_L^d}\chi^j_{x;y\rightarrow z} J^i_{yz} \right\rVert_{\kappa/4;x} &\le \sum_{y,z}\sum_{r,s\; : \; r+s \ge |y-z|} \lVert [h_{y,r},g_{z,s}]\rVert \mathrm{e}^{\kappa (4(r+s+1))^\beta /4} \notag \\
        &\le \sum_{r,s \ge 0} \sum_{y,z\in \mathsf{B}_{r+s}(x)} \lVert h_{y}\rVert_{\kappa}\lVert g^i_{z}\rVert_{\kappa}\mathrm{e}^{-\kappa(r^\beta+s^\beta)} \mathrm{e}^{\kappa 4^{\beta-1}  (r+s+1)^\beta}\notag \\
        &\le \sum_{r,s \ge 0} (3(r+s+1))^{2d}\lVert h_{y}\rVert_{\kappa;y}\lVert g^i_{z}\rVert_{\kappa;z}\mathrm{e}^{-\kappa(r^\beta+s^\beta)} \mathrm{e}^{\kappa 4^{\beta-1}  (r+s+1)^\beta}\notag \\
        &\le c_\chi^\prime \kappa_\chi^{-2d/\beta} \lVert h_{y}\rVert_{\kappa;y}\lVert g^i_{z}\rVert_{\kappa;z}\sum_{r,s \ge 0}\mathrm{e}^{-(\kappa-\kappa_\chi-4^{\beta-1}\kappa)(r^\beta+s^\beta)} \notag \\
        &\le c_\chi \kappa^{-2(d+1)/\beta} \lVert h_{y}\rVert_{\kappa;y}\lVert g^i_{z}\rVert_{\kappa;z} \label{eq:tau_quasilocal_1}
    \end{align}
    where $c_\chi^\prime$ and $c_\chi$ are positive O(1) constants, and in the last step we took $\kappa_\chi = \frac{1}{2}(1-4^{\beta-1})\kappa$ to ensure the final sum over $r$ and $s$ converges.

    Now we turn to the second term in \eqref{eq:tau_quasilocal_expand}.  Using Proposition \ref{prop:hx_quasilocal}, we see that \begin{align}
        \left\lVert \sum_{r=1}^{\lfloor L/2\rfloor }|\mathcal{G}_r| \sum_{s=-r+1}^r h_{x+se_i}\right\rVert_{\kappa/4;x} &\le  \sum_{r=1}^{\lfloor L/2\rfloor }|\mathcal{G}_r| \sum_{s=-r+1}^r \left\lVert  h_{x+se_i}\right\rVert_{\kappa/4;x+se_i}\mathrm{e}^{\kappa |s|^\beta /4} \notag \\
        &\le \lVert h_x\rVert_{\kappa/4;x} \sum_{r=1}^{\lfloor L/2\rfloor } 2r \mathrm{e}^{\kappa r^\beta/4}|\mathcal{G}_r|.  \label{eq:tau_quasilocal_2}
    \end{align}
    Here $\mathcal{G}_r$ are the periodically-identified versions of \eqref{eq:Gy_decay} appropriate for the finite-size model;  nevertheless, from the form of \eqref{eq:Gy_decay}, we see that the sum converges.  Since both of the terms in \eqref{eq:tau_quasilocal_expand} are finite, this proves that $\tau^{ij}_x$ is quasilocal and anchored around $x$, as claimed.
\end{proof}

  Thus far, we have only used $H_*$ to define time evolution.  In order to fix this, we write \begin{equation}
    \mathrm{i}[\widetilde{H},g^i_x] + \sum_{j=1}^d \partial^j_{\mathrm{e}}\tau^{ji}_x = \overline{\mathfrak{s}}^i_x + \mathrm{i}[R, g^i_x] =: \mathfrak{s}^i_x. \label{eq:ward_identity}
\end{equation} 
$\mathfrak{s}^i_x$ and $\overline{\mathfrak{s}}^i_x$ are quite similar as operators because $R$ is so small.   More precisely, we will want the following two estimates for the proof of our main theorem, which will come shortly:
\begin{prop}\label{prop:source_L2}
    The following two inequalities hold for any O(1) constant $a_{\mathfrak{s}}<c_p/2$, and constant $C_{\mathfrak{s}}$ that depends at most polynomially on $\eta$: \begin{subequations}\begin{align}
    \lVert \mathfrak{s}^i_x\rVert &\le C_{\mathfrak{s}}W, \label{eq:norm_six} \\
        \lVert \mathfrak{s}^i_x \sqrt{\rho_E} \rVert_2 &\le \epsilon_{\mathfrak{s}}:= C_{\mathfrak{s}}W \exp\left(-\frac{a_{\mathfrak{s}}}{\eta}\log \frac{u_{\mathrm{c}}}{u}\right). \label{eq:norm_sixrhoE}
    \end{align}\end{subequations}
\end{prop}
\begin{proof}
For the first inequality, we use the fact that \begin{align} \label{eq:overline_six_bound}
    \left\lVert \overline{\mathfrak{s}}^i_x \right\rVert  &= \left\lVert \left(\partial^i_P - \partial^i_{\mathrm{ql}}\right)\mathbb{P}\left(\frac{\mathsf{K}_x + \mathsf{K}_x^\dagger}{2} + \sum_{j=1}^{r_*} \mathsf{F}_{j,x}\right) \right\rVert  = \left\lVert \mathbb{P}\left(\partial^i_P - \partial^i_{\mathrm{ql}}\right)\left(\frac{\mathsf{K}_x + \mathsf{K}_x^\dagger}{2} + \sum_{j=1}^{r_*} \mathsf{F}_{j,x}\right) \right\rVert \notag \\
    &\le \left\lVert \left(\partial^i_P - \partial^i_{\mathrm{ql}}\right)\left(\frac{\mathsf{K}_x + \mathsf{K}_x^\dagger}{2} + \sum_{j=1}^{r_*} \mathsf{F}_{j,x}\right) \right\rVert .
\end{align}
In the first line, we used the fact that the superoperator $\mathbb{P}$ commutes with both $\partial_P^i$ (which is a commutator with the $\Delta=0$-diagonal operator $P^i$) and with $\partial^i_{\mathrm{ql}}$, which simply adds together operators supported on different sites linearly.  The second line uses the fact that $\lVert \mathbb{P}A \rVert \le \lVert A\rVert$, which follows from \eqref{eq:wt_normalized} and the triangle inequality.  Then we use that \begin{subequations}
    \begin{align}
        \left\lVert (\partial_P^i-\partial^i_{\mathrm{ql}}) \frac{\mathsf{K}_x+\mathsf{K}_x^\dagger}{2} \right\rVert &\le c_d \kappa^{-d/\beta} \lVert P^i\rVert_\kappa \lVert \mathsf{K}_x\rVert_{\kappa;x}+ \lVert \mathsf{K}_x\rVert   \sum_{r\ge 1}|\mathcal{G}_r| , \\
        \left\lVert \left(\partial^i_P - \partial^i_{\mathrm{ql}}\right) \sum_{j=1}^{r_*} \mathsf{F}_{j,x} \right\rVert  &\le  \left(c_d \kappa^{-d/\beta} \lVert P^i\rVert_\kappa + \sum_{r\ge 1}|\mathcal{G}_r|\right)\sum_{j=1}^{r_*}\left\lVert \mathsf{F}_{j,x}\right\rVert_{\kappa;x} \notag \\
        &\le \mathrm{O}(1)\cdot \kappa^{-d/\beta} \cdot 2V_0 \le \mathrm{O}(1)\cdot W u \mathfrak{a}^{-d}\eta^{-3d}
    \end{align}
\end{subequations}
where the final line used \eqref{eq:Fj_bound} and \eqref{eq:choosing_kappa}.   Both lines depend on at most a factor of $W$ times a polynomial prefactor $\sim \eta^{-3d}$.  Notice that using Proposition~\ref{prop:anchored-kappa-norm-commutator} and \eqref{eq:DR_scaling}: \begin{equation}\label{eq:Rg-commutator-norm}
        \left\lVert [R,g^i_x]\right\rVert \le c_d \left(\frac{\kappa}{4}\right)^{-d/\beta}\lVert R\rVert_{\kappa/4} \lVert g^i_x\rVert_{\kappa/4;x} = \mathrm{poly}(\eta) \exp\left(-\frac{C_R}{\eta}\log \frac{u_{\mathrm{c}}}{u}\right).
    \end{equation}
    Hence since $\lVert \mathfrak{s}^i_x\rVert \le \lVert \overline{\mathfrak{s}}^i_x\rVert + \lVert [R,g^i_x]\rVert$, we obtain  \eqref{eq:norm_six}.

Now we derive \eqref{eq:norm_sixrhoE}: \begin{equation}
       \lVert \mathfrak{s}^i_x \sqrt{\rho_E} \rVert_2  \le  \left\lVert Q_h \overline{\mathfrak{s}}^i_x Q_h \sqrt{\rho_E} \right\rVert_2  + \left\lVert [R,g^i_x] \sqrt{\rho_E} \right\rVert_2  \le \left\lVert \overline{\mathfrak{s}}^i_x \right\rVert  \sqrt{p_{\mathrm{u}}} + \left\lVert [R,g^i_x]\right\rVert . \label{eq:sixrhoE_2_bound}
    \end{equation}
    The first term can be bounded by Theorem \ref{thm:peierls} and \eqref{eq:overline_six_bound}, which can be upper bounded by $C_{\mathfrak{s}}W$ as discussed above; the second term is bounded by \eqref{eq:Rg-commutator-norm}.    
    In the proof of Theorem \ref{thm:peierls}, we found that the decay exponent of $p_{\mathrm{u}}$ was smaller than $C_R$, meaning that the first term dominates in \eqref{eq:sixrhoE_2_bound}.  For any $a_{\mathfrak{s}}<c_p/2$, where $c_p<C_R$ is the decay exponent in \eqref{eq:pu_peierls}, we obtain \eqref{eq:norm_sixrhoE}.
\end{proof}

\subsection{Proof of Theorem \ref{thm:main}}\label{sec:thm_proof}
We are finally ready to prove the main theorem.   The first step is to define the momentum density, stress tensor, and Ward identity source  on the finite-size torus model by undoing the SWT: \begin{subequations}
    \begin{align}
        \widetilde{g}^i_x &:= U_*^\dagger g^i_x U_*, \\
        \widetilde{\tau}^{ji}_x &:= U_*^\dagger \tau^{ji}_x U_*, \\
        \widetilde{\mathfrak{s}}^i_x &:= U_*^\dagger \mathfrak{s}^i_x U_*.
    \end{align}
\end{subequations}
Since $\widetilde{H} = U_* HU_*^\dagger$ in the finite-size model, conjugating \eqref{eq:ward_identity} by $U_*$ gives \begin{equation}
    \mathrm{i}[H, \widetilde{g}^i_x] + \sum_{j=1}^d \partial^j_{\mathrm{e}}\widetilde{\tau}^{ji}_x = \widetilde{\mathfrak{s}}^i_x .
\end{equation}
Proposition \ref{prop:source_L2} holds unchanged after conjugation as well.   Corollary~\ref{cor:SWT_quasilocal} shows that these rotated operators stay quasilocal.   For later reference, notice that since Corollary~\ref{cor:SWT_quasilocal} reduces $\kappa \rightarrow \kappa/2$, while Proposition~\ref{prop:tau_quasilocal} reduces $\kappa \rightarrow \kappa/4$, if we start with inputs at norm $\kappa_0/4$, the final quasilocal $\kappa$-norm bounds on the SWT-conjugated operators uses \begin{equation}
    \kappa = \frac{\kappa_0}{32}. \label{eq:kappa32}
\end{equation}

Next, we transition from the finite-size torus model to the infinite lattice.   This is readily done following Corollary~\ref{cor:SWT_quasilocal}. Take  the torus $\mathbb{Z}_L^d$ to be centered around the lattice point $x$.     Pick \begin{equation}
    r := \max\left(0, \; \left\lfloor \frac{L}{16} - \ell_V \right\rfloor\right), \label{eq:rL16}
\end{equation}
and define the fields $\widetilde{g}^{i,(r)}_x$ and $\widetilde{\tau}^{ji,(r)}_x$ as the versions of these operators truncated inside the ball $\lbrace x\rbrace^{+r}$.  Next define \begin{equation}
    \widetilde{\mathfrak{s}}^{i,(r)}_x := \mathrm{i}[H, \widetilde{g}^{i,(r)}_x] + \sum_{j=1}^d \partial^j_{\mathrm{e}}\widetilde{\tau}^{ji,(r)}_x. \label{eq:sixr}
\end{equation} 
Here $H$ can denote either the infinite-lattice Hamiltonian or the finite-size (torus) Hamiltonian, because these unrotated Hamiltonians are strictly finite range.  Notice that \begin{equation}
    \mathrm{supp}\left(\widetilde{\mathfrak{s}}^{i,(r)}_x\right)\subseteq \lbrace x\rbrace^{+(r+\ell_V)}, \label{eq:supp_mathfrak_s}
\end{equation}
because the range of $H$ is at most $\ell_V\ge 1$, while the discrete derivative $\partial^j_{\mathrm{e}}$ increases the range by exactly one at worst.  The simple inequality \begin{align} \label{eq:define_epsilonr}
    \left\lVert \mathfrak{s}^{i,(r)}_x - \mathfrak{s}^i_x \right\rVert =  \left\lVert \mathrm{i}[H,\widetilde{g}^{i,(r)}_x-\widetilde{g}^i_x] + \sum_{j=1}^d \partial^j_{\mathrm{e}}\left(\widetilde{\tau}^{ji,(r)}_x  - \widetilde{\tau}^{ji}_x \right)  \right\rVert \le M L^d \mathrm{e}^{-\kappa r^\beta} =: \epsilon_r ,
\end{align}
follows, where the constant \begin{equation}
    M \le 2C_{\mathrm{dress}}C^\prime \kappa^{-d/\beta} \left[ \lVert H\rVert \lVert \widetilde{g}^i_x\rVert_{\kappa;x} + d\max_j\lVert\widetilde{\tau}^{ji}_x\rVert_{\kappa;x}  \right]L^{-d} 
\end{equation}
is at most polynomial in $\eta^{-1}$.  
Therefore, from Proposition~\ref{prop:source_L2}, \begin{equation}
    \left\lVert \widetilde{\mathfrak{s}}^{i,(r)}_x \sqrt{\widetilde{\rho}_E}\right\rVert_2 \le \epsilon_r + \epsilon_{\mathfrak{s}}. \label{eq:epsilonrepsilons}
\end{equation}
Ultimately, the momentum density, stress tensor, and source used in the statement of Theorem~\ref{thm:main} are precisely these $r$-restricted choices, e.g. $\widetilde{g}^{i,(r)}_x$.

Restrict to a box of size $\widetilde{L} = \lfloor L/4\rfloor$, with $L$ given in \eqref{eq:peierls_L}, and let $H_{\widetilde{L}}$ denote the Hamiltonian with open boundary conditions on this smaller box.   Since all of $H_\infty$, $H_L$ and $H_{\widetilde{L}}$ are strictly local, we may apply the local Lieb-Robinson bound (Theorem~\ref{thm:LR-local}) and the Duhamel identity to show that:  \begin{align}\label{eq:HL_LR}
    \left\lVert \mathrm{e}^{\mathrm{i}t\cdot \mathrm{ad}_{H_L}}\widetilde{\mathfrak{s}}_x^{i,(r)} - \mathrm{e}^{\mathrm{i}t\cdot \mathrm{ad}_{H_{\widetilde{L}}}}\widetilde{\mathfrak{s}}_x^{i,(r)}\right\rVert &= \left\lVert \int\limits_0^t \mathrm{d}s \; \mathrm{e}^{\mathrm{i}(t-s)\cdot \mathrm{ad}_{H_L}}\mathrm{ad}_{H_L-H_{\widetilde{L}}}\mathrm{e}^{\mathrm{i}s\cdot \mathrm{ad}_{H_{\widetilde{L}}}}\widetilde{\mathfrak{s}}^{i,(r)}_x  \right\rVert \notag \\
    &\le 2\lVert H_L-H_{\widetilde{L}}\rVert \lVert \widetilde{\mathfrak{s}}^{i,(r)}_x\rVert \mathrm{e}^{-\mu(L/32-v_{\mathrm{LR}}t)}t \notag \\
    &\le 4L^d \lVert H\rVert_{\kappa=0} \lVert \widetilde{\mathfrak{s}}^{i,(r)}_x\rVert \mathrm{e}^{-\mu(L/32-v_{\mathrm{LR}}t)}t =:\epsilon_{\mathrm{LR}}.
\end{align}
To bound the commutator in the inequalities above, sum over interactions that cross the boundary of the box $\mathbb{Z}_{\widetilde{L}}^d$.  Such terms can have are supported at a distance of at least $L/8 - \ell_V$ away from the point $x$.  From \eqref{eq:rL16}, we see that every term in $H$ that contributes to the commutator is supported at least $L/32$ sites away from $x$.  
 An identical inequality holds if we replace $H_L$ with $H_\infty$ in \eqref{eq:HL_LR}, as the commutator with $H_\infty-H_{\widetilde{L}}$ on a local operator supported near $x$  is identical due to strict locality of the unrotated Hamiltonians (up to boundary conditions).    Therefore, given any state $\rho$ obeying \eqref{eq:define_epsilon_rho}, \begin{align}
    \left\lVert \left(\mathrm{e}^{\mathrm{i}t\cdot \mathrm{ad}_{H_\infty}} \widetilde{\mathfrak{s}}_x^{i,(r)} \right)\sqrt{\rho} \right\rVert_2 &\le \epsilon_{\mathrm{LR}} + \left\lVert \left(\mathrm{e}^{\mathrm{i}t\cdot \mathrm{ad}_{H_{\widetilde{L}}}} \widetilde{\mathfrak{s}}_x^{i,(r)} \right)\sqrt{\rho} \right\rVert_2  \notag \\
    &\le \epsilon_{\mathrm{LR}} + \left\lVert \left(\mathrm{e}^{\mathrm{i}t\cdot \mathrm{ad}_{H_{\widetilde{L}}}} \widetilde{\mathfrak{s}}_x^{i,(r)} \right)\sqrt{\widetilde{\rho}_E} \right\rVert_2 +\sqrt{\epsilon_\rho}\lVert \widetilde{\mathfrak{s}}^{i,(r)}_x\rVert  \notag \\
    &\le \sqrt{\epsilon_\rho}\lVert \widetilde{\mathfrak{s}}^{i,(r)}_x\rVert + 2\epsilon_{\mathrm{LR}} + \left\lVert \left(\mathrm{e}^{\mathrm{i}t\cdot \mathrm{ad}_{H_{L}}} \widetilde{\mathfrak{s}}_x^{i,(r)} \right)\sqrt{\widetilde{\rho}_E} \right\rVert_2 \notag \\
    &\le \sqrt{\epsilon_\rho}\lVert \widetilde{\mathfrak{s}}^{i,(r)}_x\rVert + 2\epsilon_{\mathrm{LR}} + \left\lVert  \widetilde{\mathfrak{s}}_x^{i,(r)} \sqrt{\widetilde{\rho}_E} \right\rVert_2 \notag \\
    &\le \sqrt{\epsilon_\rho}\left(\epsilon_r+ C_{\mathfrak{s}}W \right) + 2\epsilon_{\mathrm{LR}}  + \epsilon_r+\epsilon_{\mathfrak{s}}, \label{eq:Hinfty_sirx}
\end{align}
where the first and third line used \eqref{eq:HL_LR}, the second line used \eqref{eq:define_epsilon_rho}, the fourth line used \eqref{eq:epsilonrepsilons} and the stationarity of $\widetilde{\rho}_E$ under time evolution by $H_L$, and the final line used Proposition \ref{prop:source_L2} and \eqref{eq:define_epsilonr}.  Given $r\sim L$, we see that $\epsilon_r$ terms are negligible, as is $\epsilon_{\mathrm{LR}}$ so long as \eqref{eq:t_bound} holds with \begin{equation}
    c_t = \frac{\mathfrak{a}}{64c_v C_{\ell_V}W},
\end{equation}
where we used \eqref{eq:define_CLV} and \eqref{eq:vLR_Lv} to extract the worst-case $\eta$-dependence for \eqref{eq:t_bound}.
Now,  $\epsilon_r$ and $\epsilon_{\mathrm{LR}}$ are both superpolynomially suppressed in $L\sim \exp(\mathrm{O}(\eta^{-1}))$.  Therefore, we find that for small enough $\eta$ (we can choose $\eta_{\mathrm{c}}$ to be small enough that this is true): \begin{align}
    \mathrm{tr}\left(\rho \left( \widetilde{\mathfrak{s}}_x^i(t) \right)^\dagger  \widetilde{\mathfrak{s}}_x^i(t^) \right) &\le 2 \left(\sqrt{\epsilon_\rho}C_{\mathfrak{s}}W + C_{\mathfrak{s}}W \mathrm{e}^{-(a_{\mathfrak{s}}/\eta)\log (u_{\mathrm{c}}/u)}\right)^2 \notag \\
    &\le 4 C_{\mathfrak{s}}^2 W^2 \left(\epsilon_\rho + \mathrm{e}^{-2(a_{\mathfrak{s}}/\eta)\log (u_{\mathrm{c}}/u)}\right). \label{eq:sirxt2}
\end{align}    \eqref{eq:thm_small_source} then follows from integrating \eqref{eq:sirxt2} over time $t$, with $a_{\mathrm{mom}} = 2a_{\mathfrak{s}}$ and $C_{\mathrm{mom}}=4C_{\mathfrak{s}}^2$.  

\subsection{Proof of Corollary \ref{cor:main}}\label{sec:cor_proof}
Take $t>0$ for simplicity, as the proof is analogous for $t<0$.  Define the positive semidefinite operator \begin{equation}
    B_t := \int\limits_0^t \mathrm{d}t^\prime \left( \widetilde{\mathfrak{s}}_x^i(t^\prime) \right)^\dagger  \widetilde{\mathfrak{s}}_x^i(t^\prime),
\end{equation}and apply Markov's inequality along with \eqref{eq:thm_small_source} to it:  given any decomposition of the form \eqref{eq:sum_psi_alpha}, we know that \begin{equation}
    \mathbb{P}\left[ \mathrm{tr}(\rho_\alpha  B_t )   > C_{\mathrm{mom}}W^2t\sqrt{\delta_{\mathrm{W}}}  \right] \le  \sqrt{\delta_{\mathrm{W}}}. \label{eq:markov_psialpha}
\end{equation} 

The second step is to use Proposition~\ref{prop:anchored-kappa-norm-commutator} to see that for any state $|\psi\rangle$, the function \begin{equation} \label{eq:define_fpsi}
    f_\alpha(t):= \left\lVert \widetilde{\mathfrak{s}}^i_x(t) \sqrt{\rho_\alpha} \right\rVert_2
\end{equation}
is Lipschitz continuous: \begin{equation}
    |f_\alpha(t+s)-f_\alpha(t)| \le \left\lVert \left[ H, \widetilde{\mathfrak{s}}^i_x \right]\right\rVert  \cdot |s| \le c_d \kappa^{-d/\beta} \lVert H\rVert_{\kappa} \left\lVert \widetilde{\mathfrak{s}}^i_x\right\rVert_{\kappa;x}\cdot |s| =: \mathcal{K}|s| \label{eq:lipschitz}
\end{equation}
Note that in this equality, we do not need to use $\widetilde{\mathfrak{s}}^i_x(t)$ in the commutator: the bound above holds in any state $\rho_\alpha$, and we can push time evolution onto $\rho_\alpha$ to obtain the bound.   We now bound the anchored norm $\left\lVert \widetilde{\mathfrak{s}}^i_x\right\rVert_{\kappa;x}$ for a suitable value of $\kappa$, e.g. \eqref{eq:kappa32}:  using \eqref{eq:sixr} as the final source operator in Theorem~\ref{thm:main}, we find \begin{align}
    \left\lVert \widetilde{\mathfrak{s}}^i_x\right\rVert_{\kappa;x} \le c_d \kappa^{-d/\beta}\lVert H\rVert_{2\kappa}\left\lVert \widetilde{g}^{i,(r)}_x \right\rVert_{2\kappa;x} + d\left(1+\mathrm{e}^\kappa\right)\left\lVert \widetilde{\tau}^{ji,(r)}_x \right\rVert_{\kappa;x}
\end{align} 
Using Corollary~\ref{cor:SWT_quasilocal}, the boundedness of $\lVert g^i_x\rVert_{\kappa;x}$ for any $\kappa$, and Proposition~\ref{prop:tau_quasilocal}, we deduce that the above expression is at most polynomial in $\eta^{-1}$, as is the parameter $\mathcal{K}$ introduced in \eqref{eq:lipschitz}.

Now using Lipschitz continuity, we show that if $B_t$ is small, it is because $f_\alpha(t)$ is small at every time.   This is because if we let \begin{subequations}\begin{align}
    M_\alpha &:= \int\limits_0^t \mathrm{d}s \; f_\alpha(s)^2, \\
    F_\alpha &:= \sup_{0\le s \le t} f_\alpha(s),
\end{align}\end{subequations}
then by \eqref{eq:lipschitz}, if $F_\alpha = f_\alpha(s_0)$, then \begin{equation}
     \left( s \in \left[s_0 - \frac{F_\alpha}{2\mathcal{K}} , s_0 + \frac{F_\alpha}{2\mathcal{K}} \right] \cap [0,t]\right) \ge \frac{F_\alpha}{2},
\end{equation}
implying that\begin{equation}
    M_\alpha \ge \frac{F_\alpha^2}{4} \min \left(t , \; \frac{F_\alpha}{2\mathcal{K}} \right). \label{eq:Mpsi_bound}
\end{equation} 
Combining \eqref{eq:define_fpsi} and \eqref{eq:Mpsi_bound}, \begin{equation}
    \left\lVert \widetilde{\mathfrak{s}}^i_x(t) \sqrt{\rho_\alpha} \right\rVert_2 \le 2 \max \left( (\mathcal{K}M_\alpha)^{1/3}, \; \sqrt{\frac{M_\alpha}{t}} \right)=: M_\alpha^\prime .
\end{equation}
Now with probability at least $1-\sqrt{\delta_{\mathrm{W}}}$, we have \begin{equation}
    \left\lVert \widetilde{\mathfrak{s}}^i_x(t) \sqrt{\rho_\alpha} \right\rVert_2  \le 2 \max \left( \left(\mathcal{K}C_{\mathrm{mom}}W^2\right)^{1/3}t^{1/3}\delta_{\mathrm{W}}^{1/6}, \; \sqrt{C_{\mathrm{mom}}}W \delta_{\mathrm{W}}^{1/4} \right) \label{eq:s_psi_alpha}
\end{equation} 
when drawing $\rho_\alpha$ with probability $p_\alpha$.    Choosing $t\lesssim \delta_{\mathrm{W}}^{-1/8}$ we obtain that the right hand side of \eqref{eq:s_psi_alpha} scales as $\delta_{\mathrm{W}}^{1/8}$, which establishes the claimed scaling in \eqref{eq:P_sixt}, with  \begin{equation}
  A_{\mathbb{P}}=4\max\left[(\mathcal{K}C_{\mathrm{mom}}W^2A_t)^{2/3} , \; C_{\mathrm{mom}}W^2 \right] ,
\end{equation} and any O(1) $A_t$.

\subsection{Proof of Corollary~\ref{cor:canonical}}\label{sec:canonical_proof}
We remind the reader that in this subsection, as in the statement of Corollary~\ref{cor:canonical}, the parameter $\beta$ refers to inverse temperature, not to a quasilocality parameter.   We begin with the following spectral calculus identity: \begin{equation}
    \mathrm{e}^{-\beta H} = \int\limits_{-\infty}^\infty \mathrm{d}E\; \mathrm{\Theta}(E-H) \cdot \beta \mathrm{e}^{-\beta E} = \int\limits_{-\infty}^\infty \mathrm{d}E\; \Omega(E) \widetilde{\rho}_E \cdot \beta \mathrm{e}^{-\beta E}, 
\end{equation}
which can be directly checked by looking at each eigenvector (of $H$) separately.  Equivalently, \begin{equation}
   \rho_\beta = \int\limits_{-\infty}^\infty \mu_\beta(\mathrm{d}E) \; \widetilde{\rho}_E  \label{eq:spectral-calculus}
\end{equation} where $Z_\beta := \mathrm{tr}(\mathrm{e}^{-\beta H})$ is the partition function and \begin{equation}
    \mu_\beta (\mathrm{d}E) := \frac{\beta \Omega(E)\mathrm{e}^{-\beta E}}{Z_\beta} \mathrm{d}E
\end{equation} is an auxiliary probability measure obeying $\mu_\beta((-\infty,\infty))=1 $, as can be explicitly checked.   

The strategy is to use \eqref{eq:spectral-calculus} to approximate the Gibbs state by a positive sum over $\widetilde{\rho}_E$ which we can control.  First, let us show that at sufficiently low temperature, it is safe to approximate the integral in \eqref{eq:spectral-calculus} with one whose upper cutoff scales as $E_0+\mathcal{E}_{\mathrm{max}}L^d$, where $\mathcal{E}_{\mathrm{max}}$ is the maximal energy density allowed by Theorem~\ref{thm:main}.  More precisely, we have: \begin{lem}\label{lem:low-temperature}
    If \eqref{eq:beta_c} is obeyed, then \begin{equation}
        \mu_\beta([E_0+\mathcal{E}_{\mathrm{max}}L^d, \infty)) < 2^{-L^d}. \label{eq:muEmax}
    \end{equation}
\end{lem}
\begin{proof}
    By definition, there exists at least one energy level at $E=E_0$, the ground state.  Therefore, $Z_\beta \ge \mathrm{e}^{-\beta E_0}$.  At the same time, \begin{align}
        \mu_\beta([E_0+\mathcal{E}_{\mathrm{max}}L^d, \infty)) &= \int\limits_{E_0+\mathcal{E}_{\mathrm{max}}L^d}^\infty \mathrm{d}E \; \frac{\beta \Omega(E)\mathrm{e}^{-\beta E}}{Z_\beta} \le \frac{2^{mL^d}}{\mathrm{e}^{-\beta E_0}}\int\limits_{E_0+\mathcal{E}_{\mathrm{max}}L^d}^\infty \mathrm{d}E \; \beta \mathrm{e}^{-\beta E} \notag \\
        &\le \mathrm{e}^{-L^d(\beta \mathcal{E}_{\mathrm{max}} - m \log 2)}.
    \end{align}
    Plugging in $\beta \ge \beta_{\mathrm{c}}$ into the above implies \eqref{eq:muEmax}.
\end{proof}
\begin{lem}\label{lem:micro-to-gibbs}
    If, for every $E<E_{\mathrm{c}}$, operator $A$ obeys $\lVert A\rVert \le A_*$ and \begin{equation}
        \left\lVert A \sqrt{\widetilde{\rho}_E} \right\rVert_2 \le \delta_* A_*, \label{eq:A-micro-bound}
    \end{equation}
    then \begin{equation}
        \left\lVert A \sqrt{\rho_\beta } \right\rVert_2^2 \le A_*^2 \left( \mu_\beta([E_{\mathrm{c}},\infty)) + \delta_*^2 [1- \mu_\beta([E_{\mathrm{c}},\infty))]\right). \label{eq:A-gibbs-bound}
    \end{equation}
\end{lem}
\begin{proof}
    From \eqref{eq:spectral-calculus}, \begin{equation}
        \left\lVert A \sqrt{\rho_\beta } \right\rVert_2^2  = \left[\int\limits_{-\infty}^{E_{\mathrm{c}}} + \int\limits^{\infty}_{E_{\mathrm{c}}} \right] \mu_\beta (\mathrm{d}E) \left\lVert A \sqrt{\widetilde{\rho}_E} \right\rVert_2^2.
    \end{equation} \eqref{eq:A-gibbs-bound} follows immediately by plugging in \eqref{eq:A-micro-bound} to bound the first integral over small energies, and by using H\"older's inequality to bound the second integral over large energies.
\end{proof}

Apply Lemma~\ref{lem:micro-to-gibbs} with $A = \widetilde{\mathfrak{s}}^{i,(r)}_x$, using the notation from \eqref{eq:epsilonrepsilons}, for any $E<E_{\mathrm{c}} = E_0+\mathcal{E}_{\mathrm{max}}L^d$.    \eqref{eq:epsilonrepsilons} and the subsequent discussion shows that the condition \eqref{eq:A-micro-bound} is obeyed with \begin{equation}
    \delta_* = \mathrm{poly}(\eta^{-1}) \cdot  \exp\left(-\frac{a_{\mathfrak{s}}}{\eta}\log \frac{u_{\mathrm{c}}}{u}\right).
\end{equation}
Lemma \ref{lem:low-temperature} implies that when \eqref{eq:beta_c} is obeyed, $\mu_\beta([E_{\mathrm{c}},\infty)) < 2^{-L^d}$ is superexponentially suppressed in $\eta^{-1}$, so for sufficiently small O(1) $\eta$, Proposition~\ref{prop:source_L2} implies that \begin{equation}
    \left\lVert A \sqrt{\rho_\beta } \right\rVert_2  < 2 A_*\delta_* = \mathrm{poly}(\eta^{-1}) \exp\left(-\frac{a_{\mathfrak{s}}}{\eta}\log \frac{u_{\mathrm{c}}}{u}\right).
\end{equation}
Therefore with slightly modified constants \eqref{eq:epsilonrepsilons} would also hold if we replaced $\widetilde{\rho}_E$ by the Gibbs state $\rho_\beta$.  Since both are stationary under time evolution by $H_L$, the remainder of the proof of Theorem~\ref{thm:main} goes through unchanged.  Therefore, up to modified constants, all conclusions of Theorem~\ref{thm:main} go through for the Gibbs state as well, which establishes the claim of Corollary~\ref{cor:canonical}.

\section{Bounding the momentum decay time}
Theorem \ref{thm:main} is only non-trivial if the approximate Ward identity for momentum is not pathological.  For example, if the operators $g^i_x$ and $\tau^{ji}_x$ are taken to be 0, then there is nothing deep about an ``emergent symmetry".  Of course, while we have explicitly constructed these operators to be non-zero, it could still be the case that these operators essentially act trivially on the low-energy subspace.  The final calculation we will do rules out this possibility in the finite-size model. 
\begin{thm}\label{thm:decay}
    Take the assumptions of Theorem \ref{thm:main}, and work in the finite-size box model with $L$ given by \eqref{eq:peierls_L}.  Suppose that the energy density obeys, for O(1) constant $c_{\mathcal{I}}$, \begin{equation}
       \frac{c_{\mathcal{I}}m u}{\mathfrak{a}^{d/2}\eta^{3d/2-1} \log \frac{u_{\mathrm{c}}}{u} }  <  \frac{\mathcal{E}}{W} < \frac{c_e}{2} \frac{q_0^{d-2} \mathfrak{a}^2 \eta^6}{\widetilde{\mathfrak{a}}(\log \frac{u_{\mathrm{c}}}{u})^2} .  \label{eq:mathcal_E_bound}
    \end{equation} 
    There exists a subset $\mathcal{I}\subset [E_0+\mathcal{E}L^d, E_0+2\mathcal{E}L^d]$, which is not too small: \begin{equation}
        \frac{|\mathcal{I}|}{\mathcal{E}L^d} \ge 1 - \frac{c_{\mathcal{I}}m U}{\eta^{-1+3d/2}\mathfrak{a}^{d/2} \mathcal{E} \log \frac{u_{\mathrm{c}}}{u}} , \label{eq:mathcal_I_bound}
    \end{equation}
    such that for every $E\in \mathcal{I}$, if $\widehat{P}^i := \widetilde{P}^i - \mathrm{tr}(\widetilde{\rho}_{E} \widetilde{P}^i)I$,\footnote{In this section we use the finite-size $\widetilde{P}^i$, rather than the operator lifted to the infinite lattice.} if $\eta<\eta_{\mathrm{c}}^\prime$ for an O(1) $\eta_{\mathrm{c}}^\prime$,  \begin{equation} \label{eq:slow}
\mathrm{Re}\left[\frac{\mathrm{tr}\left(\widetilde{\rho}_{E} \widehat{P}^i(t)\widehat{P}^i \right)}{\mathrm{tr}\left(\widetilde{\rho}_{E} \widehat{P}^i\widehat{P}^i \right)} \right]\ge 1 - C_{\mathrm{mom}}^\prime  (Wt)^2 \exp\left(-\frac{a_{\mathrm{mom}}^\prime}{\eta}\log \frac{u_{\mathrm{c}}}{u} \right) 
    \end{equation}
    holds, for O(1) constant $a_{\mathrm{mom}}^\prime>0$ and $C_{\mathrm{mom}}^\prime$ depending at most polynomially on $\eta^{-1}$.
\end{thm}
\begin{proof}
    The hard part of this proof is proving that the denominator of \eqref{eq:slow} is not small.  On physical grounds this seems rather sensible, but it does not appear obvious to actually prove that the denominator scales extensively; see e.g. \cite{Anshu2021} for related issues.

\begin{lem}\label{lem:widehatPi}
        The following inequality holds for O(1) constant $c_s$: \begin{equation}
            \left\lVert \widehat{P}^i \sqrt{\widetilde{\rho}_{E}} \right\rVert_2 \ge c_s\frac{q_0^{d-2}u}{m\widetilde{\mathfrak{a}} \mathfrak{a}^{d/2} \eta^{5d/2-1}} \sqrt{\frac{\Omega(E-\epsilon_0)}{\Omega(E)}}-2\sqrt{p_{\mathrm{u}}} . \label{eq:slow_lemma}
        \end{equation}
    \end{lem}  
    \begin{proof}
    Define $\widetilde{Q}_h := U_*^\dagger Q_h U_*$, with $Q_h$ the ``umklapp detector" projection used in Theorem~\ref{thm:peierls}.   \eqref{eq:momentum_interpolated} implies \begin{equation} \label{eq:Ti_exp_iPi}
            \left(T^i - \mathrm{e}^{\mathrm{i}\widetilde{P}^i}\right)\left(I-\widetilde{Q}_h\right) = 0.
        \end{equation}
        Here $T^i$ is the discrete translation operator defined in Definition~\ref{def:discrete_translation}.  The overall phase of $T^i$ is chosen so the unique $N=0$ state has eigenvalue $+1$.

       Pick a mode $(\mu,q)$ and define the Hermitian and unitary operator \begin{equation}
            A := c_{\mu,q}+c_{\mu,q}^\dagger .
        \end{equation}
        Note that the following operator is also unitary: letting $s = |\sin\frac{q_i}{2}|$, \begin{align}
            B &:= \frac{[T^i,A]}{2s} = \frac{(\mathrm{e}^{-\mathrm{i}q_i}-1)c_{\mu,q} + (\mathrm{e}^{\mathrm{i}q_i}-1)c_{\mu,q}^\dagger }{2s}T^i = \left[ -\mathrm{i}\mathrm{e}^{-iq_i/2} c_{\mu,q} + \mathrm{i}\mathrm{e}^{\mathrm{i}q_i/2}c_{\mu,q}^\dagger\right] T^i\mathrm{sign}(q_i). \label{eq:define_B}
        \end{align}
        Using Proposition \ref{prop:Dc_commutator} and \eqref{eq:define_V0}, and $[H,T^i]=0$, we see that \begin{equation}
            \max\left(\lVert [H,A]\rVert , \lVert [H,B]\rVert  \right) \le |\epsilon_\mu(q)| + 2c_1\kappa_0^{-d/2\beta}V_0. \label{eq:define_widehat_epsilon}
        \end{equation}
        Let us choose $(\mu,q)$ so that  \begin{equation}
           |\epsilon_\mu(q)| \in  \left[c_1\kappa_0^{-d/2\beta}V_0 , \; 2c_1\kappa_0^{-d/2\beta}V_0\right].
        \end{equation}
        \eqref{eq:define_widehat_epsilon} then guarantees that \begin{equation}
            \max\left(\lVert [H,A]\rVert , \lVert [H,B]\rVert  \right) \le 4c_1\kappa_0^{-d/2\beta}V_0 =: \widehat{\epsilon}.
        \end{equation}
        $\widehat{\epsilon}<\epsilon_{\mathrm{i,max}}$ lies well within the re-insertion window from Assumption~\ref{assum:dispersion}, given the scalings of Theorem~\ref{thm:main}.

There must exist some $(\mu,q)$ in the re-insertion set with an $L$-independent value of $s$.  Indeed, from Assumption~\ref{assum:dispersion}, every mode in the reinsertion set has $|q^j| \le 2\pi \eta$ for each component $j$.  Fixing the value of $q^i \in (2\pi/L)\mathbb{Z}_L$, there are therefore at most $(1+2L\eta)^{d-1}$ allowable modes in $S_{\mathcal{A}}$ by counting over the remaining transverse momenta.  But there are sufficiently many modes in $S_{\mathcal{A}}$, so one of them must have $|q^i| \ge q_*$ where \begin{equation}
   \left\lfloor \frac{q_0^{d-2}\widehat{\epsilon}}{\widetilde{a}}L^d \right\rfloor = m(1+2L\eta)^{d-1}\cdot 2 L \left(q_* - \frac{2\pi}{L}\right).
\end{equation}
So long as $L$ is sufficiently large, which follows for sufficiently small $\eta_{\mathrm{c}}$, we may safely take \begin{equation}
    s = \mathrm{O}(1) \cdot  \frac{q_0^{d-2}\widehat{\epsilon}}{m\widetilde{a}\eta^{d-1}} <  \left|\sin \frac{q_*}{2}\right| .\label{eq:picking_s}
\end{equation}
        
        Letting $Q_E$ be the projector from \eqref{eq:define_QE}, defining $\widetilde{Q}_E := U_*^\dagger Q_E U_*$ and picking any $\epsilon_0>\widehat{\epsilon}$,  we now evaluate \begin{equation}
            \left\lVert (I-\widetilde{Q}_E) B \widetilde{Q}_{E-\epsilon_0}\right\rVert_2^2 \le \frac{1}{\epsilon_0^2}\left\lVert [H,B]\widetilde{Q}_{E-\epsilon_0} \right\rVert_2^2  \le \frac{\widehat{\epsilon}^2}{\epsilon_0^2} \Omega(E-\epsilon_0),
        \end{equation}
        where the last step comes from using the operator norm \eqref{eq:define_widehat_epsilon}:  $\lVert AQ\rVert_2^2 \le \lVert A\rVert^2 \mathrm{tr}(Q^\dagger Q)$.   Then using \eqref{eq:define_B},   \begin{align}
            \left\lVert \widetilde{Q}_E \frac{[T^i,A]}{2s}\widetilde{Q}_{E-\epsilon_0} \right\rVert_2^2 \ge \lVert B\widetilde{Q}_{E-\epsilon_0}\rVert_2^2 - \frac{\widehat{\epsilon}^2}{\epsilon_0^2} \Omega(E-\epsilon_0) = \left(1-\frac{\widehat{\epsilon}^2}{\epsilon_0^2}\right)\Omega(E-\epsilon_0),
        \end{align}
        which means that, defining $\widetilde{T}^i := T^i - \mathrm{tr}(\widetilde{\rho}_{E} T^i)I$, \begin{align} \label{eq:trrhoEtildeTi}
          2s \sqrt{1-\frac{\widehat{\epsilon}^2}{\epsilon_0^2}}\sqrt{\Omega(E-\epsilon_0)}  &\le \left\lVert \widetilde{Q}_E [T^i,A]\widetilde{Q}_{E-\epsilon_0}\right\rVert_2 \le \left\lVert \widetilde{Q}_E [\widetilde{T}^i,A]\widetilde{Q}_{E-\epsilon_0}\right\rVert_2 \notag \\
          &\le \left\lVert \widetilde{Q}_E \widetilde{T}^i \right\rVert_2 \lVert A \widetilde{Q}_{E-\epsilon_0}\rVert + \left\lVert \widetilde{Q}_E A \right\rVert \lVert \widetilde{T}^i \widetilde{Q}_E \widetilde{Q}_{E-\epsilon_0}\rVert_2 \notag \\
          &\le \left\lVert \widetilde{Q}_E \widetilde{T}^i \right\rVert_2 + \left\lVert \widetilde{Q}_E \widetilde{T}^i \right\rVert_2 \lVert \widetilde{Q}_{E-\epsilon_0}\rVert \le 2\sqrt{\Omega(E)\mathrm{tr}\left( \widetilde{\rho}_{E} \widetilde{T}^{i\dagger}\widetilde{T}^i\right)}.
        \end{align}
        where the second line above uses H\"older's inequality and the projector identity $\widetilde{Q}_E\widetilde{Q}_{E-\epsilon_0}=\widetilde{Q}_{E-\epsilon_0}$, and the third line uses that $\lVert \widetilde{Q}_E\rVert = \lVert A\rVert = 1$ and submultiplicativity. 

        Finally, for any constant $\overline{p}^i$, we have the following operator inequality: \begin{equation}
            \left(\mathrm{e}^{\mathrm{i}\widetilde{P}^i} - \mathrm{e}^{\mathrm{i}\overline{p}^i}I \right)^\dagger \left(\mathrm{e}^{\mathrm{i}\widetilde{P}^i} - \mathrm{e}^{\mathrm{i}\overline{p}^i}I \right) \le \left(\widetilde{P}^i - \overline{p}^iI\right)^2 .
        \end{equation}
        Choose the constant $\overline{p}^i = \mathrm{tr}(\widetilde{\rho}_{E} \widetilde{P}^i)$.  We then see that \begin{align}
            \sqrt{\mathrm{tr}\left(\widetilde{\rho}_{E} \widehat{P}^i \widehat{P}^i\right)} &\ge \left\lVert \left(\mathrm{e}^{\mathrm{i}\widetilde{P}^i} - \mathrm{e}^{\mathrm{i}\overline{p}^i} I\right) \sqrt{\widetilde{\rho}_{E}} \right\rVert_2 \notag \\
            &\ge \left\lVert \left(T^i - \mathrm{e}^{\mathrm{i}\overline{p}^i}I \right) \sqrt{\widetilde{\rho}_{E}}  \right\rVert_2 - \left\lVert \left(\mathrm{e}^{\mathrm{i}\widetilde{P}^i} - T^i\right) \widetilde{Q}_h\sqrt{\widetilde{\rho}_{E}}  \right\rVert_2 \notag \\ 
            &\ge \left\lVert \left(T^i - \mathrm{e}^{\mathrm{i}\overline{p}^i}I \right)  \sqrt{\widetilde{\rho}_{E}}  \right\rVert_2-2\sqrt{p_{\mathrm{u}}}  \label{eq:slow1}
        \end{align}
        where we used \eqref{eq:Ti_exp_iPi} and Theorem~\ref{thm:peierls} in the second line along with the triangle inequality, and the third line uses H\"older's inequality again with $\lVert I-\widetilde{Q}_h\rVert = 1$, along with the fact that $[T^i,\sqrt{\widetilde{\rho}_{E}}] = 0$ and $\lVert \mathrm{e}^{\mathrm{i}\widetilde{P}^i} -T^i \rVert \le 2 $.  Finally, notice that for any constant $a$, \begin{align}
            \left\lVert \left(T^i - aI\right)\sqrt{\widetilde{\rho}_{E}} \right\rVert_2^2 &= 1 - 2\mathrm{Re}\left(\overline{a} \mathrm{tr}(\widetilde{\rho}_{E} T^i) \right) +|a|^2= \left\lVert \widetilde{T}^i \sqrt{\widetilde{\rho}_{E}} \right\rVert_2^2 + \left|a - \mathrm{tr}(\widetilde{\rho}_{E} T^i) \right|^2 \notag \\
            &\ge \left\lVert \widetilde{T}^i \sqrt{\widetilde{\rho}_{E}} \right\rVert_2^2 . \label{eq:slow2}
        \end{align}
        Take $\epsilon_0 = \sqrt{2}\widehat{\epsilon}$.  Note that $\kappa_0^{-d/2\beta} \sim \mathfrak{a}^{-d/2}\eta^{-3d/2}$.    Combining \eqref{eq:picking_s}, \eqref{eq:trrhoEtildeTi}, \eqref{eq:slow1}, and \eqref{eq:slow2}, we obtain \eqref{eq:slow_lemma}. 
    \end{proof}
Next, we want to bound the ratio $\Omega(E-\epsilon_0)/\Omega(E)$ to show that \eqref{eq:slow_lemma} gives a meaningful, positive bound.  The following lemma shows that this ratio cannot be too small at typical energies: \begin{lem}\label{lem:Omega_E_ratio}
        Let $\epsilon_0 = \sqrt{2}\widehat{\epsilon}$ and \begin{equation} \label{eq:bcp16}
        b = \frac{c_p}{8\eta }\log \frac{u_{\mathrm{c}}}{u}.
    \end{equation}  If \eqref{eq:mathcal_E_bound} holds, there exists a set $\mathcal{I}\subset [E_0+\mathcal{E}L^d,E_0+2\mathcal{E}L^d]$ obeying \eqref{eq:mathcal_I_bound}, such that for every $E\in \mathcal{I}$, \begin{equation}
            \frac{\Omega(E-\epsilon_0)}{\Omega(E)} \ge \mathrm{e}^{-b}
        \end{equation}
    \end{lem}
\begin{proof}
    Since $\log\Omega(E)$ is a monotonically increasing function from its definition,  we have the simple identity \begin{align}
        \int\limits_{E_0+\epsilon_0}^E \mathrm{d}E^\prime \left[\log \Omega(E^\prime) - \log \Omega(E^\prime - \epsilon_0) \right] &= \int\limits_{E-\epsilon_0}^E \mathrm{d}E^\prime \; \log\Omega(E^\prime)- \int\limits_{E_0}^{E_0+\epsilon_0}\mathrm{d}E^\prime \; \log\Omega(E^\prime) \notag \\
        &\le \epsilon_0 \log \Omega(E) - 0  \le \epsilon_0 mL^d\log 2.
    \end{align}
    The last step uses a very crude bound on $\Omega(E)$ of the entire Hilbert space dimension.   Markov's inequality then implies that the Lebesgue measure of $E^\prime$ for which $\log\Omega(E^\prime) - \log\Omega(E^\prime-\epsilon_0)$ is large cannot be too high: \begin{align}
        \frac{1}{\mathcal{E}L^d}\int\limits_{E_0+\mathcal{E}L^d}^{E_0+2\mathcal{E}L^d} \mathrm{d}E^\prime \; \mathbb{I}[\log\Omega(E^\prime )\ge \log \Omega(E^\prime-\epsilon_0)+b] \le \frac{\epsilon_0 mL^d\log 2}{b\mathcal{E}L^d} = \sqrt{2}\log 2\frac{ \widehat{\epsilon} m}{b\mathcal{E}}. \label{eq:markov_mathcal_E}
    \end{align}
    where $\mathbb{I}[\cdots]$ is the indicator function on its argument being true.  The last inequality follows for small enough $\eta$ (and thus for large enough $L$).  Combining \eqref{eq:bcp16} and \eqref{eq:markov_mathcal_E}, along with $\widehat{\epsilon}\sim U\mathfrak{a}^{-d/2}\eta^{-3d/2}$, completes the proof.
\end{proof}
    Now we combine Lemma \ref{lem:widehatPi} and  Lemma \ref{lem:Omega_E_ratio} with Theorem~\ref{thm:peierls} (to bound $p_{\mathrm{u}}$).  Along with \eqref{eq:choice-of-L}, we see that if we define \begin{equation}
        \delta_{\mathrm{u}} := \exp\left(-\frac{c_p}{\eta}\log \frac{u_{\mathrm{c}}}{u}\right),
    \end{equation}
    we find that \begin{equation}
        L^{2d} \le \delta_{\mathrm{u}}^{-1/2} \label{eq:L2ddeltau}
    \end{equation}
    and \begin{equation} \label{eq:denominator_scaling}
        \left\lVert \widehat{P}^i \sqrt{\widetilde{\rho}_{E}} \right\rVert_2 \ge \mathrm{poly}(u,\eta^{-1}) \left[  \delta_{\mathrm{u}}^{1/16}-   \sqrt{\delta_{\mathrm{u}}}\right] = \mathrm{poly}(u,\eta^{-1}) \delta_{\mathrm{u}}^{1/16} > \mathrm{poly}(\eta^{-1}) \delta_{\mathrm{u}}^{1/16 + c_0}
    \end{equation} 
    for any $c_0>0$.  

    The final step is to bound the numerator of \eqref{eq:slow}.   First, we note that since $\widetilde{\rho}_E$ is stationary under time evolution, \begin{equation} 
        1- \mathrm{Re}\left[\frac{\mathrm{tr}\left(\widetilde{\rho}_{E} \widehat{P}^i(t)\widehat{P}^i \right)}{\mathrm{tr}\left(\widetilde{\rho}_{E} \widehat{P}^i\widehat{P}^i \right)} \right] = \frac{\left\lVert \left( \widehat{P}^i(t) - \widehat{P}^i \right) \sqrt{\widetilde{\rho}_E} \right\rVert_2^2 }{2\left\lVert \widehat{P}^i \sqrt{\widetilde{\rho}_E} \right\rVert_2^2 } . \label{eq:rewrite-momentum-decay}
    \end{equation} Using the Duhamel identity and the triangle inequality, \begin{align} \label{eq:PtminusP-2norm}
       \left\lVert \left( \widehat{P}^i(t) - \widehat{P}^i\right)\sqrt{\widetilde{\rho}_E} \right\rVert_2 &= \left\lVert  \int\limits_0^t \mathrm{d}s \; \mathrm{e}^{\mathrm{i}s\cdot \mathrm{ad}_H}[H,\widetilde{P}^i]\sqrt{\widetilde{\rho}_E} \right\rVert_2 \le |t| \cdot \left\lVert \sum_{x\in \mathbb{Z}_L^d}\widetilde{\mathfrak{s}}^i_x \sqrt{\widetilde{\rho}_E}\right\rVert_2 \notag \\
       &\le |t| \cdot L^d C_{\mathfrak{s}}W \delta_{\mathrm{u}}^{3/8} .
    \end{align}
    We again used stationarity of $\widetilde{\rho}_E$ under the (finite-size) $H$ in the last step of the first line, and then used 
    Proposition~\ref{prop:source_L2} (with $a_{\mathfrak{s}} = \frac{3}{8}c_p<\frac{1}{2}c_p$) along with the invariance of norms under unitary conjugation by $U_*$ in the second line.  Now we combine \eqref{eq:L2ddeltau}, \eqref{eq:denominator_scaling}, \eqref{eq:rewrite-momentum-decay},  and \eqref{eq:PtminusP-2norm} to see that \begin{equation}
         1- \mathrm{Re}\left[\frac{\mathrm{tr}\left(\widetilde{\rho}_{E} \widehat{P}^i(t)\widehat{P}^i \right)}{\mathrm{tr}\left(\widetilde{\rho}_{E} \widehat{P}^i\widehat{P}^i \right)} \right] \le \mathrm{O}(1)\cdot  (Wt)^2 \delta_{\mathrm{u}}^{\frac{3}{4}-\frac{1}{2}-\frac{1}{8}-2c_0}.
    \end{equation}
    The exponent of $\delta_{\mathrm{u}}$ is positive, which implies \eqref{eq:slow}.
\end{proof}

 We expect that the physical conclusion of this theorem should transfer to the infinite volume limit;  however, this requires establishing that fluctuations of the momentum operator are extensive in the thermodynamic limit.  Using recent advances on quasilocal Gibbs sampling \cite{Chen:2023zpu} this may be possible; however, because the sharp spectral cutoff in our microcanonical $\widetilde{\rho}_{E}$ forbids a direct application of these Gibbs samplers, one would first need to establish ensemble equivalence, as discussed in Section~\ref{sec:main}.   Alternatively, it seems relatively direct to extend Theorem~\ref{thm:decay} to a Gibbs state directly, although in the interests of brevity we do not present such a result here.\footnote{ChatGPT has presented a simple proof, but it has not been audited.}

Using the memory matrix theory of transport with long-lived momentum \cite{HartnollHofman2012Umklapp,LucasSachdev2015MemoryMatrix}, it is natural to expect that every model we have constructed has a non-perturbatively sharp Drude peak in its electrical transport.  More concretely, define the conductivity \begin{equation}
    \sigma^{ij}(\omega) := \frac{G^{\mathrm{R}}_{J^iJ^j}(\omega)-G^{\mathrm{R}}_{J^iJ^j}(0)}{\mathrm{i}\omega},
\end{equation}
with the real-time (rather than Fourier transformed) $G^{\mathrm{R}}_{AB}(t) := \mathrm{i} \mathrm{\Theta}(t) \cdot  \mathrm{tr}(\rho_\beta [A(t),B])  $.   Then one expects a sharp Drude peak whenever momentum is long-lived.  For simplicity, assuming cubic symmetry, we expect for ``small frequency" $\omega$,  \begin{equation}
    \sigma^{xx}(\omega)\approx \frac{\chi_{J^x \widetilde{P}^x}^2}{\chi_{\widetilde{P}_x \widetilde{P}_x}} \frac{1}{\gamma - \mathrm{i}\omega} \label{eq:drude}
\end{equation}
where $\gamma$ is the exponential decay time of the momentum two-point function at late times.  Assuming the safe transfer of estimates between similar thermal ensembles, we could then use Theorem~\ref{thm:decay} to predict that $\gamma \sim \exp[-\mathrm{\Omega}(\eta^{-1})]$ is non-perturbatively small.  We strongly expect that these estimates are safe, but leave a mathematical confirmation to future work.   \eqref{eq:drude} is the textbook Drude model of transport in a metal.  Although it is a textbook formula, it is surprisingly hard to observe a convincing Drude peak in an experiment \cite{SchefflerDresselJourdanAdrian2005Drude,WangEtAl2020MomentumDrag}, due precisely to the expectation that in a typical metal, the electronic momentum decay rate must be extremely slow compared to every other microscopic scale in the problem.  For example, in a conventional Fermi liquid, we may expect further structure arising at frequencies $\omega \gtrsim T^2/T_{\mathrm{F}}$;  in our calculation, $T^2/T_{\mathrm{F}} \lesssim \mathrm{poly}(\eta)$.   As $\eta \rightarrow 0$, one conjectures an a non-perturbatively large separation of frequency scales between $\gamma$ and the next non-trivial scale in $\sigma^{xx}(\omega)$.  It would be fascinating if these expectations can be justified rigorously; we leave such a task to future work.   

\section{Outlook}
In this paper, we have developed a rigorous approach to demonstrate that umklapp scattering is non-perturbatively slow in low-density and low-energy states of certain interacting fermion models.   The proof relied on carefully establishing physically intuitive properties about the model: the existence of dressed IR fermions which do not virtually mix with umklapp-capable UV fermions, and the non-perturbative $\exp[-\mathrm{\Omega}(\eta^{-1})]$ rarity of UV fermions in low energy states.  Having established these facts, we could construct the quasilocal momentum density $\widetilde{g}^i_x$ and stress tensor $\widetilde{\tau}^{ji}_x$ which obeyed an approximate Ward identity for an emergent continuous symmetry, as proved in our main result, Theorem~\ref{thm:main}.   Lastly, Theorem~\ref{thm:decay} verified that there is nothing pathological about the set of models we studied; the decay rate of the momentum is non-perturbatively small because momentum is approximately conserved, not because the momentum density itself is negligibly tiny.

The physics results described above are all unsurprising.  The key development in this work was the mathematical framework capable of rigorously proving expected facts.  We have borrowed a number of tools from the existing theory of prethermalization \cite{AbaninDeRoeckHoHuveneers2017CMP,YL23}, usually applied to systems which are perturbations away from gapped or trivially integrable models.  However, in contrast, the underlying model in this paper is not necessarily gapped, and is certainly not trivial nor solvable by modern analytical or numerical methods.  It may be possible that methods from mathematical physics are capable of rigorously establishing further properties of interacting gapless systems; defining and confirming emergent symmetries in other contexts seems like a nautral objective.  These could represent first steps towards a more systematic classification of gapless phases of quantum matter; see also \cite{yin26} for efforts towards such a goal in rather different models.

The proof that we presented in this paper is not optimized; this was deliberate, as we wished to showcase the qualitative framework rather than optimize each individual component.  Two places where qualitative improvement is likely, and may be important for future applications, are: (\emph{1}) the Schrieffer-Wolff transformations can use a better $\kappa$-norm reduction strategy \cite{Yin:2024hjm, Yin:2024hbx}; (\emph{2}) the Peierls repair channel may be further optimized to try and match the expected ``thermal" suppression factor.

One direct application of our methods may be to rigorously understand the relation between lattice and continuum descriptions of the Luttinger theorem, as presented in \cite{Cheng:2022sgb}, using our explicit construction of the emergent continuous translation generator $\widetilde{P}^i$.  A technical generalization of our methods, where the Peierls repair argument conserves particle number, may be useful.  Another application of these methods may be to revisit the ideas of \cite{else,else2}; this may require generalizing our construction to couple to background gauge fields for the U(1) generated by $N$, which we expect is doable.

Perhaps the most interesting possibility opened up by this work is a Schrieffer-Wolff-inspired approach to formulating the renormalization group. One advantage of formulating RG in the way we develop in this work is that the quasilocality of any emergent symmetry generators is easily accounted for, which is not the case when studying the flow of correlation functions as in exact/functional Wilsonian RG \cite{Polchinski1984EffectiveLagrangians,Wetterich1993ExactEvolution,BergesTetradisWetterich2002RGReview,MetznerSalmhoferHonerkampMedenSchonhammer2012FRG}.   Our approach also more directly relates to the substantial existing mathematical literature on gapped quantum phases, which may be valuable in its own right.  We are optimistic that future progress along these lines is possible.

 \section*{Acknowledgments}
\addcontentsline{toc}{section}{Acknowledgments}
This project was developed and executed in close collaboration with ChatGPT 6 Pro.  I wrote the text without AI and take responsibility for all content.   This work was supported in part by Google.

\begin{appendix}

\makeatletter


\let\@sectioncntformat\@seccntformat

\let\@hangfrom@section\@hang@from


\renewcommand\section{\@ifstar{\AndySectionStar}{\@startsection{section}{1}{\z@}%

  {-3.5ex \@plus -1ex \@minus -.2ex}%

  {2.3ex \@plus .2ex}%

  {\normalfont\Large\bfseries}}}

\renewcommand\subsection{\@ifstar{\AndySubsectionStar}{\@startsection{subsection}{2}{\z@}%

  {-3.25ex\@plus -1ex \@minus -.2ex}%

  {1.5ex \@plus .2ex}%

  {\normalfont\large\bfseries}}}

\renewcommand\subsubsection{\@ifstar{\AndySubsubsectionStar}{\@startsection{subsubsection}{3}{\z@}%

  {-3.25ex\@plus -1ex \@minus -.2ex}%

  {1.5ex \@plus .2ex}%

  {\normalfont\normalsize\bfseries}}}

\makeatother

\renewcommand{\thesubsection}{\thesection.\arabic{subsection}}
\renewcommand{\theequation}{\thesection.\arabic{equation}}
\renewcommand{\thesubsubsection}{\thesubsection.\arabic{subsubsection}}
\makeatletter
\renewcommand\section{\@ifstar{\AndySectionStar}{\@startsection {section}{1}{-\parindent}%
  {-3.5ex \@plus -1ex \@minus -.2ex}%
  {2.3ex \@plus .2ex}%
  {\normalfont\Large\bfseries}}}
\renewcommand\subsection{\@ifstar{\AndySubsectionStar}{\@startsection{subsection}{2}{-\parindent}%
  {-3.25ex\@plus -1ex \@minus -.2ex}%
  {1.5ex \@plus .2ex}%
  {\normalfont\large\bfseries}}}
\renewcommand\subsubsection{\@ifstar{\AndySubsubsectionStar}{\@startsection{subsubsection}{3}{-\parindent}%
  {-3.25ex\@plus -1ex \@minus -.2ex}%
  {1.5ex \@plus .2ex}%
  {\normalfont\normalsize\bfseries}}}
\makeatother

\end{appendix}

\phantomsection
\section*{References}
\addcontentsline{toc}{section}{References}
\makeatletter
\let\bibsection\relax
\makeatother
\bibliography{thebib}
\end{document}